\documentclass{JFM-FLM_Au}
\usepackage{booktabs}
\usepackage{multirow}
\usepackage{tabularx}
\usepackage{array}
\usepackage{flafter}
\usepackage{float}
\usepackage{graphicx}
\makeatletter
\renewenvironment{table}[1][!htbp]
  {\@float{table}[#1]\fstyle@table
   \iffollowon \else \vspace*{9.5\p@}\fi
   \global\followonfalse
   \rule{\textwidth}{.5\p@}\vskip\floatsep\relax}
  {\ifrmrule
     \global\rmrulefalse
   \else
     \rule{\textwidth}{.5\p@}
   \fi
   \end@float}
\makeatother
\usepackage{subfigure}
\usepackage{amsmath,amssymb,bm,mathtools}
\hypersetup{hypertexnames=false}

\lefttitle{Z. {Q}iao, J. Du and Y. Lv}
\righttitle{Thermoacoustics of flames in elastic combustors}

\title{Thermoacoustics of Flames in Elastic Combustors}

\author{Zheng {Q}iao\aff{1,2}, Juan {D}u\aff{1,2} and Yu {L}v\aff{3}}

\affiliation{
\aff{1}Digital Twin Research Center, Institute of Engineering Thermophysics, Chinese Academy of Sciences, Beijing 100190, China
\aff{2}University of Chinese Academy of Sciences, Beijing 101408, China
\aff{3}Hangzhou International Innovation Institute, Beihang University, Hangzhou 311115, China
}
\corresau{Zheng Qiao, \email{qiaozheng@iet.cn}
and Yu Lv, \email{lvyu2026@buaa.edu.cn}}

\begin{document}
\maketitle

\begin{abstract}
Combustor walls are conventionally treated as rigid in thermoacoustic analysis. Here we study how wall elasticity modifies thermoacoustic stability. A low-order flame--acoustic--structure model is developed that accounts for the effects of wall deformation on burner geometry, acoustic wave propagation, and flame-area perturbations. The resulting characteristic equation yields explicit stability conditions for intrinsic flame modes and acoustic modes under all four combinations of open and closed ends. For intrinsic modes, increasing wall deformation reduces the growth rate and gives a critical wall thickness below which the modes become stable. With end reflections, wall deformation reduces the growth rate of modes that are unstable in the rigid-wall limit for all four boundary combinations, whereas weak wall deformation can shift already stable modes towards neutral stability. One-dimensional eigenvalue calculations and three-dimensional finite-element simulations of circular and square combustors confirm these trends and show substantial reductions in oscillation frequency as wall deformation becomes more pronounced. Proof-of-concept experiments with aluminium tubes further show that reducing the wall thickness from $1000$ to $20\,\mu\mathrm{m}$ progressively reduces the dominant pressure oscillation until no distinct spectral peak remains. These results identify wall elasticity as a geometry-dependent passive mechanism for suppressing thermoacoustic instability.

\end{abstract}

\newpage
\section{Introduction}
\label{sec:introduction}
Thermoacoustic instability is a self-excited combustion instability sustained by the feedback between acoustic waves and unsteady heat release. When heat-release-rate fluctuations are in phase with acoustic pressure fluctuations, the energy generated by unsteady flame heat release is transferred to the acoustic field over an oscillation cycle, causing small disturbances to grow progressively into large-amplitude oscillations~\cite{Rayleigh1878,Candel2002,Lieuwen2003,MorgansYang2025}. Such oscillations can restrict the stable operating range of combustors, increase thermal loading and mechanical fatigue, and, in severe cases, cause damage to combustion hardware~\citep{Poinsot2017}. Thermoacoustic instability has long been an important issue in the design and operation of gas turbines, aero-engines and rocket engines; with the development and widespread adoption of low-carbon combustion technologies, its importance has become increasingly prominent ~\cite{MorgansYang2025}. Conventional thermoacoustic feedback loops generally consider only the interaction between the flame and the acoustic field. However, pressure fluctuations in the acoustic field also act on the combustor walls that confine the flow. Therefore, the combustor wall need not behave merely as a passive geometric boundary.

Linear stability analysis is widely used to predict thermoacoustic instability. In this approach, the flame response and acoustic-wave propagation are typically modelled separately. The flame response is related to incident velocity fluctuations through a flame transfer function (FTF), while acoustic-wave propagation, reflection and transmission are described using an acoustic network. The complex roots of the resulting characteristic equation then determine the modal frequencies and growth rates of the system~\cite{DowlingStow2003,SchullerPoinsotCandel2020,PolifkeEtAl2001}. This framework also distinguishes conventional acoustic modes from intrinsic thermoacoustic modes: the former rely on acoustic reflections at the combustor boundaries, whereas the latter arise from a local flame--acoustic feedback loop and can persist even in the absence of end reflections~\cite{HoeijmakersEtAl2014,EmmertEtAl2017,Silva2023}. However, in most linear thermoacoustic stability analyses, the combustor walls are assumed to be rigid. Consequently, the cross-sectional area remains fixed, and the wall response to pressure fluctuations, together with its influence on acoustic-wave propagation, is excluded from the characteristic equation.

Most existing passive mitigation strategies rely on introducing separate acoustic elements, such as Helmholtz resonators or porous structures, to increase acoustic damping or modify the acoustic modes of the combustor~\cite{DupereDowling2005,GatonPerezEtAl2025}. A conceptually different approach is to directly exploit the deformation response of the combustor walls themselves. When the combustor walls are sufficiently thick, the rigid-wall assumption is generally reasonable; however, this assumption may no longer be valid for thin liners, shells, or combustors formed by thin plate walls. Fully coupled numerical simulations and experimental measurements in gas-turbine model combustors have shown that thermoacoustic pressure fluctuations can interact significantly with liner vibrations and that, in some cases, two-way fluid--structure coupling must be considered to accurately reproduce the measured pressure and displacement fields~\cite{PozarlikKok2014,ShahiEtAl2018,XiaEtAl2022}. In addition, several studies have explored the deliberate use of structural flexibility to actively modify thermoacoustic behaviour. For example, flush-mounted flexible membranes can alter acoustic and intrinsic thermoacoustic modes~\cite{LiuDuCheng2022}; deformation of flexible Hele--Shaw walls can suppress flame-driven pressure oscillations~\cite{RubioRubioEtAl2023}; forced wall vibration can modify the flame response itself \citep{YuEtAl2025}; and an off-resonance flexible plate can shift modal frequencies, modify the effective flame driving, and trigger competition between neighbouring modes ~\cite{PassatoEtAl2026}. These studies show that the role of non-rigid walls is not limited to introducing structural damping; they may also reshape the entire thermoacoustic feedback loop by modifying acoustic-wave propagation, wall deformation, and flame--acoustic coupling.

However, a theoretical framework that is applicable to different combustor geometries and acoustic boundary conditions and can systematically predict the influence of wall deformation on thermoacoustic instability is still lacking. Existing studies have mainly focused on specific liners, resonant attachments, structural modes, or particular experimental configurations, while fundamental theoretical models and systematic analyses of how wall deformation affects thermoacoustic instability remain limited. To address this gap, the present study develops a low-order flame--acoustic--structure coupling model. In this model, the influence of pressure-induced cross-sectional area variations on acoustic-wave propagation is included, thereby establishing an acoustic formulation that incorporates the effects of wall deformation. A compact premixed flame is then coupled to the acoustic field through linearised mass, momentum and energy jump conditions, with the area perturbation induced by wall deformation retained explicitly in the energy conservation relation. Based on this model, theoretical analyses can be performed for both intrinsic thermoacoustic modes and thermoacoustic modes involving end reflections, thereby revealing the dependence of modal growth rates on the wall-deformation response.

The theoretical predictions are assessed at three levels. First, the complete one-dimensional characteristic equation is solved directly to track eigenvalue trajectories with wall compliance, flame position, flame time delay and acoustic boundary condition. Second, three-dimensional finite-element eigenvalue calculations for circular and square elastic combustors retain structural inertia and spatial deformation and thereby test the quasi-static low-order model. Finally, proof-of-concept experiments with thin-walled aluminium tubes examine the variation of the dominant pressure oscillation with wall thickness. Together, these analyses identify the fluid-mechanical pathways through which pressure-induced wall deformation changes thermoacoustic eigenvalues and establish the conditions under which wall elasticity can act as a geometry-dependent passive mechanism for instability suppression.

The article is organised as follows: Section~\ref{sec:formulation} develops the coupled model and structural closure relations, while Section~\ref{sec:theory} presents the stability analysis. Sections~\ref{sec:numerics} and~\ref{sec:three-dimensional-simulations} present the one- and three-dimensional numerical results, respectively. Section~\ref{sec:experimental-study} describes the experimental study, and Section~\ref{sec:conclusions} summarises the main conclusions. The eigenvalue solver and its validation are described in appendix~\ref{sec:validation}.

\section{Mathematical formulation}
\label{sec:formulation}
\begin{figure}[htpb]
\centering
    \includegraphics[width=\textwidth]{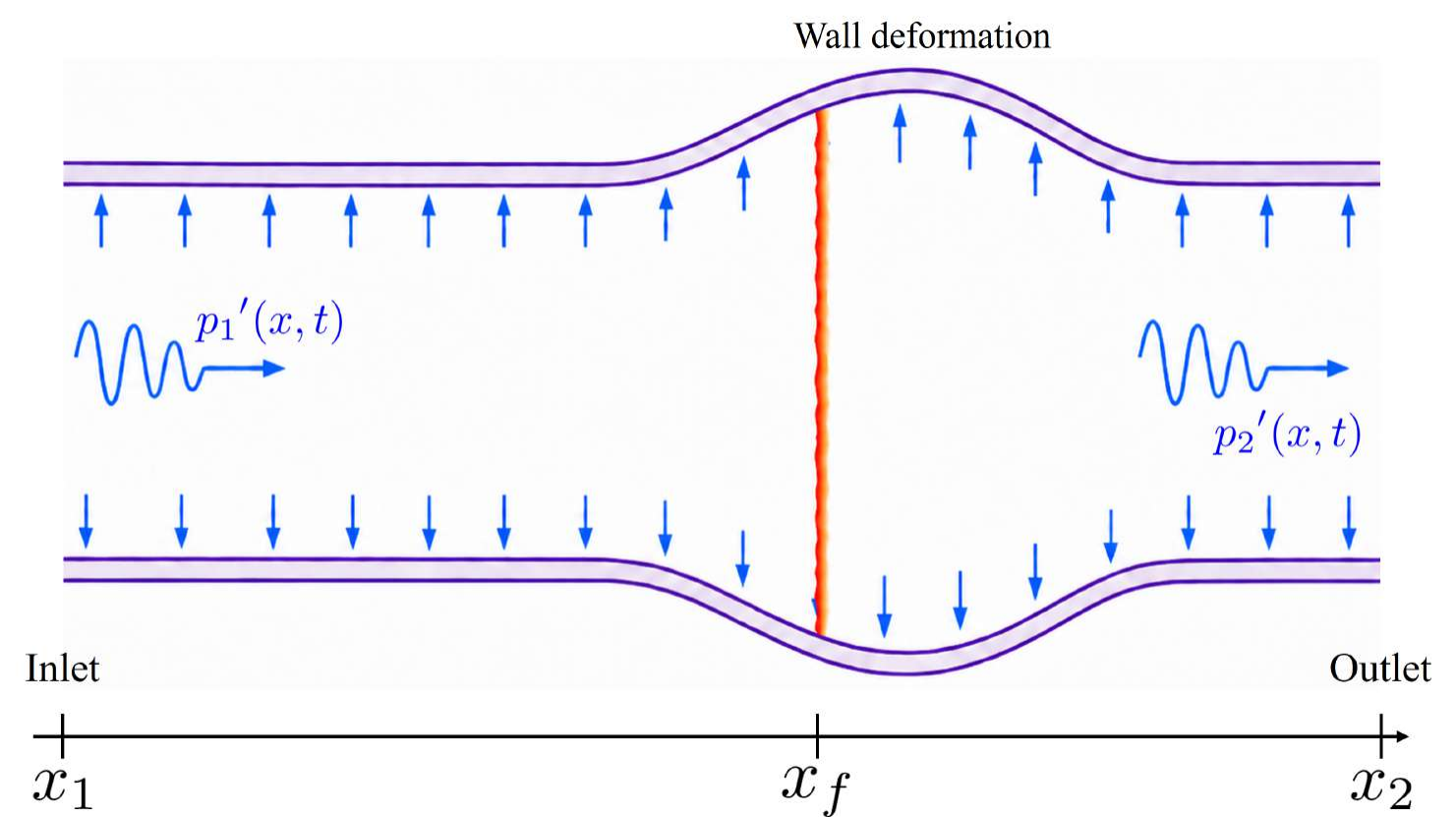}
    \caption{Schematic of the elastic combustor with pressure-induced wall deformation.}
    \label{Schematic}
\end{figure}

This study develops a one-dimensional low-order model for the thermoacoustic interaction of a compact flame in an elastic combustor. As shown in figure~\ref{Schematic}, the combustor extends from the inlet at $x_1$ to the outlet at $x_2$ and contains a premixed flame at $x_f$. The flame divides the combustor into upstream and downstream sections, both of which have the same undeformed cross-sectional area $A_0$.

Unlike a rigid-walled combustor, an elastic combustor exhibits two-way coupling among the acoustic field, the flame and the structure. Acoustic-pressure perturbations deform the structure, thereby changing the local flow area near the flame and modifying acoustic-wave propagation through the combustor. Conversely, upstream acoustic-velocity perturbations excite the flame response, producing unsteady heat release that feeds back into the acoustic field. The thermoacoustic dynamics of an elastic combustor are therefore governed by the coupled effects of acoustic propagation, unsteady heat release and structural deformation.

Based on these processes, the model incorporates acoustic propagation, flame response and structural deformation within a unified linear eigenvalue framework. The complex eigenvalues are obtained by formulating and solving the corresponding characteristic equation. The influence of structural elasticity and the resulting deformation on the eigenvalue locations is then examined to elucidate how acoustic--flame--structure coupling affects the thermoacoustic stability of the elastic combustor.

\subsection{One-dimensional acoustic equations for an elastic combustor}
\label{sec:flexible-acoustic-equations}

For combustor section $j$, the quasi-one-dimensional mass balance is
\begin{equation}
\frac{\partial(\rho_j A_j)}{\partial t}+\frac{\partial(\rho_j u_j A_j)}{\partial x}=0 .
\label{eq:flexible-mass-conservation}
\end{equation}
Neglecting viscous shear, axial body forces and higher-order projections of the wall motion onto the axial momentum balance, the momentum equation is
\begin{equation}
\rho_j\left(\frac{\partial u_j}{\partial t}+u_j\frac{\partial u_j}{\partial x}\right)+\frac{\partial p_j}{\partial x}=0 .
\label{eq:flexible-momentum-conservation}
\end{equation}
where $\rho_j(x,t)$, $u_j(x,t)$, $p_j(x,t)$ and $A_j(x,t)$ denote the instantaneous density, axial velocity, pressure and cross-sectional area of the elastic combustor, respectively. To derive the pressure-fluctuation equation, mean quantities are denoted by overbars and acoustic perturbations by primes, giving the decomposition
\begin{equation}
\rho_j=\bar\rho_j+\rho_j',
\qquad
u_j=\bar u_j+u_j',
\qquad
p_j=\bar p_j + p_j' ,
\qquad
A_j=\bar A_j + A_j' ,
\label{eq:flexible-perturbation-expansion}
\end{equation}
where $\bar\rho_j$, $\bar u_j$, $\bar p_j$ and $\bar A_j$ are the mean density, mean velocity, mean pressure and steady cross-sectional area in region $j$, while $\rho_j'$, $u_j'$, $p_j'$ and $A_j'$ are the corresponding density, velocity, pressure and area perturbations. The mean state is assumed to be axially uniform within each region, with $\bar A_j=A_0$, and the isentropic acoustic relation $\rho_j'=p_j'/\bar c_j^2$ is used. Substitution into equations~\eqref{eq:flexible-mass-conservation} and~\eqref{eq:flexible-momentum-conservation}, division of the linearised mass-conservation equation by $\bar\rho_jA_0$, and retention of first-order terms yield
\begin{equation}
\frac{1}{\bar\rho_j \bar c_j^2}\left(\frac{\partial}{\partial t}+\bar u_j\frac{\partial}{\partial x}\right)p_j'+\frac{\partial u_j'}{\partial x}
+
\left(\frac{\partial}{\partial t}+\bar u_j\frac{\partial}{\partial x}\right)\frac{A_j'}{A_0}=0 .
\label{eq:flexible-continuity-general}
\end{equation}
\begin{equation}
\bar\rho_j\left(\frac{\partial}{\partial t}+\bar u_j\frac{\partial}{\partial x}\right)u_j'+\frac{\partial p_j'}{\partial x}=0 .
\label{eq:flexible-momentum}
\end{equation}
where $\bar c_j$ is the mean speed of sound in region $j$. To close the acoustic equations, a quasi-static relation between the pressure perturbation and the relative cross-sectional-area perturbation in combustor section $j$ is defined as
\begin{equation}
A_j'/A_0=\mathcal C_{A,j}p_j' .
\label{eq:flexible-area-deformation-response}
\end{equation}
Here, $\mathcal C_{A,j}$ is the pressure-induced relative-area deformation coefficient of combustor section $j$, with units of $\mathrm{Pa}^{-1}$; it represents the relative change in cross-sectional area per unit pressure perturbation. Under the quasi-static approximation adopted here, $\mathcal C_{A,j}$ is treated as constant within each section. If structural inertia and damping are retained, the corresponding pressure--area deformation response becomes frequency dependent.

Substituting equation~\eqref{eq:flexible-area-deformation-response} into equation~\eqref{eq:flexible-continuity-general} combines the area perturbation with the pressure perturbation, giving
\begin{equation}
\left(\frac{1}{\bar\rho_j\bar c_j^2}+\mathcal C_{A,j}\right)\left(\frac{\partial}{\partial t}+\bar u_j\frac{\partial}{\partial x}\right)p_j'+
\frac{\partial u_j'}{\partial x}=0 .
\label{eq:flexible-continuity-deformation}
\end{equation}
This relation defines an effective speed of sound modified by pressure-induced structural deformation~\citep{Tijsseling1996},
\begin{equation}
\bar c_{e,j}=
\frac{\bar c_j}
{\left(1+\bar\rho_j \bar c_j^2\mathcal C_{A,j}\right)^{1/2}} .
\label{eq:flexible-effective-speed}
\end{equation}
Once $\mathcal C_{A,j}$ is specified by a structural model, $\bar c_{e,j}$ follows directly and closes the pressure- and velocity-perturbation equations in combustor section $j$:
\begin{equation}
\left(
\frac{\partial}{\partial t}
+
\bar u_j\frac{\partial}{\partial x}
\right)p_j'
+
\bar\rho_j \bar c_{e,j}^2
\frac{\partial u_j'}{\partial x}
=0 ,
\label{eq:flexible-pressure-equation}
\end{equation}
\begin{equation}
\bar\rho_j
\left(
\frac{\partial}{\partial t}
+
\bar u_j\frac{\partial}{\partial x}
\right)u_j'
+
\frac{\partial p_j'}{\partial x}
=0 .
\label{eq:flexible-velocity-equation}
\end{equation}
Equations~\eqref{eq:flexible-pressure-equation} and~\eqref{eq:flexible-velocity-equation} have the same form as the one-dimensional acoustic equations for a rigid-walled combustor, except that the thermodynamic speed of sound $\bar c_j$ is replaced by the effective speed of sound $\bar c_{e,j}$.

The perturbations are now assigned the time dependence $e^{st}$, such that
\begin{equation}
p_j'(x,t)=\hat p_j(x)e^{st},
\qquad
u_j'(x,t)=\hat u_j(x)e^{st}.
\end{equation}
where $s=\sigma+\mathrm{i}\omega$, and hats denote modal amplitudes. Equations~\eqref{eq:flexible-pressure-equation} and~\eqref{eq:flexible-velocity-equation} show that, within each combustor section of uniform mean flow, the acoustic field remains a superposition of downstream- and upstream-travelling waves. Taking the reference planes for the upstream and downstream wave amplitudes to be $x=x_1$ and $x=x_f$, respectively, the pressure amplitudes are
\begin{equation}
\begin{split}
\hat p_1(x)&=
A_1^+\exp\left[-\frac{s(x-x_1)}{\bar c_{e,1}+\bar u_1}\right]
+A_1^-\exp\left[\frac{s(x-x_1)}{\bar c_{e,1}-\bar u_1}\right],\\
\hat p_2(x)&=
A_2^+\exp\left[-\frac{s(x-x_f)}{\bar c_{e,2}+\bar u_2}\right]
+A_2^-\exp\left[\frac{s(x-x_f)}{\bar c_{e,2}-\bar u_2}\right].
\end{split}
\label{eq:flexible-wave-pressure}
\end{equation}
where $A_j^+$ and $A_j^-$ are the pressure-wave amplitudes travelling in the positive and negative $x$ directions, respectively, in combustor section $j$. The corresponding velocity-perturbation amplitudes are
\begin{equation}
\begin{split}
\hat u_1(x)&=
\frac{1}{\bar\rho_1 \bar c_{e,1}}
\left\{
A_1^+\exp\left[-\frac{s(x-x_1)}{\bar c_{e,1}+\bar u_1}\right]
-A_1^-\exp\left[\frac{s(x-x_1)}{\bar c_{e,1}-\bar u_1}\right]
\right\},\\
\hat u_2(x)&=
\frac{1}{\bar\rho_2 \bar c_{e,2}}
\left\{
A_2^+\exp\left[-\frac{s(x-x_f)}{\bar c_{e,2}+\bar u_2}\right]
-A_2^-\exp\left[\frac{s(x-x_f)}{\bar c_{e,2}-\bar u_2}\right]
\right\}.
\end{split}
\label{eq:flexible-wave-velocity}
\end{equation}
The acoustic propagation times in the elastic combustor from the inlet to the flame and from the flame to the outlet are therefore
\begin{equation}
\tau_{1e}^\pm=\frac{x_f-x_1}{\bar c_{e,1}\pm\bar u_1},
\qquad
\tau_{2e}^\pm=\frac{x_2-x_f}{\bar c_{e,2}\pm\bar u_2}.
\label{eq:flexible-propagation-times}
\end{equation}

\subsection{Low-order thermoacoustic model for a compact flame}
\label{sec:compact-flame-model}

Within the elastic combustor, the pressure and velocity perturbations at $x=x_f$ can be expressed in terms of the wave amplitudes as follows:
\begin{equation}
\begin{alignedat}{2}
\hat p_1 &=A_1^+e^{-\tau_{1e}^+s}+A_1^-e^{\tau_{1e}^-s},\qquad &\hat u_1 &=
\frac{
A_1^+e^{-\tau_{1e}^+s}
-A_1^-e^{\tau_{1e}^-s}
}{
\bar\rho_1\bar c_{e,1}
},
\\
\hat p_2 &=A_2^+ + A_2^-,\qquad &\hat u_2 &=
\frac{A_2^+-A_2^-}
{\bar\rho_2\bar c_{e,2}}.
\end{alignedat}
\label{eq:flame-pressure-velocity}
\end{equation}

The acoustic-wave relations in the elastic combustor must be supplemented by acoustic boundary conditions at the inlet and outlet. The inlet and outlet boundaries are represented by the pressure reflection coefficients $R_j$, giving, respectively,
\begin{equation}
A_1^+-R_1A_1^-=0 ,
\label{eq:inlet-reflection}
\end{equation}
\begin{equation}
-R_2e^{-\tau_{2e}^+s}A_2^++e^{\tau_{2e}^-s}A_2^-=0 .
\label{eq:outlet-reflection}
\end{equation}

The flame is treated as an acoustically compact element whose thickness is sufficiently small relative to the acoustic wavelength; its internal spatial structure therefore need not be resolved~\citep{Dowling1995}. The jumps in pressure and velocity perturbations across the flame are then determined by the linearised conservation of mass, momentum and total energy. For convenience, the jump operator is defined as
\[
[\phi]_1^2=\phi_2-\phi_1 .
\]
Because the two sides have the same undeformed nominal area $A_0$, linearisation about the mean state gives the mass, momentum and energy jump conditions, respectively,
\begin{equation}
\bar\rho_2\hat u_2+\bar u_2\frac{\hat p_2}{\bar c_2^2}-\bar\rho_1\hat u_1-\bar u_1\frac{\hat p_1}{\bar c_1^2}=0 .
\label{eq:linear-mass}
\end{equation}
\begin{equation}
[\hat p]_1^2+\bar\rho_1\bar u_1[\hat u]_1^2+[\bar u]_1^2\left(\bar\rho_1\hat u_1+\bar u_1\frac{\hat p_1}{\bar c_1^2}\right)=0 .
\label{eq:linear-momentum}
\end{equation}
\begin{equation}
\frac{\gamma A_0}{\gamma-1}\left[\bar p\hat u+\hat p\bar u\right]_1^2+\bar\rho_1\bar u_1A_0[\bar u\hat u]_1^2=\hat{\dot{Q}}-\bar{\dot{Q}}\frac{A_f'}{A_0}.
\label{eq:linear-energy}
\end{equation}
where $A_f^\prime$ denotes the area perturbation induced by structural deformation at the flame location, and $\gamma$ is the ratio of specific heats. The quantities $\bar{\dot{Q}}$ and $\hat{\dot{Q}}$ denote the mean heat-release rate and its perturbation amplitude, respectively.

To express the energy equation solely in terms of the acoustic-wave amplitudes, closure relations are required between $\hat{\dot{Q}}$, $A_f'$ and the acoustic perturbations. The heat-release-rate perturbation is related to the upstream velocity perturbation by
\begin{equation}
\frac{\hat{\dot{Q}}}{\bar{\dot{Q}}}=\mathcal F_u(s)\frac{\hat u_1}{\bar u_1},
\label{eq:flame-response}
\end{equation}
where $\mathcal F_u(s)$ is the flame transfer function~\citep{SchullerDuroxCandel2003}. The pressure-induced area perturbation at the flame location is defined as
\begin{equation}
\frac{A_f'}{A_0}=\mathcal G_e(s)\frac{\hat p_f}{\bar\rho_1\bar c_{e,1}\bar u_1},
\label{eq:structure-response}
\end{equation}
where $\mathcal G_e(s)$ is the dimensionless structural transfer function. The pressure input is taken as the upstream acoustic pressure at the flame, $\hat p_f=\hat p_1(x_f)$, representing the effective acoustic forcing on the elastic structure near the compact flame. 

Let $\mathcal C_{A,f}(s)$ denote the dimensional dynamic pressure-induced relative-area deformation coefficient at the flame, defined by $A_f'/A_0=\mathcal C_{A,f}(s)\hat p_f$. The two quantities then satisfy
\begin{equation}
\mathcal G_e(s)
=
\bar\rho_1\bar c_{e,1}\bar u_1\mathcal C_{A,f}(s).
\label{eq:structure-transfer-deformation-relation}
\end{equation}
Thus, $\mathcal C_{A,f}(s)$ describes the dimensional pressure--area response, whereas $\mathcal G_e(s)$ is the response normalised by the upstream pressure scale $\bar\rho_1\bar c_{e,1}\bar u_1$.

With these closure relations, the compact-flame conditions can be written entirely in terms of acoustic-wave amplitudes. Substituting equations~\eqref{eq:flexible-wave-pressure} and~\eqref{eq:flexible-wave-velocity} into the boundary conditions and linearised conservation equations gives the homogeneous linear system
\begin{equation}
\mathrm{M}(s)\bm A=0,
\qquad
\bm A=
\begin{bmatrix}
A_1^+ & A_1^- & A_2^+ & A_2^-
\end{bmatrix}^{T}.
\label{eq:matrix-system}
\end{equation}
where the coefficient matrix is
\begin{equation}
\resizebox{0.9\linewidth}{!}{$\displaystyle
\mathrm{M}(s)=
\begin{bmatrix}
1 & -R_1 & 0 & 0\\
\mathcal M_1e^{-\tau_{1e}^+s}
&
\mathcal M_2e^{\tau_{1e}^-s}
&
-\mathcal M_3
&
-\mathcal M_4\\
\left[\mathcal M_5-\theta\chi_1\mathcal G_e(s)+\theta\chi_1\mathcal F_u(s)\right]e^{-\tau_{1e}^+s}
&
-\left[\mathcal M_6+\theta\chi_1\mathcal G_e(s)+\theta\chi_1\mathcal F_u(s)\right]e^{\tau_{1e}^-s}
&
-\sqrt{\theta+1}\mathcal M_7
&
\sqrt{\theta+1}\mathcal M_8\\
0 & 0 & -R_2e^{-\tau_{2e}^+s} & e^{\tau_{2e}^-s}
\end{bmatrix}.
$}
\label{eq:complete-matrix}
\end{equation}
with
\[
\theta=\frac{\bar u_2-\bar u_1}{\bar u_1},
\qquad
\chi_j=\frac{\bar c_j}{\bar c_{e,j}}
\]
The coefficients $\mathcal M_i$ are given in appendix~\ref{app:matrix-coefficients}. The first and fourth rows of the matrix impose the inlet and outlet reflection conditions, respectively. The second row is the compact acoustic balance obtained from mass and momentum conservation, while the third row is the energy-conservation relation incorporating the flame response and deformation-induced area feedback.

This elastic thermoacoustic system has a non-trivial acoustic solution only when
\begin{equation}
\det\mathrm{M}(s)=0 .
\label{eq:characteristic-equation}
\end{equation}
The roots of equation~\eqref{eq:characteristic-equation} determine the linear stability of the elastic combustor: a mode grows exponentially and is unstable when $\Re(s)>0$, whereas it decays and is stable when $\Re(s)<0$.

\subsection[Reduced acoustic-structure model]{Reduced acoustic--structure model}
\label{sec:reduced-acoustic-structure-model}
The low-order model contains two related structural closure quantities. The quasi-static pressure-induced relative-area deformation coefficient $\mathcal C_{A,j}$ of each combustor section determines the effective speed of sound $\bar c_{e,j}$, whereas the dimensionless structural transfer function $\mathcal G_e(s)$ near the flame describes the feedback of the area perturbation on the energy jump condition. Both arise from the same pressure--area deformation response but have different dimensions and enter the model at different locations. Structural models are developed below for elastic combustors with circular, rectangular and square cross-sections. Their quasi-static limits are then obtained from the dynamic responses, thereby closing both the acoustic equations and the characteristic equation~\eqref{eq:characteristic-equation}.

\subsubsection{Circular combustors}

For an elastic combustor with a circular cross-section, the local deformation response of the cylindrical shell is described using a linear thin-shell approximation~\citep{Leissa1973} with the following assumptions:
\begin{itemize}
    \item the cylindrical shell is thin, $h_w/R\ll1$;
    \item the deformation is small and axisymmetric, $|w|\ll R$;
    \item the material is homogeneous, isotropic and linearly elastic;
    \item transverse shear deformation and thickness variation are neglected;
    \item finite-length and boundary effects enter only through the admissible axial wavenumbers.
\end{itemize}

For an elastic combustor with a circular cross-section, a first-order expansion of the instantaneous radius, $R+w(x,t)$, at the flame location yields
\begin{equation}
A_f(t)=\pi(R+w)^2
\simeq
\pi R^2+2\pi Rw .
\label{eq:circular-area}
\end{equation}
The corresponding first-order area perturbation is
\begin{equation}
\frac{A_f'}{A_0}
\simeq
\frac{2w}{R}.
\label{eq:circular-area-perturbation}
\end{equation}

Retaining radial inertia, structural damping, axial bending and the restoring force due to the circumferential shell stress, the local radial dynamics of the cylindrical shell are governed by
\begin{equation}
\rho_Lh_w\frac{\partial^2w}{\partial t^2}+C_w\frac{\partial w}{\partial t}+\mathcal D\frac{\partial^4w}{\partial x^4}
+\frac{\mathcal K}{R^2}w
=p_f'(x,t).
\label{eq:cylindrical-shell-dynamics}
\end{equation}
where $R$ is the undeformed combustor radius, $A_0=\pi R^2$ is the nominal cross-sectional area, and $w(x,t)$ is the radial displacement of the cylindrical shell. The shell thickness and material density are $h_w$ and $\rho_L$, respectively; $C_w$ is the effective structural damping coefficient per unit area; and $p_f'(x,t)$ is the local acoustic pressure acting on the cylindrical shell at the flame. The Young's modulus and Poisson ratio of the shell material are $E$ and $\nu$, respectively. The circumferential shell stiffness and axial bending stiffness are
\[
\mathcal K=\frac{Eh_w}{1-\nu^2},
\qquad
\mathcal D=\frac{Eh_w^3}{12(1-\nu^2)} ,
\]
The cylindrical-shell dynamics are expanded using the modal representation
\begin{equation}
w(x,t)=\hat w e^{st-i\lambda x},
\qquad
p_f'(x,t)=\hat p_f e^{st-i\lambda x},
\label{eq:circular-modal-form}
\end{equation}
where $\lambda$ is the axial structural wavenumber. Equation~\eqref{eq:cylindrical-shell-dynamics} then gives
\begin{equation}
\left(\rho_Lh_ws^2+C_ws+\mathcal D\lambda^4+\frac{\mathcal K}{R^2}\right)\hat w=\hat p_f .
\label{eq:circular-modal-response}
\end{equation}
Combining equations~\eqref{eq:circular-modal-response} and~\eqref{eq:circular-area-perturbation} gives the pressure--area deformation response of the circular combustor,
\begin{equation}
\frac{A_f'}{A_0}=\frac{2}{R}\frac{\hat p_f}{\rho_Lh_ws^2+C_ws+\mathcal D\lambda^4+\mathcal K/R^2}.
\label{eq:circular-area-response}
\end{equation}
Comparison with equation~\eqref{eq:structure-response} then gives the structural transfer function for the circular combustor,
\begin{equation}
\mathcal G_{\mathrm c}(s)=\frac{2\bar\rho_1\bar c_{e,1}\bar u_1}{R}\frac{1}{\rho_Lh_ws^2+C_ws+\mathcal D\lambda^4+\mathcal K/R^2}.
\label{eq:circular-structure-transfer}
\end{equation}
where the subscript $\mathrm c$ denotes a circular combustor. This dynamic pressure--area deformation response is governed jointly by radial inertia, structural damping, axial bending and circumferential shell stiffness. The wavenumber $\lambda$ accounts for the finite length of the elastic combustor section and its boundary conditions.

In the undamped quasi-static limit, inertia, damping and axial bending may be neglected. Equation~\eqref{eq:circular-structure-transfer} then reduces to
\begin{equation}
\mathcal G_{\mathrm c,0}
\simeq
2(1-\nu^2)
\frac{\bar\rho_1\bar c_{e,1}\bar u_1}{E}
\frac{R}{h_w}.
\label{eq:circular-quasi-static-transfer}
\end{equation}
This limit shows that the quasi-static pressure-induced deformation response of the cylindrical shell increases with $R/h_w$ and decreases with $E$.

\subsubsection{Rectangular and square combustors}

Elastic combustors with rectangular and square cross-sections are considered next. Their boundaries are represented by flat plate walls~\citep{TimoshenkoWoinowskyKrieger1959}, subject to the following assumptions:
\begin{itemize}
    \item the thickness of each flat plate wall is small relative to its span;
    \item the normal displacement of each flat plate wall is small relative to its span;
    \item the material is homogeneous, isotropic and linearly elastic;
    \item transverse shear deformation and thickness variation are neglected;
    \item the response of each flat plate wall is governed by bending, inertia and damping;
    \item boundary effects enter through the axial wavenumber and the spanwise deformation coefficients.
\end{itemize}

For a rectangular combustor, let the width and height of the undeformed cross-section be $a$ and $b$, respectively. The top and bottom flat plate walls have span $a$, and the side flat plate walls have span $b$. For any flat plate wall of span $\ell$, the area perturbation is characterised by its spanwise-averaged displacement,
\begin{equation}
\left\langle w_\ell \right\rangle=\frac{1}{\ell}\int_0^\ell w_\ell(x,\eta,t)\,\mathrm d\eta .
\label{eq:wall-average-displacement}
\end{equation}
where $w_\ell(x,\eta,t)$ is the normal displacement of a flat plate wall of span $\ell$, and $\eta$ is the spanwise coordinate. The flame-zone area is determined by the deformed width and height. Retaining only terms of first order in the displacement of the flat plate walls gives
\begin{equation}
A_f(t)=\left(a+2\left\langle w_b\right\rangle\right)\left(b+2\left\langle w_a\right\rangle\right)\simeq ab
+2a\left\langle w_a\right\rangle
+2b\left\langle w_b\right\rangle .
\label{eq:rectangular-area}
\end{equation}
Hence, the first-order area perturbation at the flame location satisfies
\begin{equation}
\frac{A_f'}{A_0}=\frac{2\left\langle w_a\right\rangle}{b}+\frac{2\left\langle w_b\right\rangle}{a}.
\label{eq:rectangular-area-perturbation}
\end{equation}
For each flat plate wall, neglecting mid-plane stretching, the local response is governed by normal inertia, structural damping, and axial and spanwise bending:
\begin{equation}
\rho_Lh_w\frac{\partial^2w_\ell}{\partial t^2}+C_\ell\frac{\partial w_\ell}{\partial t}+\mathcal D_p\left(\frac{\partial^2}{\partial x^2}
+\frac{\partial^2}{\partial \eta^2}\right)^2w_\ell=p_f'(x,t),\qquad\ell=a,b,
\label{eq:flat-plate-wall-dynamics}
\end{equation}
Here, $A_0=ab$ is the nominal cross-sectional area; setting $a=b=d$ gives a square combustor. The quantity $C_\ell$ is the effective damping coefficient per unit area, and $\mathcal D_p$ is the plate bending stiffness, defined as
\begin{equation}
\mathcal D_p=\frac{Eh_w^3}{12(1-\nu^2)} .
\label{eq:plate-bending-stiffness}
\end{equation}
The dynamics of the flat plate walls are further expanded in the form
\begin{equation}
w_\ell(x,\eta,t)=\tilde w_\ell(\eta)e^{st-i\lambda x},
\qquad
p_f'(x,t)=\hat p_f e^{st-i\lambda x},
\label{eq:rectangular-modal-form}
\end{equation}
If the spanwise boundaries are approximated as simply supported and the pressure within the elastic combustor is assumed to be approximately uniform across the span, only the odd spanwise modes are excited. It follows that
\begin{equation}
\left\langle \hat w_\ell \right\rangle
=
\mathcal H_\ell(\lambda,s)\hat p_f ,
\label{eq:wall-deformation-definition}
\end{equation}
where
\begin{equation}
\mathcal H_\ell(\lambda,s)=\sum_{q=1,3,5,\ldots}\frac{8}{(q\pi)^2\left[\rho_Lh_ws^2+C_\ell s+\mathcal D_p
\left(\lambda^2+\frac{q^2\pi^2}{\ell^2}\right)^2\right]} .
\label{eq:wall-deformation}
\end{equation}
Equation~\eqref{eq:wall-deformation} gives the dynamic mean deformation of a single flat plate wall of span $\ell$. Substituting it into equation~\eqref{eq:rectangular-area-perturbation} and comparing with equation~\eqref{eq:structure-response} gives the structural transfer function for the rectangular combustor,
\begin{equation}
\mathcal G_{\mathrm r}(s)=\bar\rho_1\bar c_{e,1}\bar u_1\left[\frac{2}{b}\mathcal H_a(\lambda,s)+\frac{2}{a}\mathcal H_b(\lambda,s)\right].
\label{eq:rectangular-structure-transfer}
\end{equation}
This response is the sum of the mean deformations of the top, bottom and side flat plate walls.

In the quasi-static limit, inertia, damping and axial-propagation effects can be neglected, and the mean displacement of a single flat plate wall of span $\ell$ is
\begin{equation}
\left\langle w_\ell\right\rangle
=
\psi_\ell
\frac{p_f'\ell^4}{\mathcal D_p},
\label{eq:plate-quasi-static-average}
\end{equation}
where $\psi_\ell$ is the spanwise boundary-deformation coefficient. For simply supported and clamped boundaries, $\psi_\ell=1/120$ and $\psi_\ell=1/720$, respectively. Equations~\eqref{eq:rectangular-area-perturbation} and~\eqref{eq:plate-quasi-static-average} then give the quasi-static transfer function for the rectangular combustor,
\begin{equation}
\mathcal G_{\mathrm r,0}=24(1-\nu^2)\frac{\bar\rho_1\bar c_{e,1}\bar u_1}{Eh_w^3}\left(\psi_a\frac{a^4}{b}+\psi_b\frac{b^4}{a}\right).
\label{eq:rectangular-quasi-static-transfer}
\end{equation}

For a square combustor, $a=b=d$. If all four flat plate walls have the same boundary-deformation coefficient, $\psi_a=\psi_b=\psi$, equation~\eqref{eq:rectangular-quasi-static-transfer} reduces to
\begin{equation}
\mathcal G_{\mathrm{sq},0}=48\psi(1-\nu^2)\frac{\bar\rho_1\bar c_{e,1}\bar u_1}{E}\frac{d^3}{h_w^3}.
\label{eq:square-quasi-static-transfer}
\end{equation}

The geometry-dependent quasi-static structural transfer function can therefore be written in the unified form
\begin{equation}
\mathcal G_{g,0}
=
\begin{cases}
\mathcal G_{\mathrm c,0}, & g=\mathrm{c},\\[3pt]
\mathcal G_{\mathrm r,0}, & g=\mathrm{r},\\[3pt]
\mathcal G_{\mathrm{sq},0}, & g=\mathrm{sq},
\end{cases}
\label{eq:geometry-dependent-structure-transfer}
\end{equation}
where $g=\mathrm{c}$, $\mathrm{r}$ and $\mathrm{sq}$ denote circular, rectangular and square combustors, respectively. For a given cross-sectional geometry, the general dynamic transfer function near the flame is $\mathcal G_e(s)=\mathcal G_g(s)$. In the quasi-static limit,
\begin{equation}
\mathcal G_e(s)
\simeq
\mathcal G_{g,0}
=
\bar\rho_1\bar c_{e,1}\bar u_1\mathcal C_{A,g},
\label{eq:quasi-static-transfer-deformation-relation}
\end{equation}
where $\mathcal C_{A,g}$ is the quasi-static pressure-induced relative-area deformation coefficient for geometry $g$. The area-deformation responses derived above for circular, rectangular and square combustors give the explicit expression
\begin{equation}
\mathcal C_{A,g}
=
\frac{A_f'/A_0}{\hat p_f}
=
\frac{\mathcal G_{g,0}}
{\bar\rho_1\bar c_{e,1}\bar u_1}
=
\begin{cases}
2(1-\nu^2)\dfrac{R}{Eh_w},
& g=\mathrm{c},\\[1.0em]
\dfrac{24(1-\nu^2)}{Eh_w^3}
\left(
\psi_a\dfrac{a^4}{b}
+
\psi_b\dfrac{b^4}{a}
\right),
& g=\mathrm{r},\\[1.0em]
\dfrac{48\psi(1-\nu^2)}{E}
\dfrac{d^3}{h_w^3},
& g=\mathrm{sq}.
\end{cases}
\label{eq:geometry-dependent-area-deformation}
\end{equation}
 If the upstream and downstream combustor sections have the same cross-sectional geometry, material, wall thickness and structural constraints, then
\begin{equation}
\mathcal C_{A,1}
\simeq
\mathcal C_{A,2}
\simeq
\mathcal C_{A,g}.
\label{eq:section-area-deformation-closure}
\end{equation}
The analysis also gives $\mathcal G_{g,0}\propto h_w^{-3}$ for square and rectangular combustors, compared with $\mathcal G_{g,0}\propto h_w^{-1}$ for a circular combustor. The pressure--area deformation response of a thin-walled rectangular or square combustor is therefore stronger than that of a circular combustor.

\subsection{Thermoacoustic characteristic equation in an elastic combustor}
\label{sec:elastic-characteristic-equation}
With the structural closure specified, matrix~\eqref{eq:complete-matrix} can be simplified under the low-Mach assumption to obtain a characteristic equation suitable for theoretical analysis. The upstream and downstream Mach numbers, $M_j$, are assumed to be close to zero,
\begin{equation}
M_1 = \bar u_1 /\bar c_ 1 \simeq 0 \nonumber,
\qquad
M_2 = \bar u_2 /\bar c_ 2 \simeq 0 \nonumber.
\label{eq:low-mach-limit}
\end{equation}
In this limit, convective corrections due to the mean flow are negligible, and the matrix coefficients satisfy
\begin{align}
\mathcal M_1,\mathcal M_2,\mathcal M_3,\mathcal M_4\rightarrow1,\nonumber\\
\mathcal M_5,\mathcal M_6\rightarrow \chi_1,\nonumber\\
\mathcal M_7,\mathcal M_8\rightarrow \chi_2.\nonumber
\label{eq:low-mach-coefficients}
\end{align}
The upstream and downstream acoustic propagation times reduce to
\begin{equation}
\tau_{1e}=\frac{x_f-x_1}{\bar c_{e,1}},
\qquad
\tau_{2e}=\frac{x_2-x_f}{\bar c_{e,2}}.
\label{eq:low-mach-time-delay}
\end{equation}
In addition, the combustor sections on both sides of the flame are assumed to have the same elastic structure, and the mean pressures are taken to be approximately equal, such that
\begin{equation}
\frac{\chi_2}{\chi_1}
=
\frac{\bar c_2/\bar c_{e,2}}{\bar c_1/\bar c_{e,1}}
=
\left[
\frac{
1+\gamma\bar p_2\mathcal C_{A,2}
}{
1+\gamma\bar p_1\mathcal C_{A,1}
}
\right]^{1/2}
\simeq 1.
\end{equation}
The homogeneous matrix can therefore be written as
\begin{equation}
\resizebox{0.9\linewidth}{!}{$\displaystyle
\mathrm{M}(s)
=
\begin{bmatrix}
1 & -R_1 & 0 & 0\\
e^{-\tau_{1e}s}
&
e^{\tau_{1e}s}
&
-1
&
-1\\
\left[
1-\theta\mathcal G_e(s)+\theta\mathcal F_u(s)
\right]e^{-\tau_{1e}s}
&
-\left[
1+\theta\mathcal G_e(s)+\theta\mathcal F_u(s)
\right]e^{\tau_{1e}s}
&
-\sqrt{\theta+1}
&
\sqrt{\theta+1}\\
0 & 0 & -R_2e^{-\tau_{2e}s} & e^{\tau_{2e}s}
\end{bmatrix}.
$}
\label{eq:low-mach-matrix}
\end{equation}
Finally, expansion of the determinant gives the thermoacoustic characteristic equation under low-Mach conditions,
\begin{equation}
\frac{
\Pi_+(s)R_1E_1^+
-\Pi_-(s)E_1^-
}
{
R_1E_1^+
+E_1^-
}
=
\sqrt{\theta+1}
\frac{
1-\mathcal R_2(s)
}
{
1+\mathcal R_2(s)
}.
\label{eq:low-mach-explicit-characteristic}
\end{equation}
where $E_1^+$ and $E_1^-$ are the propagation factors for the downstream- and upstream-travelling waves, respectively, and $\mathcal R_2(s)$ is the effective outlet reflection factor including the downstream round-trip propagation phase. These quantities are defined as
\begin{equation}
E_1^+=e^{-\tau_{1e}s},
\qquad
E_1^-=e^{\tau_{1e}s},
\qquad
\mathcal R_2(s)=R_2e^{-2\tau_{2e}s}.
\label{eq:propagation-reflection-factors}
\end{equation}
$\Pi_+(s)$ and $\Pi_-(s)$ are defined as
\begin{equation}
\Pi_+(s)
=
1-\theta\mathcal G_e(s)+\theta\mathcal F_u(s),
\qquad
\Pi_-(s)
=
1+\theta\mathcal G_e(s)+\theta\mathcal F_u(s).
\label{eq:effective-energy-coefficients}
\end{equation}
Equation~\eqref{eq:low-mach-explicit-characteristic} retains, in compact form, inlet and outlet reflections, flame response, deformation-induced area feedback, and the influence of structural deformation on the acoustic propagation phase. The flame response $\mathcal F_u(s)$ and structural response $\mathcal G_e(s)$ enter the energy jump condition through $\Pi_+(s)$ and $\Pi_-(s)$, while the effective speed of sound $\bar c_{e,j}$ changes the acoustic propagation time and phase through $\tau_{j,e}$. Together, these effects determine the growth rate and oscillation frequency of the eigenvalue $s$.

\section{Theoretical analysis}
\label{sec:theory}

The preceding section established a low-order characteristic equation for the coupled acoustics, flame and structure in an elastic combustor, in which wall deformation enters through the structural transfer function $\mathcal G_e(s)$ and the propagation delay $\tau_{j,e}$. This section uses that equation to analyse how the structural deformation response modifies the stability of the thermoacoustic modes. The analysis is based on the low-Mach and quasi-static approximations.

Two cases are considered. First, end reflections are removed to determine how the wall-deformation response affects the intrinsic flame modes and to obtain explicit expressions for their growth rates and critical wall thicknesses. Inlet and outlet reflections are then restored, a unified characteristic equation is formulated for the four closed/open boundary combinations, and linear analysis is used to determine the first-order effect of the quasi-static structural deformation response on the growth rates of the acoustic modes.

\subsection{Stability of intrinsic flame modes}
\label{sec:intrinsic-modes}

Consider first the intrinsic flame modes in the absence of acoustic feedback from the boundaries~\citep{HoeijmakersEtAl2014,EmmertBombergPolifke2015}. Neither the inlet nor the outlet then returns a reflected wave to the flame, so that
\begin{equation}
R_1=0,
\qquad
R_2=0,
\qquad
\mathcal R_2(s)=0 .
\label{eq:no-reflection-limit}
\end{equation}
Substitution of equation~\eqref{eq:no-reflection-limit} into the low-Mach characteristic equation~\eqref{eq:low-mach-explicit-characteristic} gives
\begin{equation}
1+\sqrt{\theta+1}
+\theta\mathcal F_u(s)
+\theta\mathcal G_e(s)
=0 .
\label{eq:intrinsic-characteristic-general}
\end{equation}
Using an $n$--$\tau$ flame transfer function~\citep{DowlingStow2003,SchullerPoinsotCandel2020},
\begin{equation}
\mathcal F_u(s)=n e^{-s\tau_f},
\label{eq:n-tau-ftf}
\end{equation}
where $n$ is the heat-release gain and $\tau_f$ is the flame time delay, the characteristic equation without reflections becomes
\begin{equation}
1+\sqrt{\theta+1}+\theta \mathcal G_e+\theta n e^{-s\tau_f}=0 .
\label{eq:intrinsic-ntau-characteristic}
\end{equation}
The roots of equation~\eqref{eq:intrinsic-ntau-characteristic} are
\begin{equation}
s_k
=
\frac{1}{\tau_f}
\ln
\left(
\frac{\theta n}{1+\sqrt{\theta+1}+\theta \mathcal G_e}
\right)
-
i\frac{(2k+1)\pi}{\tau_f},
\qquad
k\in\mathbb Z .
\label{eq:intrinsic-roots}
\end{equation}
The corresponding modal growth rate is
\begin{equation}
\sigma
=
\frac{1}{\tau_f}
\ln
\left(
\frac{\theta n}{1+\sqrt{\theta+1}+\theta \mathcal G_e}
\right).
\label{eq:intrinsic-growth-rate}
\end{equation}
Linear stability requires $\sigma<0$, equivalently
\begin{equation}
\frac{\theta n}{1+\sqrt{\theta+1}+\theta \mathcal G_e} < 1 .
\label{eq:intrinsic-stability-condition}
\end{equation}
A positive $\mathcal G_e$ always increases the denominator on the left-hand side of equation~\eqref{eq:intrinsic-stability-condition}, thereby making the stability condition easier to satisfy and reducing the growth rate of the intrinsic flame mode in the absence of reflections. Furthermore, for given $n$ and $\theta$, if $\theta n>1+\sqrt{\theta+1}$, equations~\eqref{eq:intrinsic-stability-condition} and~\eqref{eq:geometry-dependent-structure-transfer} yield a critical wall thickness below which the intrinsic mode always remains stable. The critical thicknesses for combustors of different cross-sections are
\begin{equation}
h_{\mathrm{cr},g}
=
\begin{cases}
\dfrac{
2\theta(1-\nu^2)\bar\rho_1\bar c_{e,1}\bar u_1R
}
{
E(\theta n-1-\sqrt{\theta+1})
},
& g=\mathrm{c},\\[1.0em]
\left[
\dfrac{
24\theta(1-\nu^2)
\bar\rho_1\bar c_{e,1}\bar u_1
\left(
\psi_a\dfrac{a^4}{b}
+
\psi_b\dfrac{b^4}{a}
\right)}
{E(\theta n-1-\sqrt{\theta+1})}
\right]^{1/3},
& g=\mathrm{r},\\[1.0em]
\left[
\dfrac{
48\psi\theta(1-\nu^2)
\bar\rho_1\bar c_{e,1}\bar u_1
d^3}
{E(\theta n-1-\sqrt{\theta+1})}
\right]^{1/3},
& g=\mathrm{sq}.
\end{cases}
\label{eq:critical-thickness}
\end{equation}
The model also gives explicit wall-thickness scalings: the pressure-induced area deformation scales as $h_w^{-1}$ for a circular combustor and as $h_w^{-3}$ for rectangular and square thin-walled combustors.

\subsection{Stability of acoustic modes with end reflections}
\label{sec:reflected-modes}
The case with inlet and outlet reflections is considered next~\citep{EmmertEtAl2017,Silva2023}. For notational convenience, the first subscript denotes the inlet boundary and the second the outlet boundary. The symbols “$\mathrm{c}$” and “$\mathrm{o}$” denote a rigid closed end and an open pressure-release end, respectively. A closed end imposes zero velocity perturbation and has a pressure reflection coefficient of $+1$, whereas an open end imposes zero pressure perturbation and has a pressure reflection coefficient of $-1$. Hence,
\begin{equation}
R_1^{(\mathrm{c})}=1,
\qquad
R_1^{(\mathrm{o})}=-1,
\qquad
R_2^{(\mathrm{c})}=1,
\qquad
R_2^{(\mathrm{o})}=-1 .
\label{eq:reflection-coefficients}
\end{equation}
At the outlet, the phase lag from the flame to the boundary is defined as:
\begin{equation}
\mathcal R_2^{(\mathrm{c})}(s)=e^{-2\tau_{2e}s},
\qquad
\mathcal R_2^{(\mathrm{o})}(s)=-e^{-2\tau_{2e}s}.
\label{eq:effective-outlet-reflection}
\end{equation}

Substituting equations~\eqref{eq:reflection-coefficients} and~\eqref{eq:effective-outlet-reflection} into equation~\eqref{eq:low-mach-explicit-characteristic}, together with
\begin{equation}
\mathcal F_u(s)=ne^{-s\tau_f},
\qquad
\mathcal G_e(s)\simeq\mathcal G_{g,0},
\label{eq:reflected-approximations}
\end{equation}
allows the four combinations of end reflections to be expressed by a unified characteristic equation. For brevity, define
\begin{equation}
H_{\mathrm{c}}(z)=\tanh z,
\qquad
H_{\mathrm{o}}(z)=\coth z .
\label{eq:H-functions}
\end{equation}
The characteristic equation for the reflected modes under the low-Mach and quasi-static approximations can then be written as
\begin{equation}
D_{ij}(s,\mathcal G_{g,0})
=
\left[
1+\theta ne^{-s\tau_f}
\right]H_{i}(\tau_{1e}s)
+
\sqrt{\theta+1}H_{j}(\tau_{2e}s)
+
\theta\mathcal G_{g,0}
=0,
\label{eq:reflected-unified-characteristic}
\end{equation}
where $i$ denotes the inlet boundary type and $j$ the outlet boundary type. Expanding equation~\eqref{eq:reflected-unified-characteristic} gives
\begin{equation}
\begin{aligned}
D_{\mathrm{cc}}(s,\mathcal G_{g,0})
&=
\left[1+\theta ne^{-s\tau_f}\right]\tanh(\tau_{1e}s)
+\sqrt{\theta+1}\tanh(\tau_{2e}s)+\theta\mathcal G_{g,0}=0,\\
D_{\mathrm{co}}(s,\mathcal G_{g,0})
&=
\left[1+\theta ne^{-s\tau_f}\right]\tanh(\tau_{1e}s)
+\sqrt{\theta+1}\coth(\tau_{2e}s)+\theta\mathcal G_{g,0}=0,\\
D_{\mathrm{oc}}(s,\mathcal G_{g,0})
&=
\left[1+\theta ne^{-s\tau_f}\right]\coth(\tau_{1e}s)
+\sqrt{\theta+1}\tanh(\tau_{2e}s)+\theta\mathcal G_{g,0}=0,\\
D_{\mathrm{oo}}(s,\mathcal G_{g,0})
&=
\left[1+\theta ne^{-s\tau_f}\right]\coth(\tau_{1e}s)
+\sqrt{\theta+1}\coth(\tau_{2e}s)+\theta\mathcal G_{g,0}=0 .
\end{aligned}
\label{eq:reflected-four-characteristics}
\end{equation}
The four lines of equation~\eqref{eq:reflected-four-characteristics} correspond, from top to bottom, to the closed--closed, closed--open, open--closed and open--open boundary combinations.

To isolate the contribution of the structural deformation response to the thermoacoustic-mode growth rate, the rigid-wall thermoacoustic root, with the flame response retained, is used as the reference state. Let
\begin{equation}
D_{ij}(s_0,0)=0,
\qquad
s_0=\sigma_0+\mathrm{i}\omega_0,
\label{eq:rigid-thermoacoustic-root}
\end{equation}
where $s_0$ is the rigid-wall thermoacoustic root for the corresponding boundary conditions.

Under the assumption that direct area feedback dominates the first-order corrections associated with acoustic-impedance and effective-sound-speed-induced phase variations, the acoustic terms are frozen at their rigid-wall values, whereas the flame-delay factor retains its dependence on \(s\). The perturbed characteristic equation is therefore
\begin{equation}
\left[
1+\theta ne^{-s\tau_f}
\right]H_i(\tau_{1e}s_0)
+
\sqrt{\theta+1}H_j(\tau_{2e}s_0)
+
\theta\delta \mathcal G
=0 .
\label{eq:frozen-impedance-characteristic}
\end{equation}
The rigid-wall root condition is
\begin{equation}
\left[
1+\theta ne^{-s_0\tau_f}
\right]H_i(\tau_{1e}s_0)
+
\sqrt{\theta+1}H_j(\tau_{2e}s_0)
=0 .
\label{eq:rigid-root-condition}
\end{equation}
Subtracting these two equations and using the identity supplied by the rigid-wall root condition,
\begin{equation}
\theta n e^{-s_0\tau_f}H_i(\tau_{1e}s_0)
=
-\mathcal H_{ij}(s_0),
\label{eq:rigid-root-identity}
\end{equation}
gives
\begin{equation}
e^{-(s-s_0)\tau_f}
=
1+
\frac{\theta\delta \mathcal G}{\mathcal H_{ij}(s_0)} .
\label{eq:elastic-root-exponential}
\end{equation}
where
\begin{equation}
\mathcal H_{ij}(s_0)
=
H_i(\tau_{1e}s_0)
+
\sqrt{\theta+1}H_j(\tau_{2e}s_0).
\label{eq:H-ab-definition}
\end{equation}
Taking the logarithm of both sides gives
\begin{equation}
s(\delta \mathcal G)
=
s_0
-
\frac{1}{\tau_f}
\ln
\left[
1+
\frac{\theta\delta \mathcal G}{\mathcal H_{ij}(s_0)}
\right].
\label{eq:elastic-root-frozen}
\end{equation}
The variation of the growth rate with the deformation-response perturbation is therefore
\begin{equation}
\sigma(\delta \mathcal G)
=
\sigma_0
-
\frac{1}{\tau_f}
\ln
\left|
1+
\frac{\theta\delta \mathcal G}{\mathcal H_{ij}(s_0)}
\right|.
\label{eq:elastic-growth-rate-frozen}
\end{equation}

Consider first an unstable rigid-wall thermoacoustic root, $\sigma_0>0$. Both $\tau_{1e}s_0$ and $\tau_{2e}s_0$ then lie in the right half of the complex plane. Since $H_{\mathrm c}=\tanh$ and $H_{\mathrm o}=\coth$, it follows that, for either closed or open inlet and outlet boundaries,
\begin{equation}
\operatorname{Re}\mathcal H_{ij}(s_0)>0,
\qquad
\operatorname{Re}\left[\frac{1}{\mathcal H_{ij}(s_0)}\right]>0 .
\label{eq:H-positive-real-part}
\end{equation}
Thus, for any $\delta \mathcal G>0$,
\begin{equation}
\left|
1+
\frac{\theta\delta \mathcal G}{\mathcal H_{ij}(s_0)}
\right|^2
=
1
+2\theta\delta \mathcal G
\operatorname{Re}\left[\frac{1}{\mathcal H_{ij}(s_0)}\right]
+
\frac{\theta^2\delta \mathcal G^2}{|\mathcal H_{ij}(s_0)|^2}
>1 .
\label{eq:unstable-modulus-larger-than-one}
\end{equation}
Hence, $\ln|1+\theta\delta \mathcal G/\mathcal H_{ij}(s_0)|>0$, and equation~\eqref{eq:elastic-growth-rate-frozen} gives
\begin{equation}
\sigma(\delta \mathcal G)<\sigma_0 .
\label{eq:structure-stabilizing-derivative}
\end{equation}
Thus, for a thermoacoustic root that is unstable under rigid-wall conditions, wall deformation reduces the growth rate and therefore has a stabilising effect. This stabilising effect weakens as the flame time delay increases.

Consider next a stable rigid-wall thermoacoustic root, $\sigma_0<0$. In this case, $\tau_{1e}s_0$ and $\tau_{2e}s_0$ lie in the left half of the complex plane, and
\begin{equation}
\operatorname{Re}\mathcal H_{ij}(s_0)<0 .
\label{eq:H-negative-real-part}
\end{equation}
Furthermore,
\begin{equation}
\left|
1+
\frac{\theta\delta \mathcal G}{\mathcal H_{ij}(s_0)}
\right|^2
-1
=
\frac{\theta\delta \mathcal G\left(2\operatorname{Re}\mathcal H_{ij}(s_0)+\theta\delta \mathcal G\right)}
{|\mathcal H_{ij}(s_0)|^2}.
\label{eq:stable-root-modulus}
\end{equation}
Because $\operatorname{Re}\mathcal H_{ij}(s_0)<0$, the sign of the preceding expression depends on $2\operatorname{Re}\mathcal H_{ij}(s_0)+\theta\delta \mathcal G$. When
\begin{equation}
0<\theta\delta \mathcal G<-2\operatorname{Re}\mathcal H_{ij}(s_0),
\label{eq:stable-root-growth-increase-condition}
\end{equation}
then $|1+\theta\delta \mathcal G/\mathcal H_{ij}(s_0)|<1$, and hence
\begin{equation}
\sigma(\delta \mathcal G)>\sigma_0 .
\label{eq:stable-root-growth-increase}
\end{equation}
Thus, for an already stable root with sufficiently negative $\operatorname{Re}\mathcal H_{ij}(s_0)$, wall deformation moves the growth rate from a more negative value towards zero. Conversely, when
\begin{equation}
\theta\delta \mathcal G>-2\operatorname{Re}\mathcal H_{ij}(s_0),
\label{eq:stable-root-growth-decrease-condition}
\end{equation}
then $|1+\theta\delta \mathcal G/\mathcal H_{ij}(s_0)|>1$, so that
\begin{equation}
\sigma(\delta \mathcal G)<\sigma_0 .
\label{eq:stable-root-growth-decrease}
\end{equation}
Therefore, strong wall deformation can further reduce the growth rate of a stable root, thereby enhancing the stability of the combustor.

Under the low-Mach and quasi-static assumptions, the deformation responses of circular, rectangular and square combustors reduce the growth rates of unstable acoustic modes for all four closed/open boundary combinations. For an initially stable acoustic mode, however, a small positive deformation-response perturbation may move the growth rate from a more negative value towards zero; the growth rate of a stable root decreases further only when the deformation response is sufficiently strong. 

\section{Numerical analysis}
\label{sec:numerics}
This section numerically validates the theoretical derivation presented in section~\ref{sec:theory}. The complex eigenvalues of rigid and elastic combustors are obtained by directly solving equation~\eqref{eq:characteristic-equation}. The time-delay terms are approximated using a $\mathrm{Pad\acute{e}}$ expansion, and the roots are obtained with the MATLAB symbolic-numerical solver; details of the procedure and its validation are given in appendix~\ref{sec:validation}. The effects of the wall-deformation response on the eigenfrequency and growth rate are then examined to assess the theoretical analysis.

\subsection{One-dimensional acoustic-network calculations}
\label{sec:network}

The effects of structural deformation on thermoacoustic stability are examined. Unlike the preceding theoretical analysis, this section directly solves the complete characteristic equation~\eqref{eq:characteristic-equation} for different wall thicknesses $h_w$ under the four inlet/outlet acoustic boundary combinations. Continuous variation of $h_w$ produces different values of the quasi-static structural transfer function $\mathcal G_{g,0}$ and area-deformation coefficient $\mathcal C_{A,g}$, allowing the acoustic-mode trajectories in the complex plane to be tracked directly. Particular attention is given to the variation of modal growth rate with increasing structural deformation response for different inlet/outlet conditions and flame time delays, thereby testing the theoretical predictions of section~\ref{sec:theory}. The baseline parameters are given in the solver-validation table in appendix~\ref{sec:validation}; the structural response and flame time delay are varied in the present calculations. Six flame time delays are considered: $\tau_f = 0.1,0.5,1,5,7$ and $10\;\mathrm{ms}$.

The derivation and analysis in sections~\ref{sec:formulation} and~\ref{sec:theory} show that, under the quasi-static assumption, circular, rectangular and square cross-sections do not change the basic form of the characteristic equation. Instead, geometry affects the characteristic roots primarily through the magnitude of the quasi-static structural transfer function $\mathcal G_{g,0}$. The present calculations therefore do not construct separate circular, rectangular and square geometries; $\mathcal G_{g,0}$ is used directly as the control parameter measuring the strength of the wall-deformation response. This approach permits direct examination of the effect of structural deformation on the acoustic-mode trajectories and a clear test of the predicted influence of elastic structures on the thermoacoustic modes.

\subsubsection{Open--open boundaries}
\begin{figure}[htbp!]
\centering 
    \subfigure[$\tau_f = 0.1\;\mathrm{ms}$]{\includegraphics[width=0.32\textwidth]{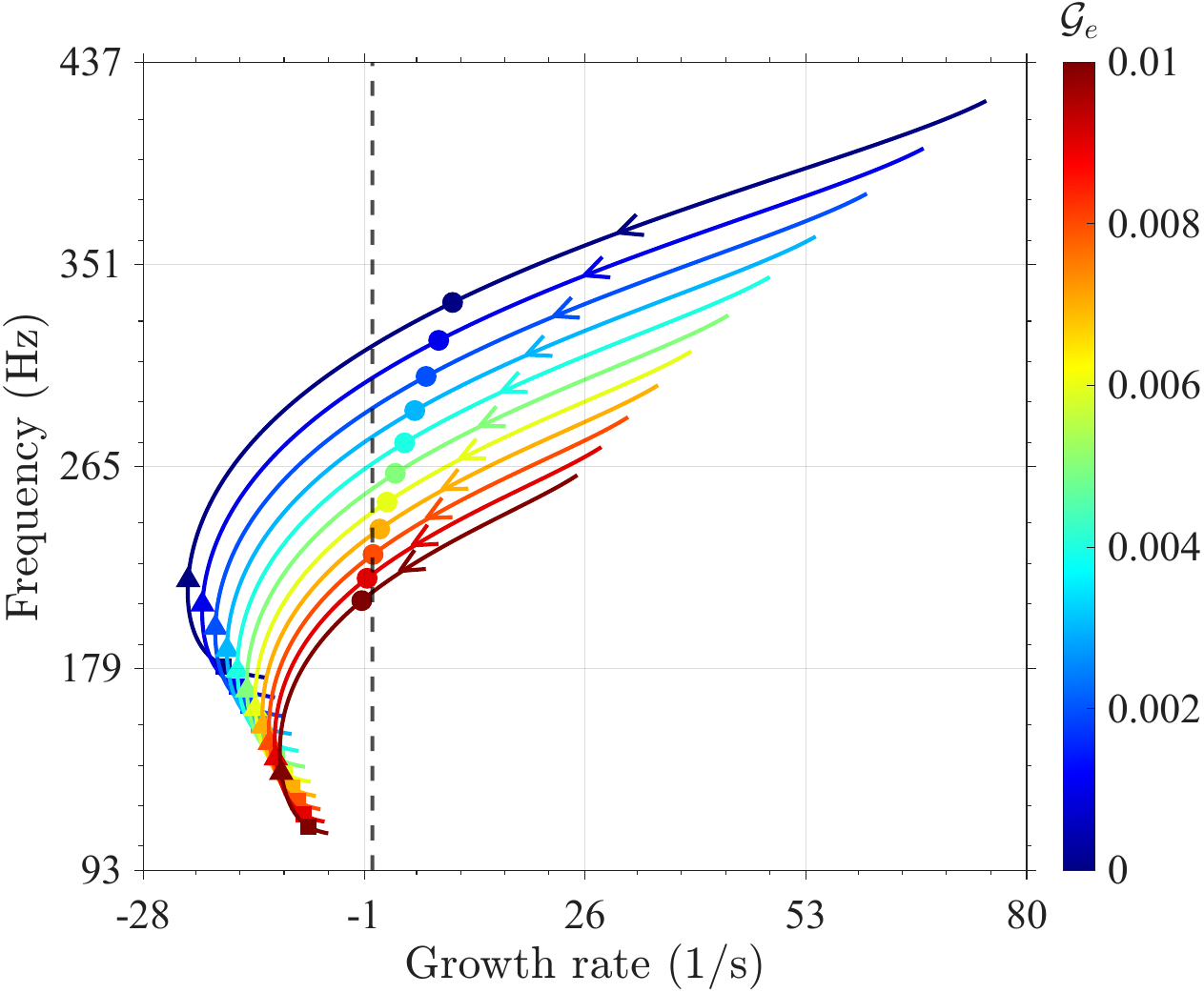}}
    \subfigure[$\tau_f = 0.5\;\mathrm{ms}$]{\includegraphics[width=0.32\textwidth]{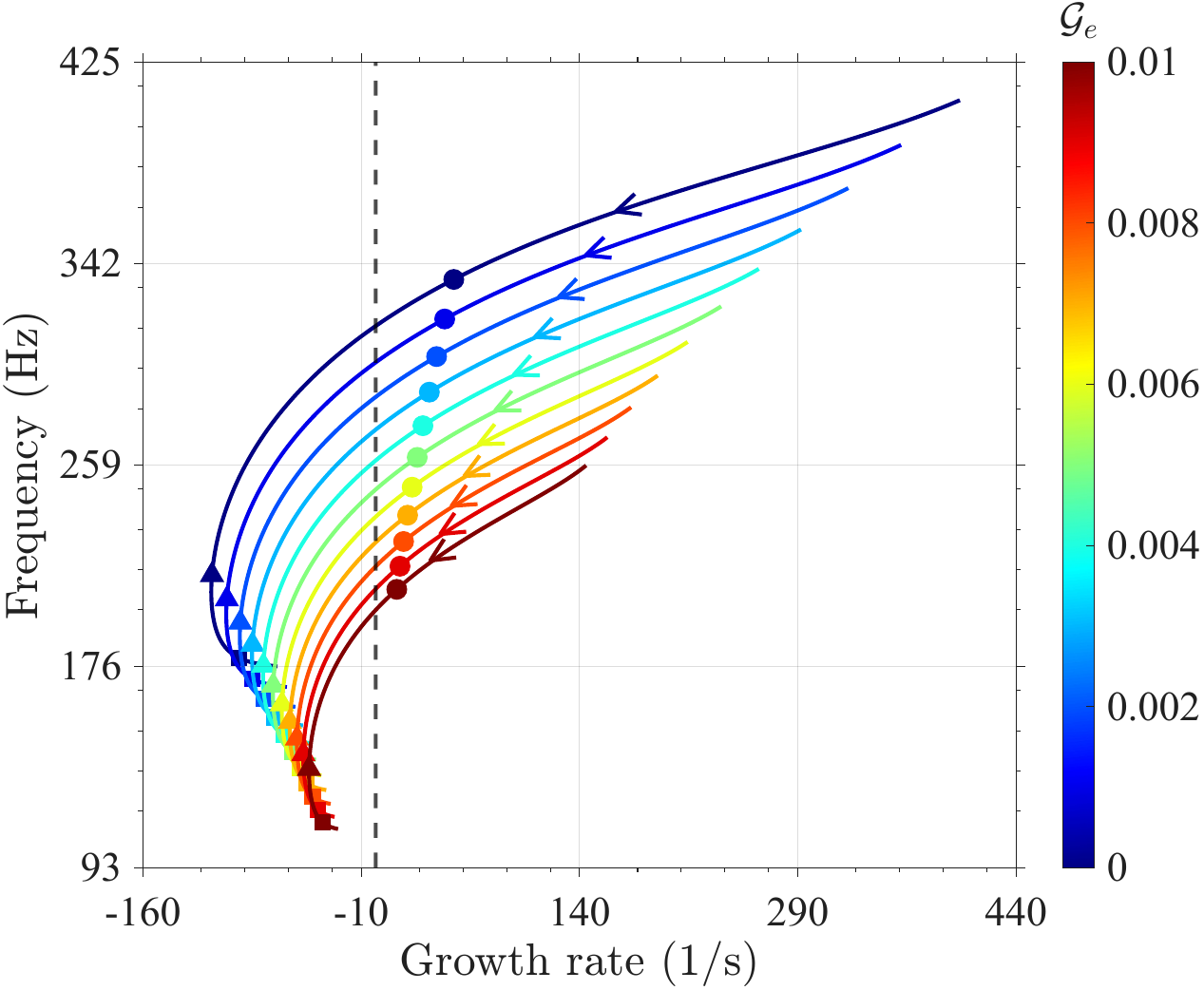}}
    \subfigure[$\tau_f = 1\;\mathrm{ms}$]{\includegraphics[width=0.32\textwidth]{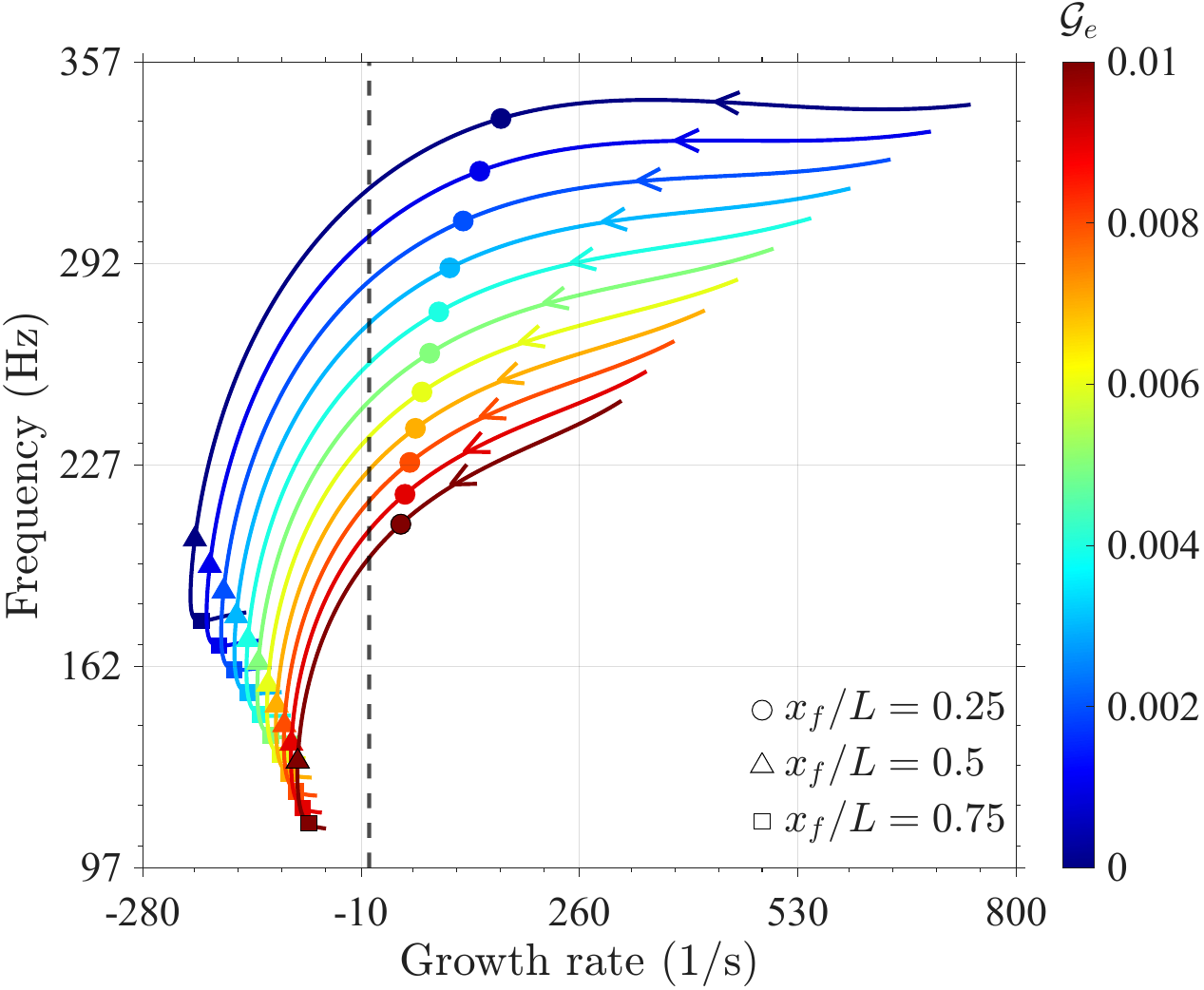}}
    \subfigure[$\tau_f = 5\;\mathrm{ms}$]{\includegraphics[width=0.32\textwidth]{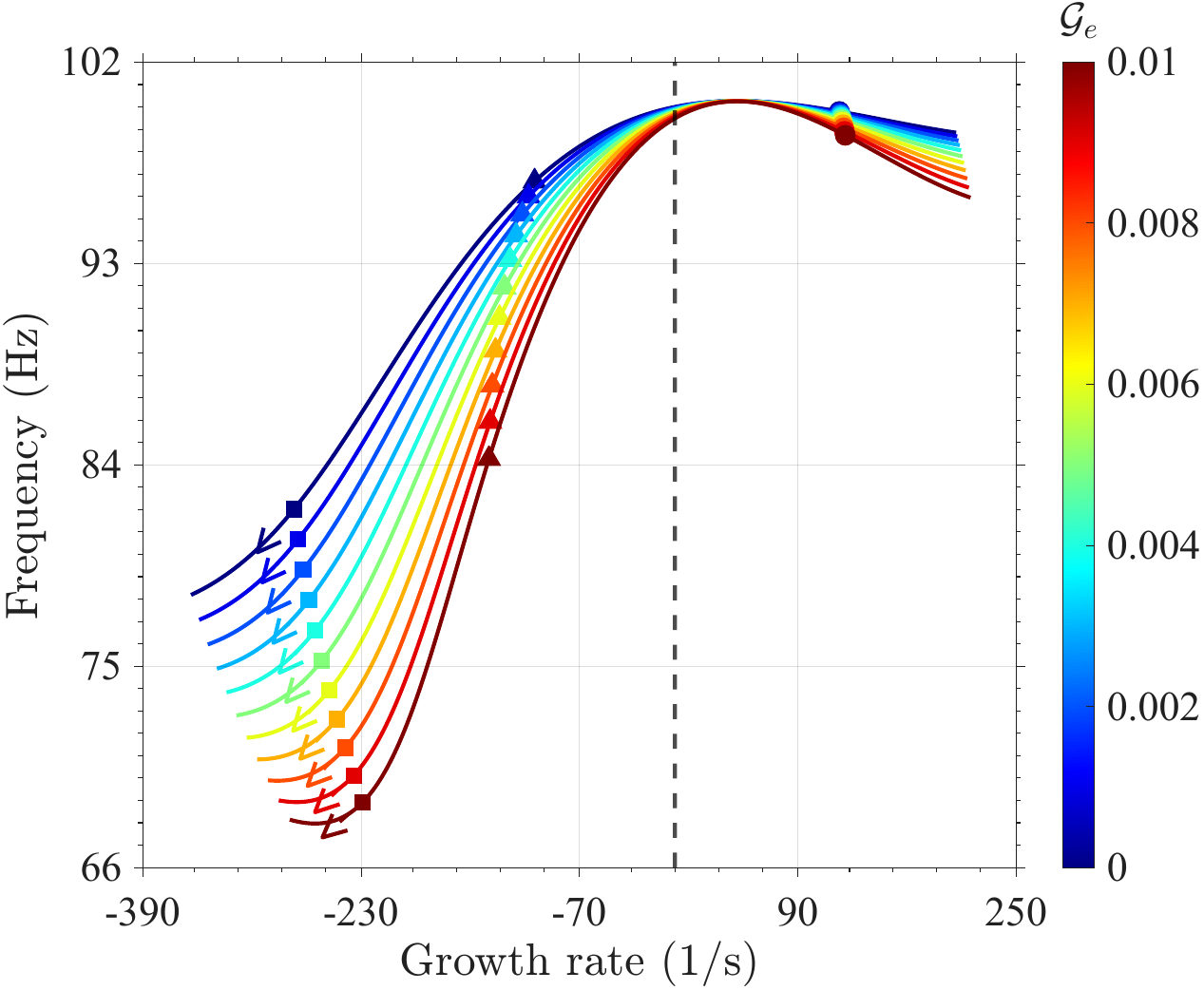}}
    \subfigure[$\tau_f = 7\;\mathrm{ms}$]{\includegraphics[width=0.32\textwidth]{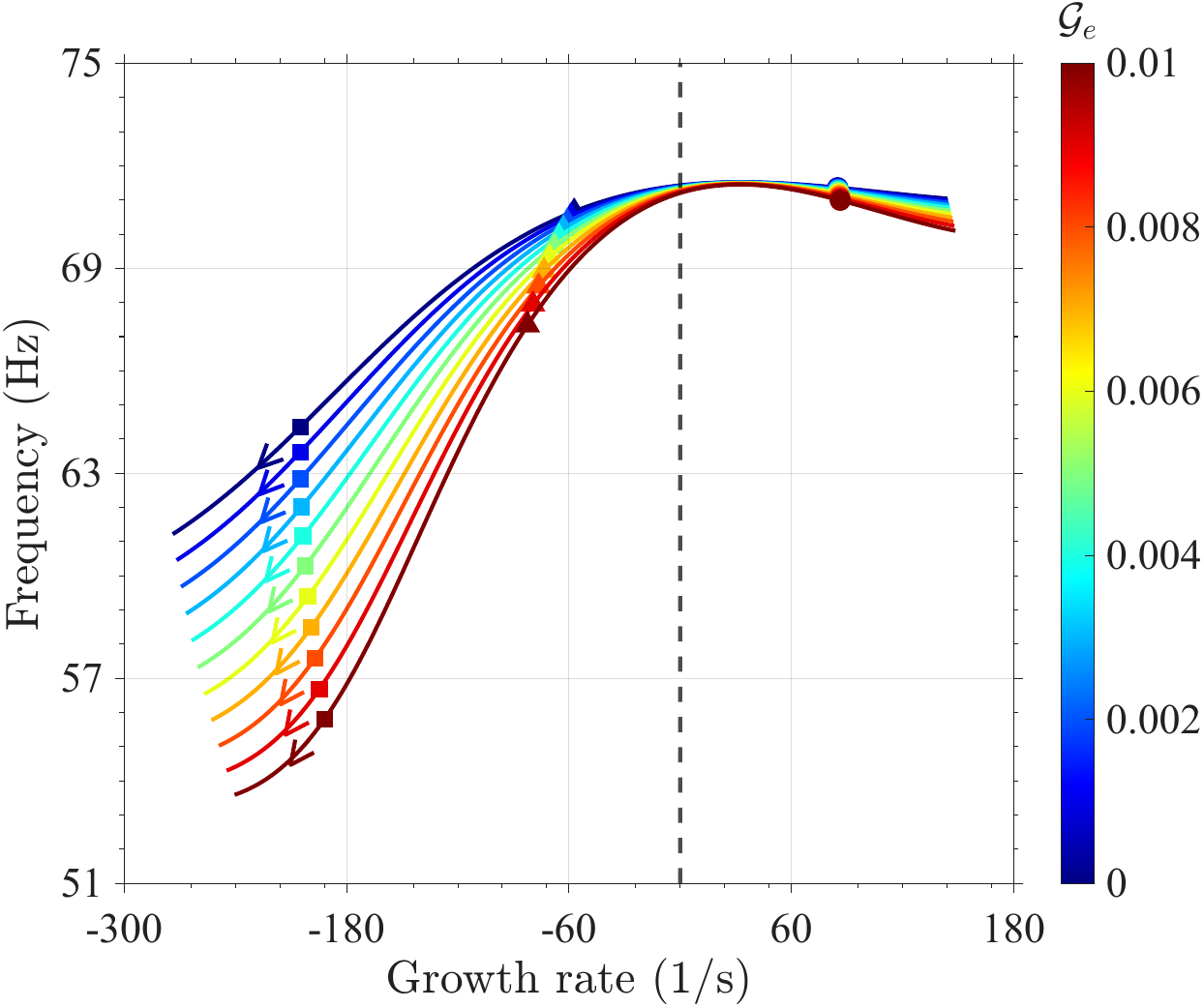}}
    \subfigure[$\tau_f = 10\;\mathrm{ms}$]{\includegraphics[width=0.32\textwidth]{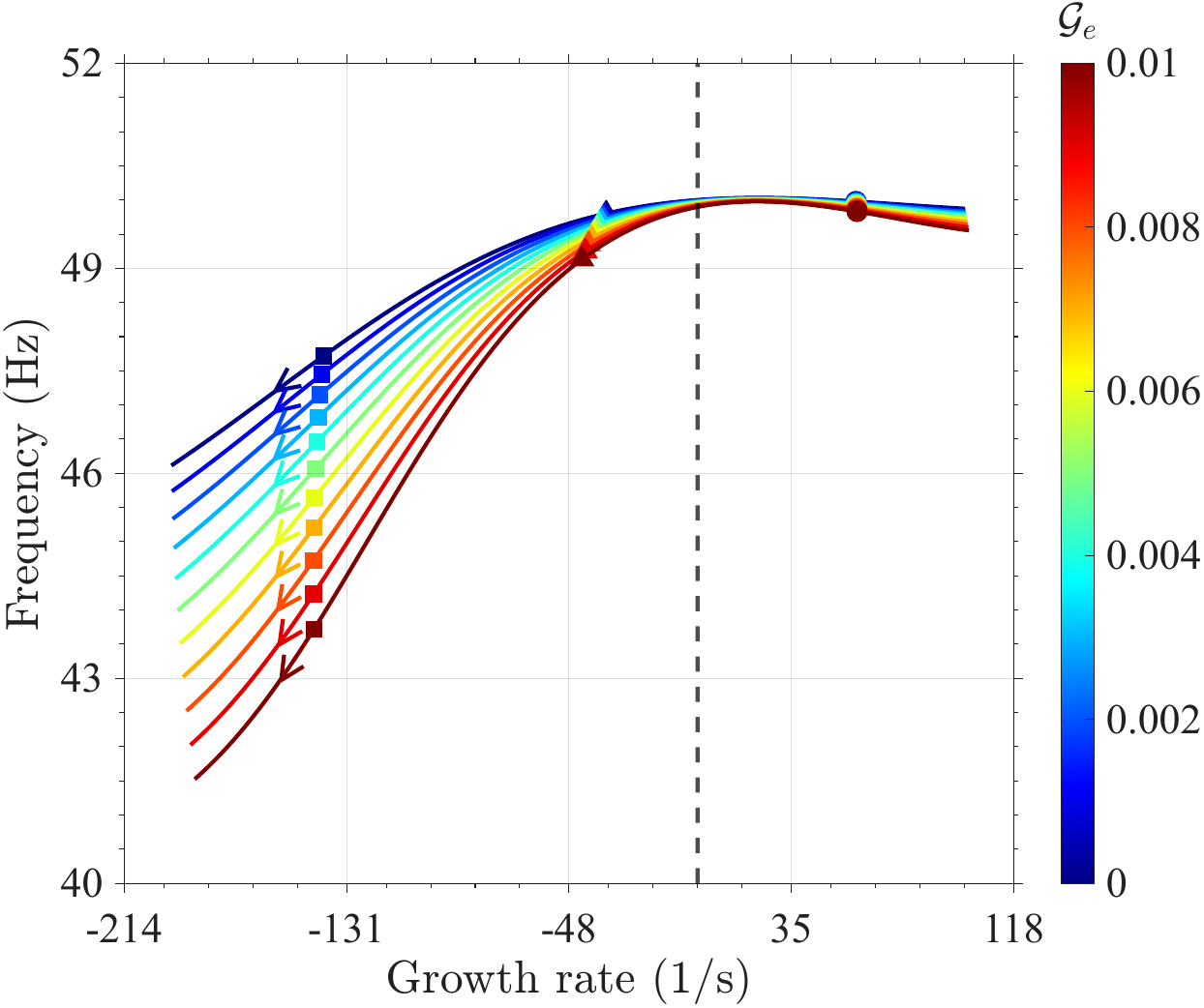}}
    \caption{First-order mode trajectories for an open--open elastic combustor at different flame time delays. Arrows indicate increasing flame position, colours denote $\mathcal G_{g,0}$, and the dashed line marks zero growth rate.}
\label{fig:open-open}
\end{figure}

Figure~\ref{fig:open-open} shows the trajectories of the first-order mode as the flame position and wall-deformation response are varied under open--open boundary conditions for different flame time delays.

For short flame time delays, the blue curves in figure~\ref{fig:open-open}(a--c) show that, with rigid walls, the first-order mode frequency decreases monotonically as the flame moves from the inlet to the outlet, whereas the growth rate first decreases and then increases. In particular, the modal growth rate is positive when the flame is near the inlet, indicating thermoacoustic instability. When a non-zero wall-deformation response is introduced, both the growth rate and frequency of these unstable modes near the inlet decrease as $\mathcal G_{g,0}$ increases, showing that the deformation response suppresses the unstable modes in this region.

When the flame time delay exceeds $1\;\mathrm{ms}$, the dependence of the first-order mode on flame position changes appreciably. With rigid walls, the modal growth rate decreases monotonically as the flame moves from the inlet to the outlet, whereas the frequency first increases and then decreases. Unstable modes with positive growth rates nevertheless remain when the flame is near the inlet. As shown in figure~\ref{fig:open-open}(c--e), introducing a wall-deformation response causes the modal frequency to decrease along the entire trajectory as $\mathcal G_{g,0}$ increases. The growth rates of the unstable modes near the inlet also decrease with increasing $\mathcal G_{g,0}$, so the wall-deformation response continues to improve thermoacoustic stability. The reduction in growth rate becomes smaller as the flame time delay increases further, indicating that the flame time delay modulates the stabilising effect of the deformation response on the unstable modes.

These results agree closely with the theoretical predictions in section~\ref{sec:reflected-modes}. For unstable modes under open--open boundary conditions, strengthening the wall-deformation response reduces the growth rate and improves thermoacoustic stability, although this stabilising effect weakens as the flame time delay increases.

\subsubsection{Open--closed boundaries}

\begin{figure}[htpb!]
\centering 
    \subfigure[$\tau_f = 0.1\;\mathrm{ms}$]{\includegraphics[width=0.32\textwidth]{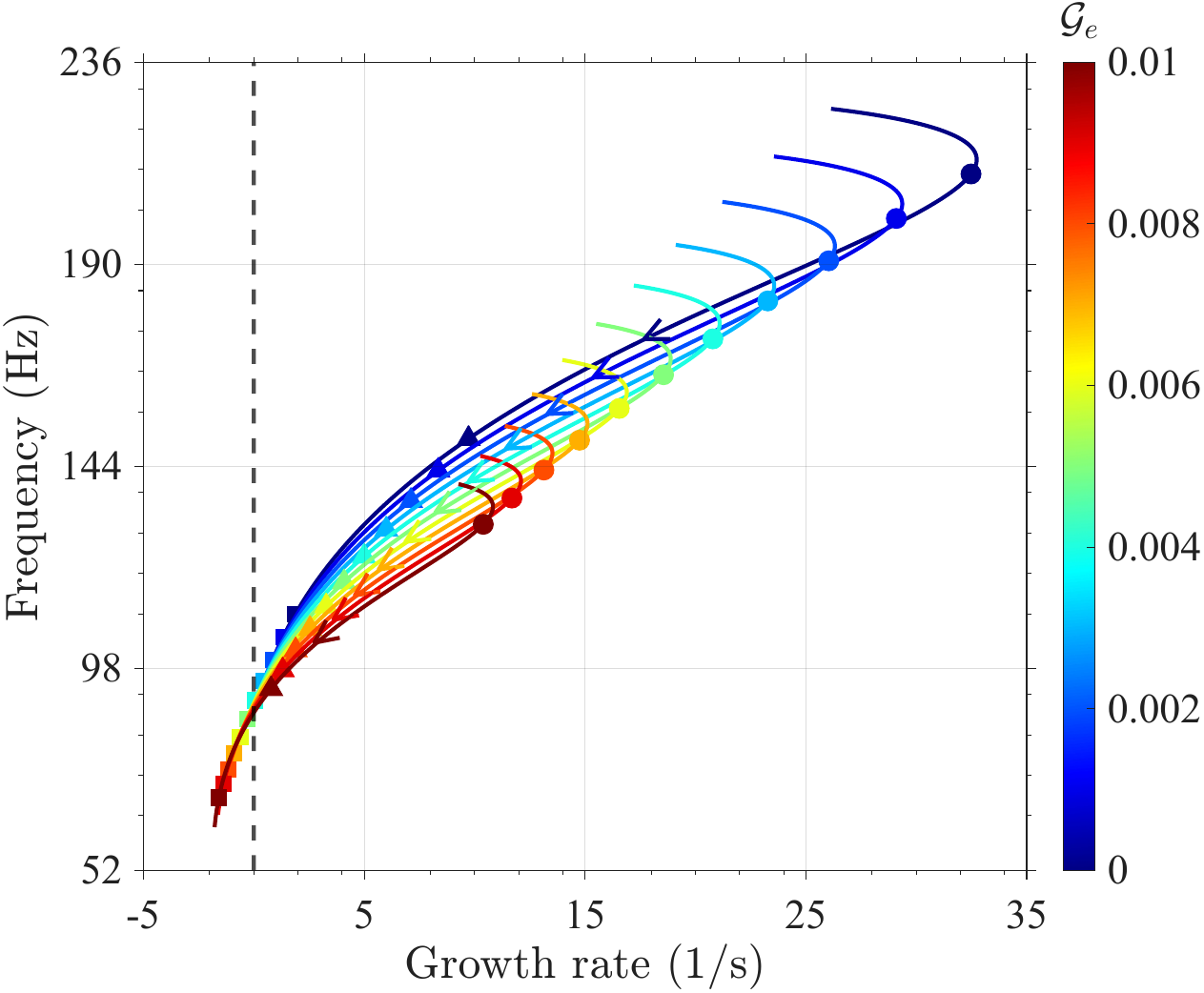}}
    \subfigure[$\tau_f = 0.5\;\mathrm{ms}$]{\includegraphics[width=0.32\textwidth]{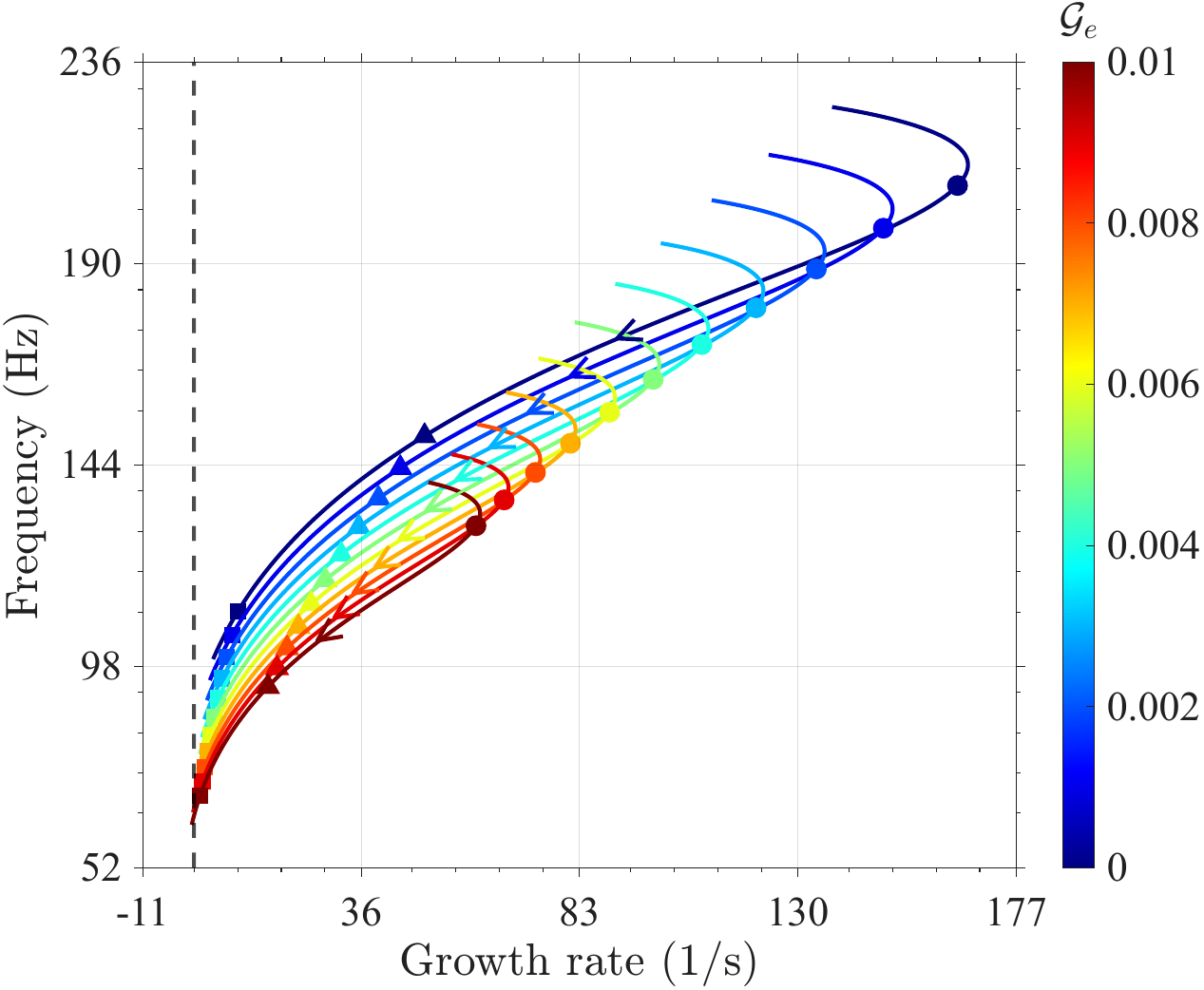}}
    \subfigure[$\tau_f = 1\;\mathrm{ms}$]{\includegraphics[width=0.32\textwidth]{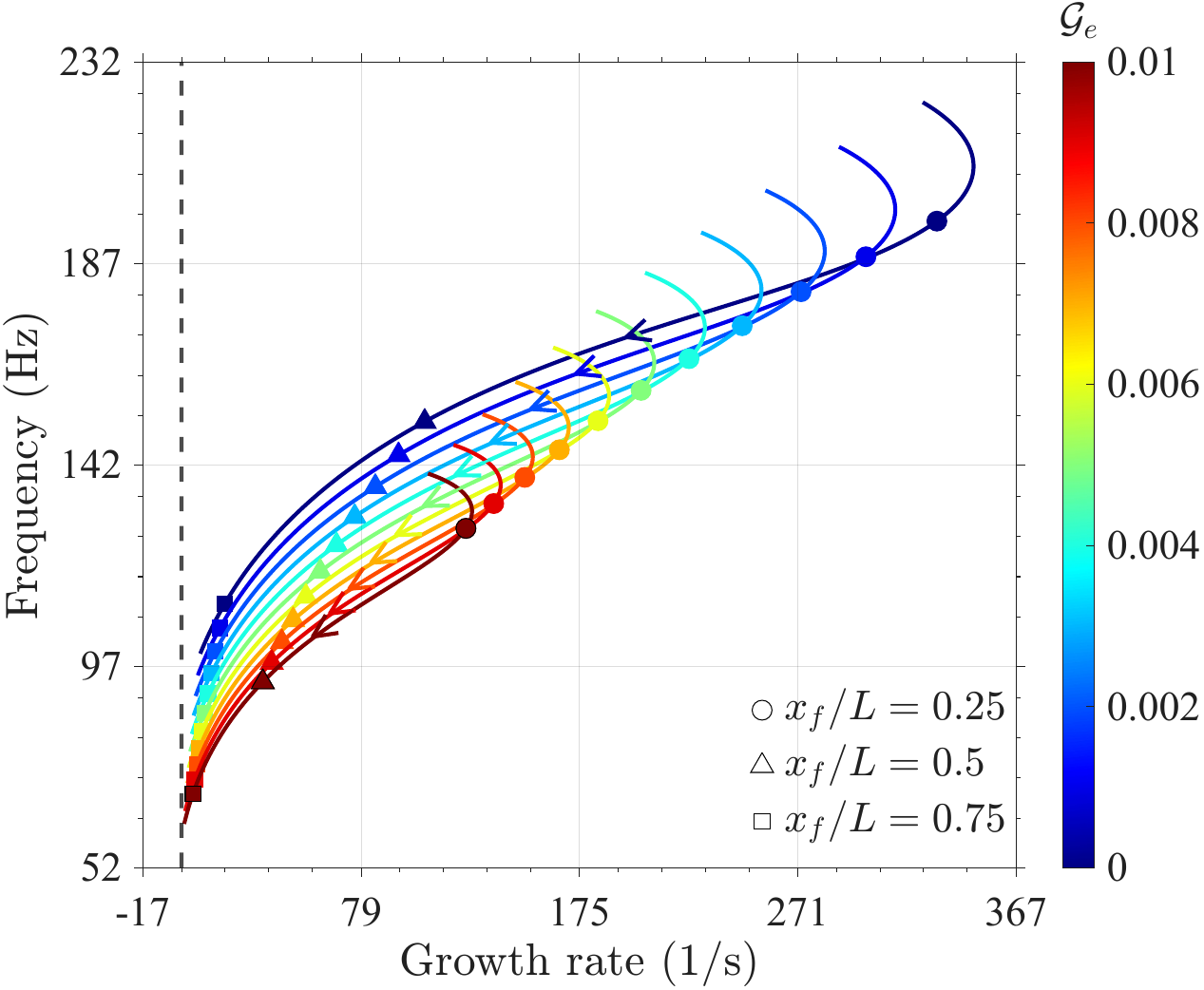}}
    \subfigure[$\tau_f = 5\;\mathrm{ms}$]{\includegraphics[width=0.32\textwidth]{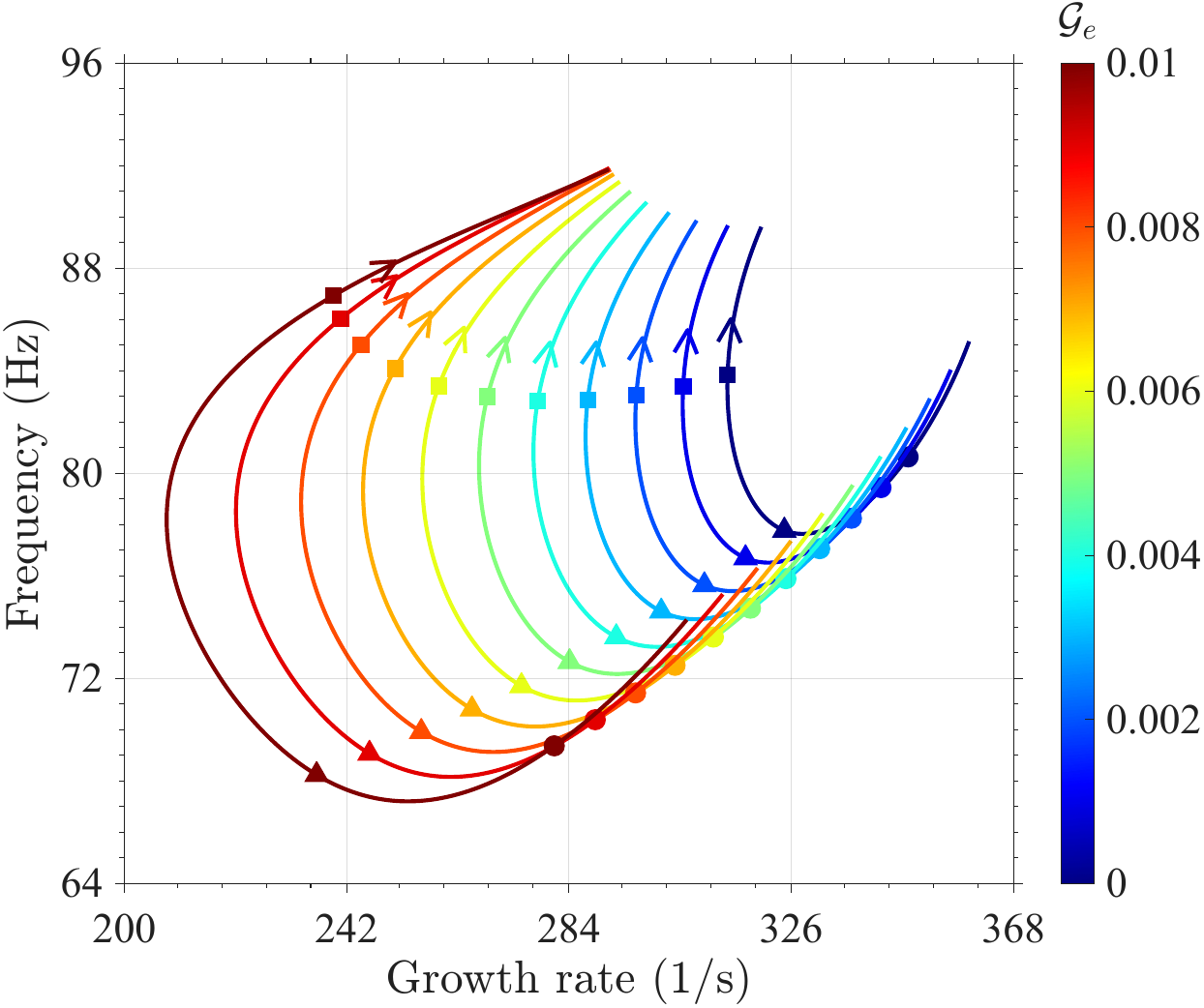}}
    \subfigure[$\tau_f = 7\;\mathrm{ms}$]{\includegraphics[width=0.32\textwidth]{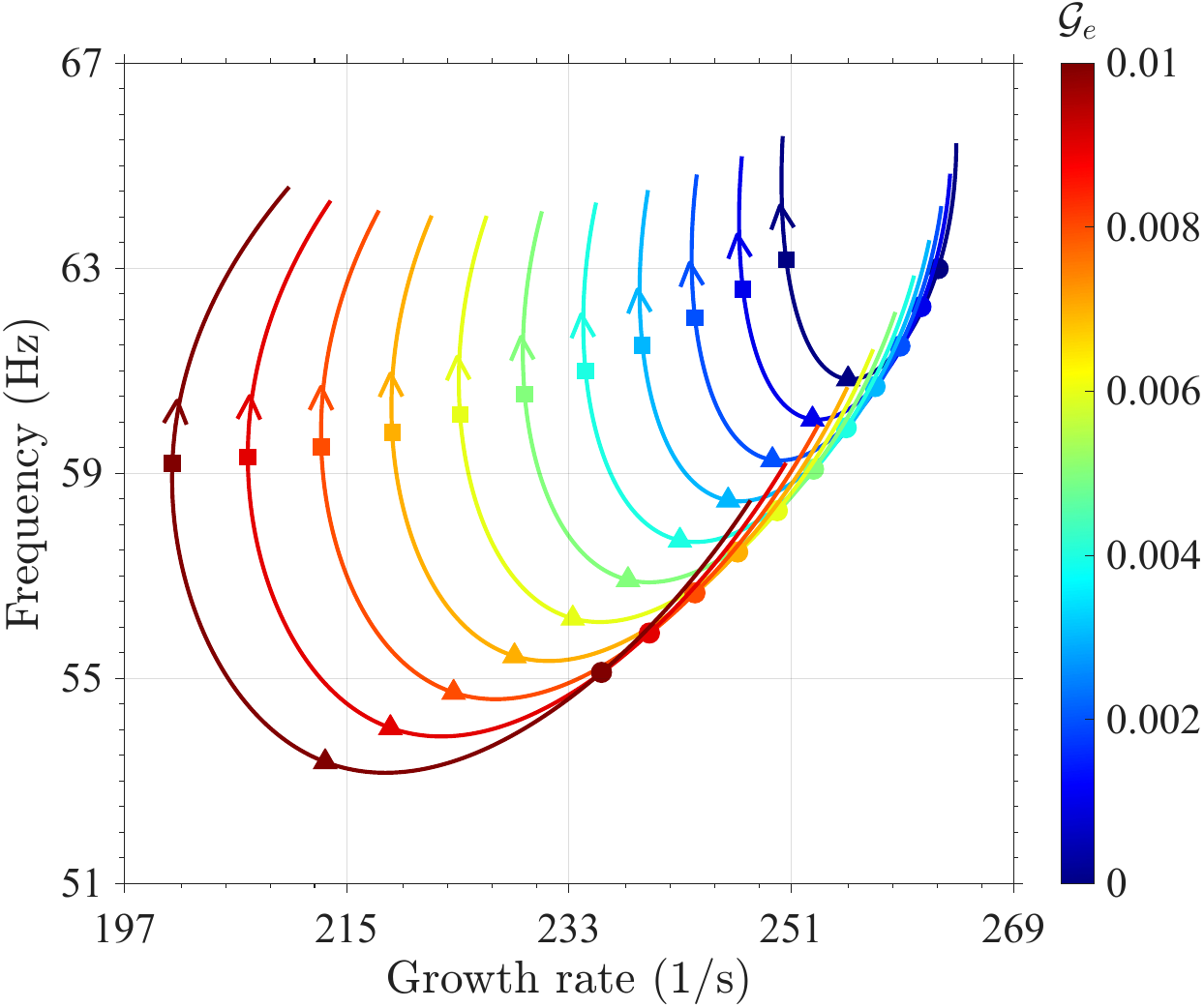}}
    \subfigure[$\tau_f = 10\;\mathrm{ms}$]{\includegraphics[width=0.32\textwidth]{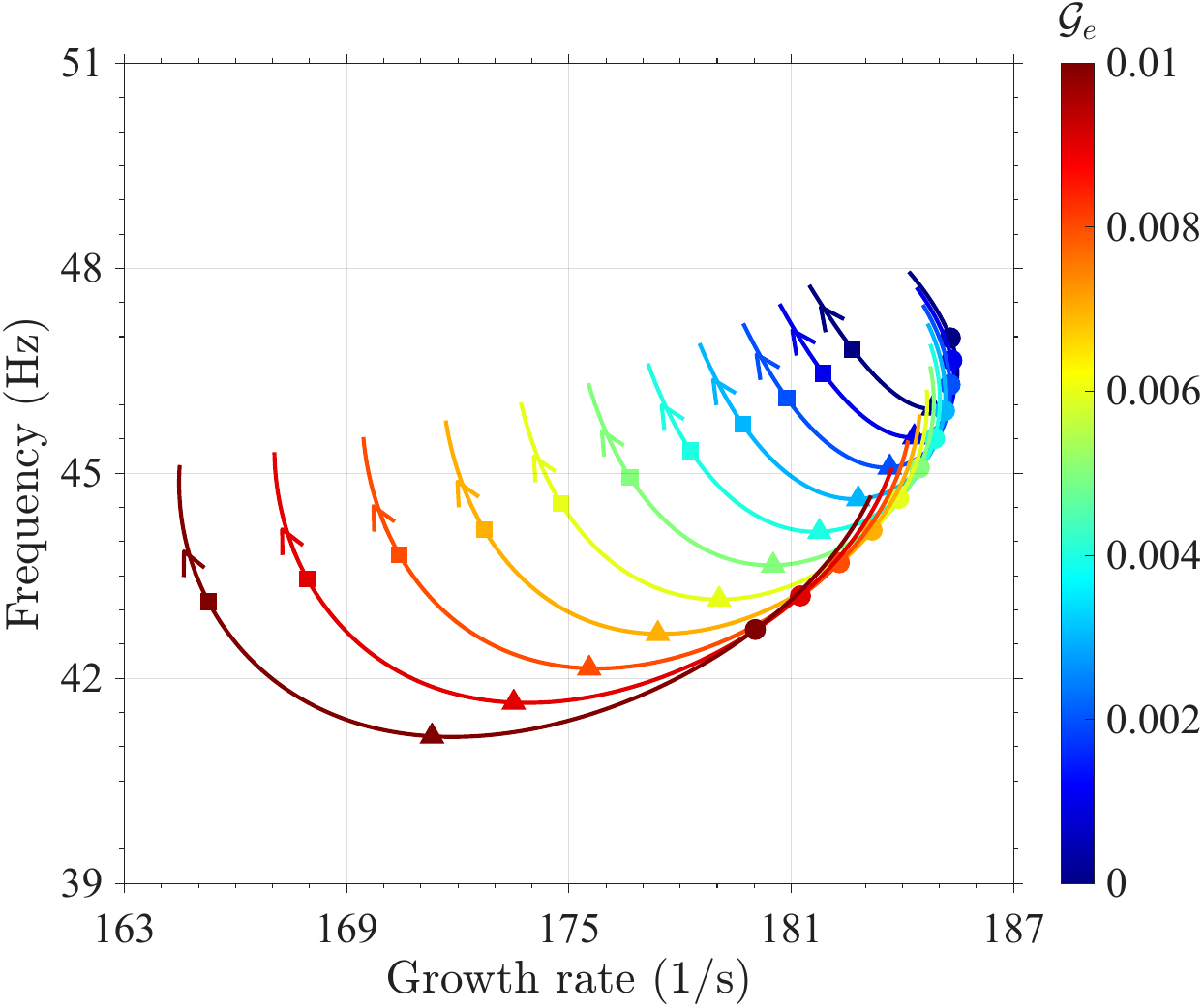}}
    \caption{First-order mode trajectories for an open--closed elastic combustor at different flame time delays. Arrows indicate increasing flame position, colours denote $\mathcal G_{g,0}$, and the dashed line marks zero growth rate.}
\label{fig:open-close}
\end{figure}

Figure~\ref{fig:open-close} shows the first-order mode trajectories of the elastic combustor under open--closed boundary conditions for different flame time delays. In figure~\ref{fig:open-close}(a--c), increasing the flame time delay from $0.1\;\mathrm{ms}$ to $1\;\mathrm{ms}$ under rigid-wall conditions progressively expands the unstable region associated with the first-order mode and increases its growth rate overall. When the flame lies between $25\%~(\circ)$ and $75\%~(\square)$ of the combustor length, the corresponding modes all lie in the right half of the complex plane. The first-order mode of the rigid combustor is therefore thermoacoustically unstable throughout this range of flame positions.

After a non-zero wall-deformation response is introduced, the growth rates of modes corresponding to all flame positions from the inlet to the outlet decrease progressively as $\mathcal G_{g,0}$ increases. Figure~\ref{fig:open-close}(a) shows that, when $\mathcal G_{g,0}$ exceeds $0.008$, the modes associated with flame positions near the outlet can move entirely into the left half-plane, indicating a transition of the first-order mode in this region from unstable to stable. In figure~\ref{fig:open-close}(b--c), the growth rates of the modes near the outlet are already close to zero when $\mathcal G_{g,0}$ reaches $0.01$, while those of the thermoacoustically unstable modes in the upstream region are also substantially reduced. 

As the flame time delay increases further, the entire first-order mode trajectory under rigid-wall conditions enters the right half-plane, indicating thermoacoustic instability over the range of flame positions considered. Nevertheless, figure~\ref{fig:open-close}(d--e) shows that increasing $\mathcal G_{g,0}$ continues to reduce the growth rates for all flame positions even at these longer flame time delays. For the open--closed boundary condition, these numerical results also agree closely with the theoretical predictions in section~\ref{sec:reflected-modes}.

\subsubsection{Closed--open boundaries}

\begin{figure}[htb!]
\centering 
    \subfigure[$\tau_f = 0.1\;\mathrm{ms}$]{\includegraphics[width=0.32\textwidth]{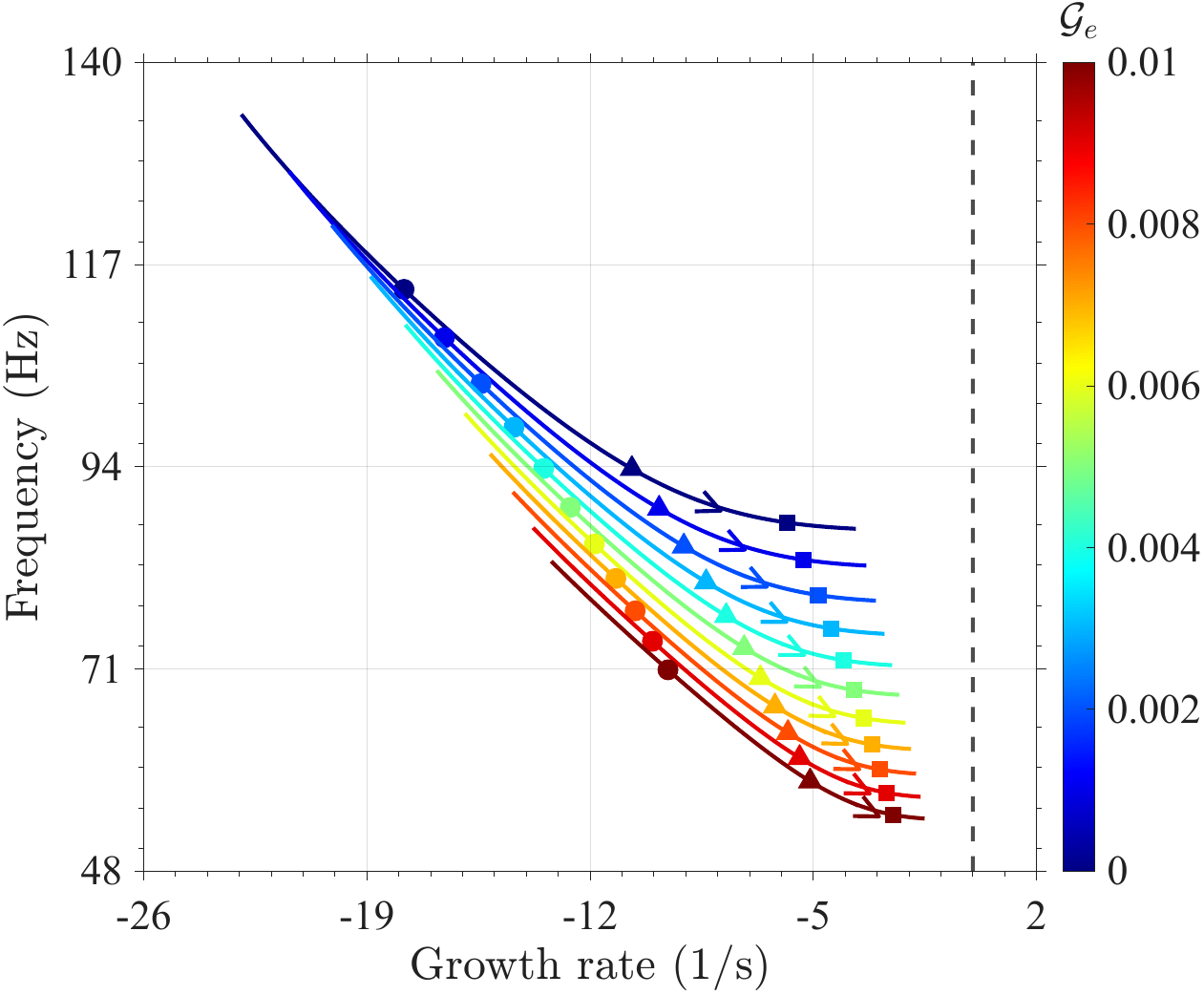}}
    \subfigure[$\tau_f = 0.5\;\mathrm{ms}$]{\includegraphics[width=0.32\textwidth]{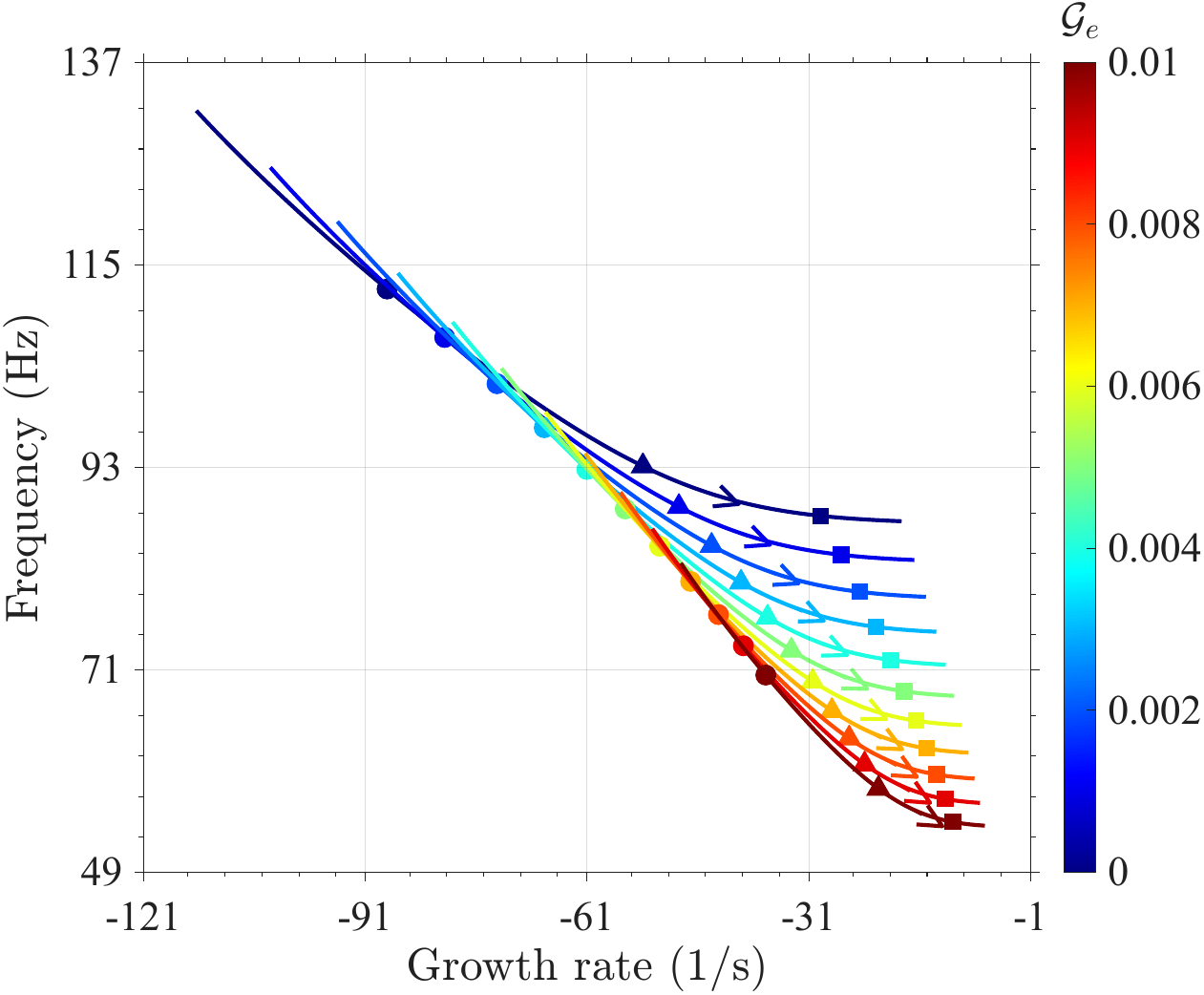}}
    \subfigure[$\tau_f = 1\;\mathrm{ms}$]{\includegraphics[width=0.32\textwidth]{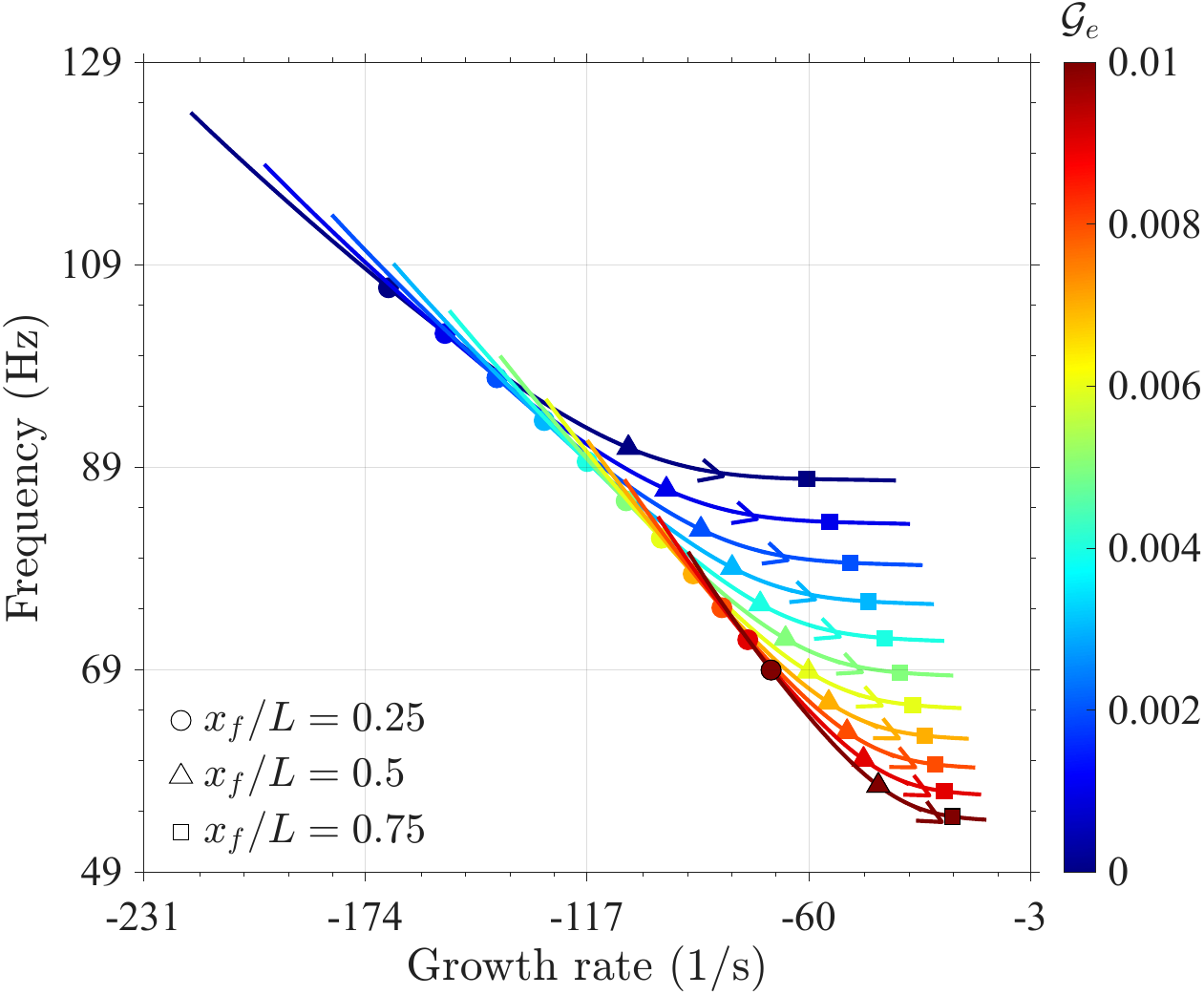}}
    \subfigure[$\tau_f = 5\;\mathrm{ms}$]{\includegraphics[width=0.32\textwidth]{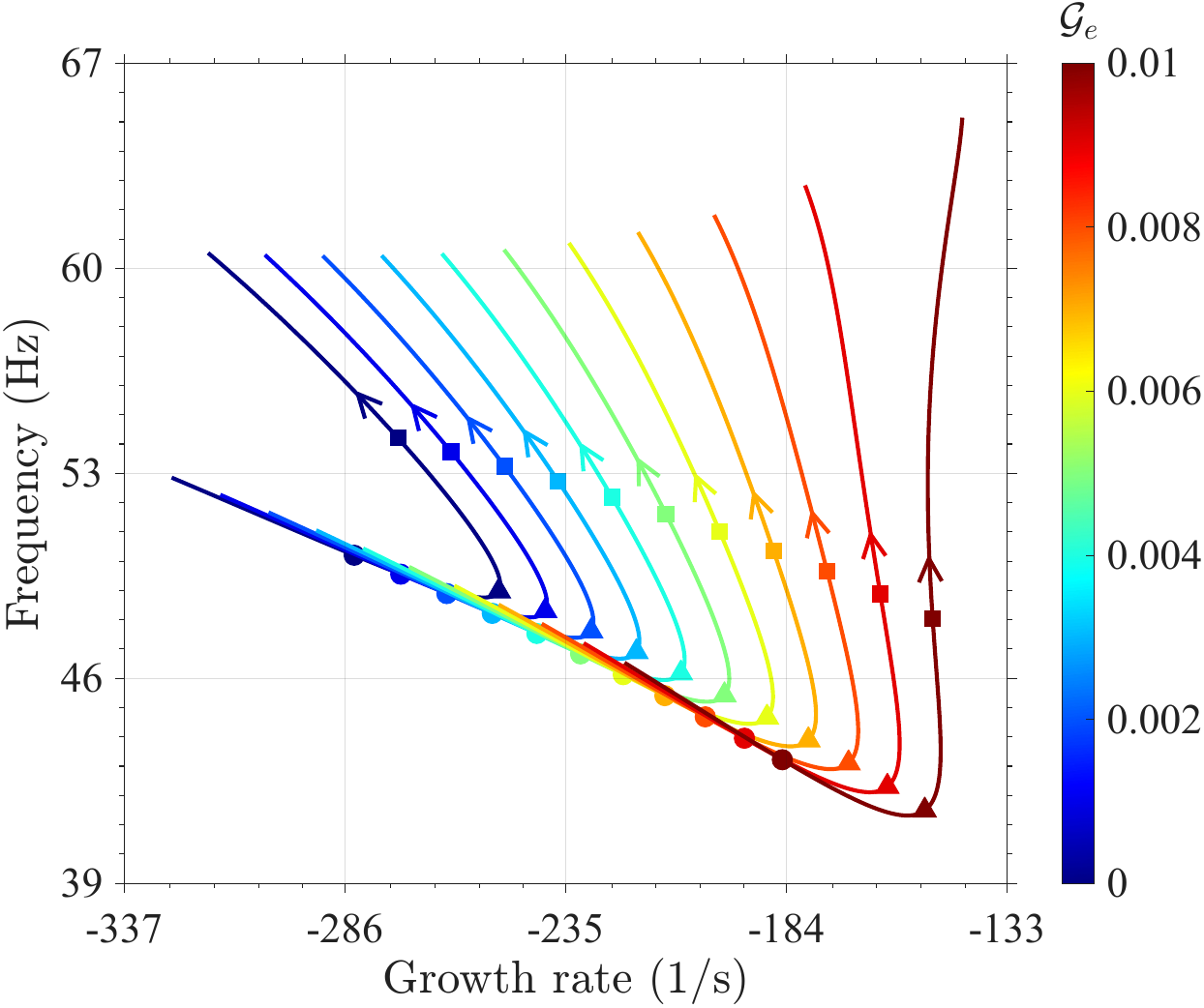}}
    \subfigure[$\tau_f = 7\;\mathrm{ms}$]{\includegraphics[width=0.32\textwidth]{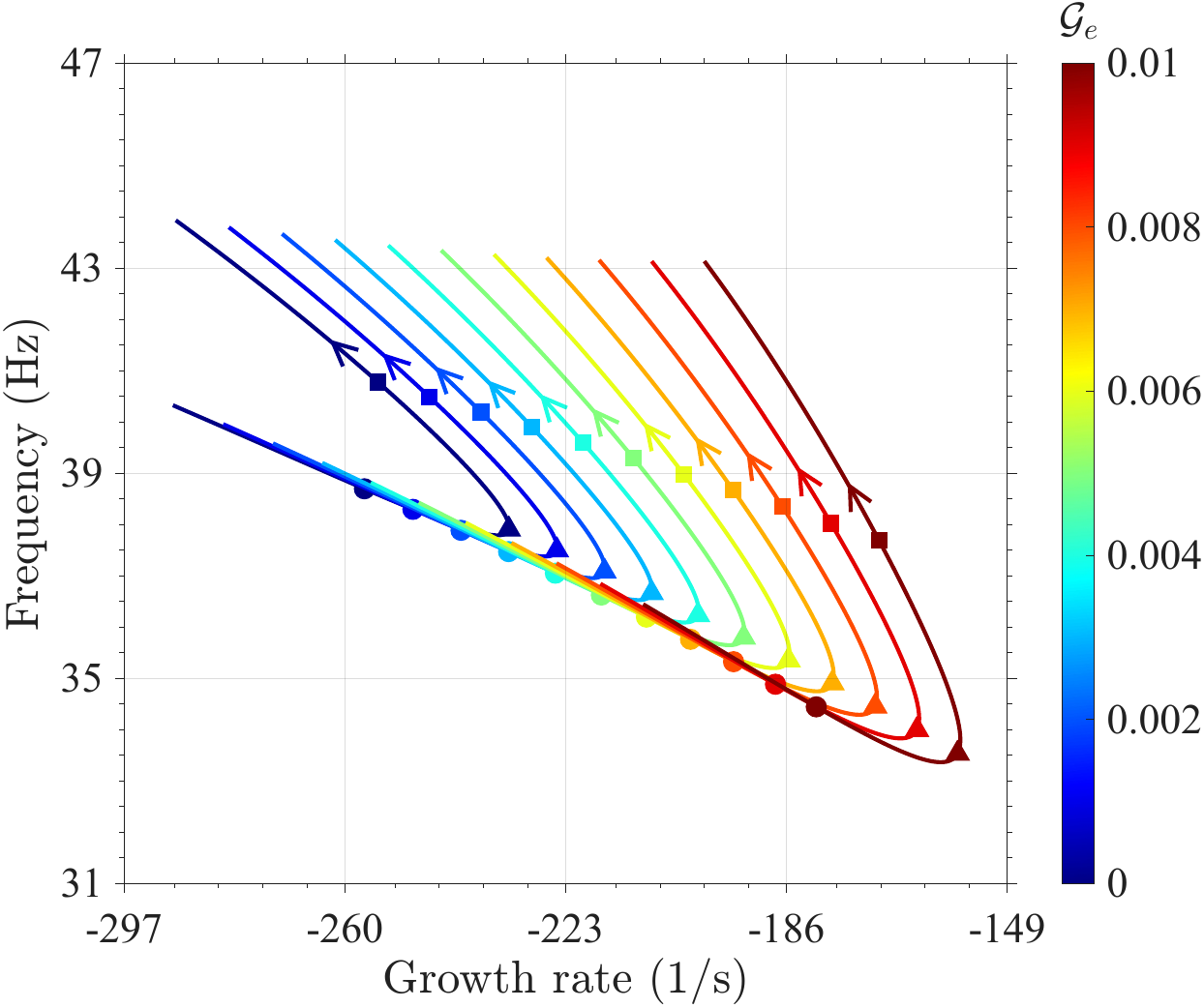}}
    \subfigure[$\tau_f = 10\;\mathrm{ms}$]{\includegraphics[width=0.32\textwidth]{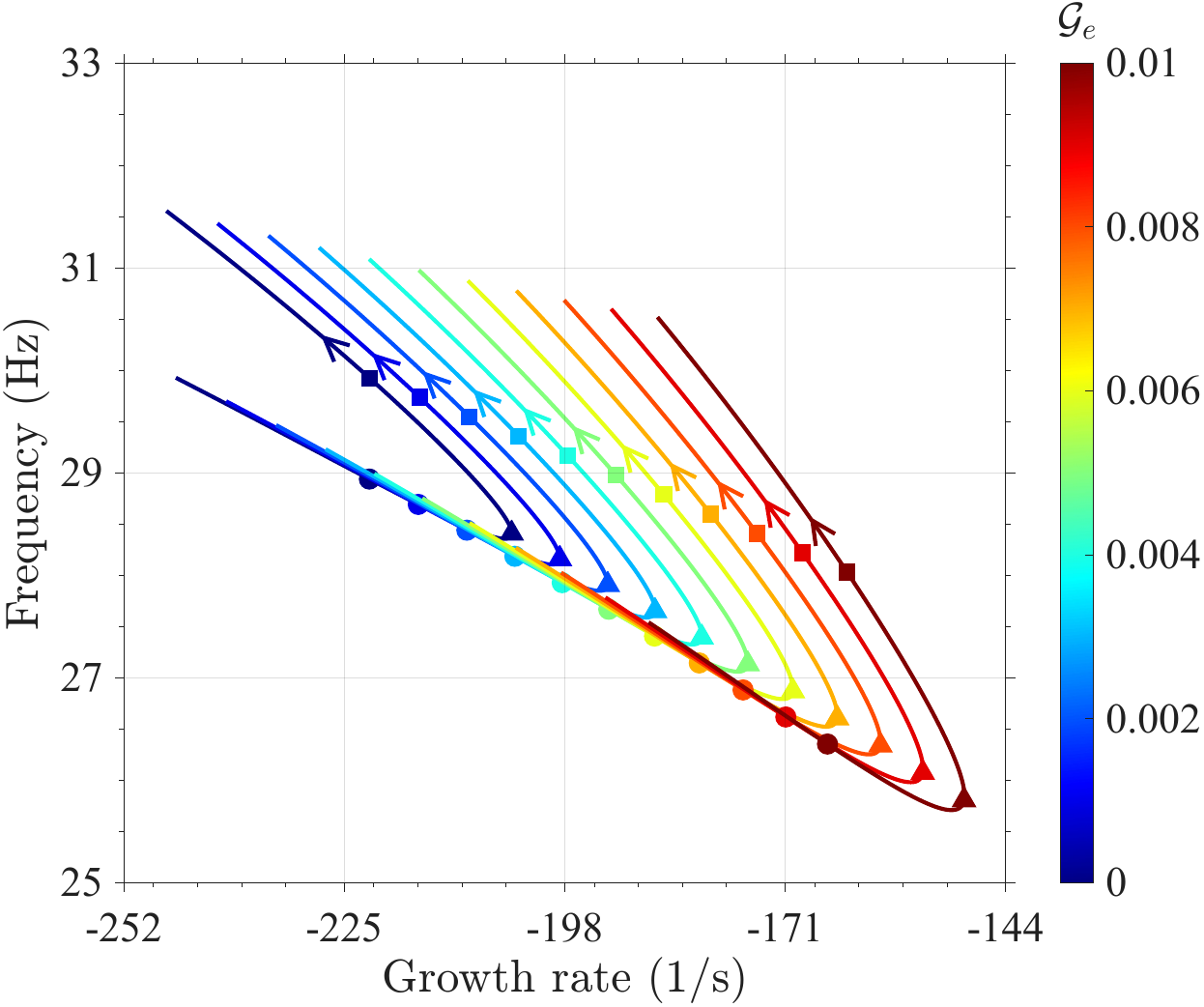}}
    \caption{First-order mode trajectories for a closed--open elastic combustor at different flame time delays. Arrows indicate increasing flame position, colours denote $\mathcal G_{g,0}$, and the dashed line marks zero growth rate.}
\label{fig:close-open}
\end{figure}

Figure~\ref{fig:close-open} shows the first-order mode trajectories of the elastic combustor under closed--open boundary conditions for different flame time delays. Under rigid-wall conditions, the first-order mode trajectory always lies in the left half of the complex plane. The system is therefore thermoacoustically stable over the range of flame positions considered.

For short flame time delays, figure~\ref{fig:close-open}(a--c) shows that the first-order mode growth rate under rigid-wall conditions increases as the flame moves from the inlet to the outlet. At the same time, increasing the flame time delay moves the entire modal trajectory farther from the zero-growth-rate line, indicating a greater thermoacoustic stability margin. With a non-zero wall-deformation response, the growth rates associated with all flame positions from the inlet to the outlet increase as $\mathcal G_{g,0}$ increases, most markedly near the inlet. The first-order mode trajectory nevertheless never crosses the zero-growth-rate line and remains entirely in the left half-plane. Thus, for an initially stable mode with a negative growth rate, strengthening the wall-deformation response may move the growth rate towards zero and reduce the stability margin, but is insufficient to render the mode unstable. Over this range of flame time delays, the first-order mode frequency also decreases monotonically as the wall-deformation response strengthens.

At longer flame time delays, the dependence of the first-order mode on flame position changes. As the flame moves from the inlet to the outlet, the modal growth rate under rigid-wall conditions changes from a monotonic increase to an initial increase followed by a decrease. The ranges of both growth rate and frequency across the flame positions also become smaller. As shown in figure~\ref{fig:close-open}(d--e), when the rigid-wall first-order mode growth rates are all negative, increasing $\mathcal G_{g,0}$ again produces an overall increase in the growth rates associated with the different flame positions, as at shorter time delays. All modes nevertheless remain in the left half-plane, and the system remains thermoacoustically stable throughout the range examined. In contrast to the results at shorter flame time delays, the first-order mode frequency now varies non-monotonically as the wall-deformation response strengthens, decreasing first and then increasing.

For the closed--open boundary condition, these results again agree closely with the theoretical predictions in section~\ref{sec:reflected-modes}. The influence of the wall-deformation response on modal growth rate depends strongly on the initial stability of the mode: for a stable mode with a substantially negative growth rate, strengthening the response may increase the growth rate towards zero and reduce the thermoacoustic stability margin, while the system as a whole remains thermoacoustically stable.

\subsubsection{Closed--closed boundaries}

\begin{figure}[htbp!]
\centering 
    \subfigure[$\tau_f = 0.1\;\mathrm{ms}$]{\includegraphics[width=0.32\textwidth]{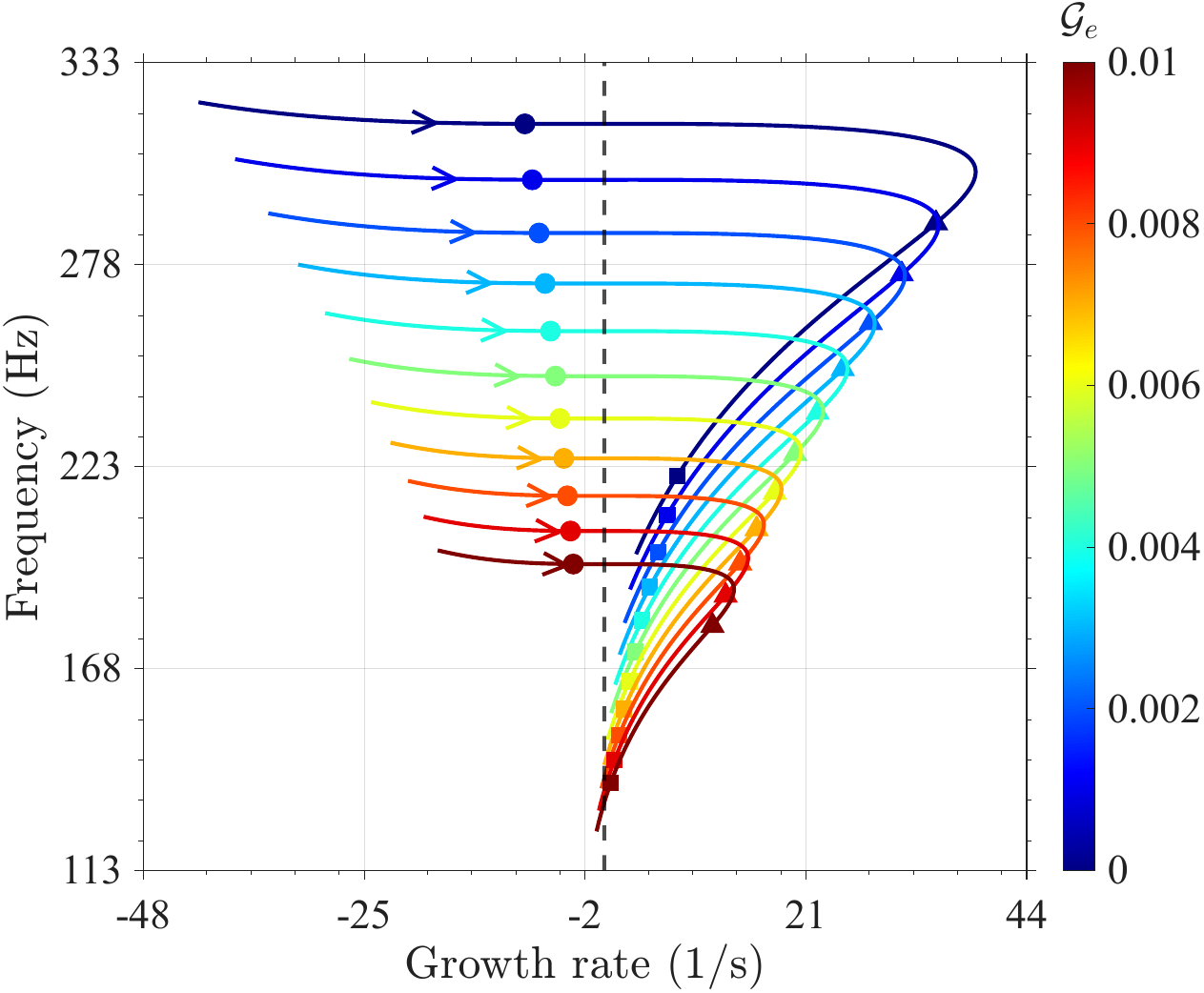}}
    \subfigure[$\tau_f = 0.5\;\mathrm{ms}$]{\includegraphics[width=0.32\textwidth]{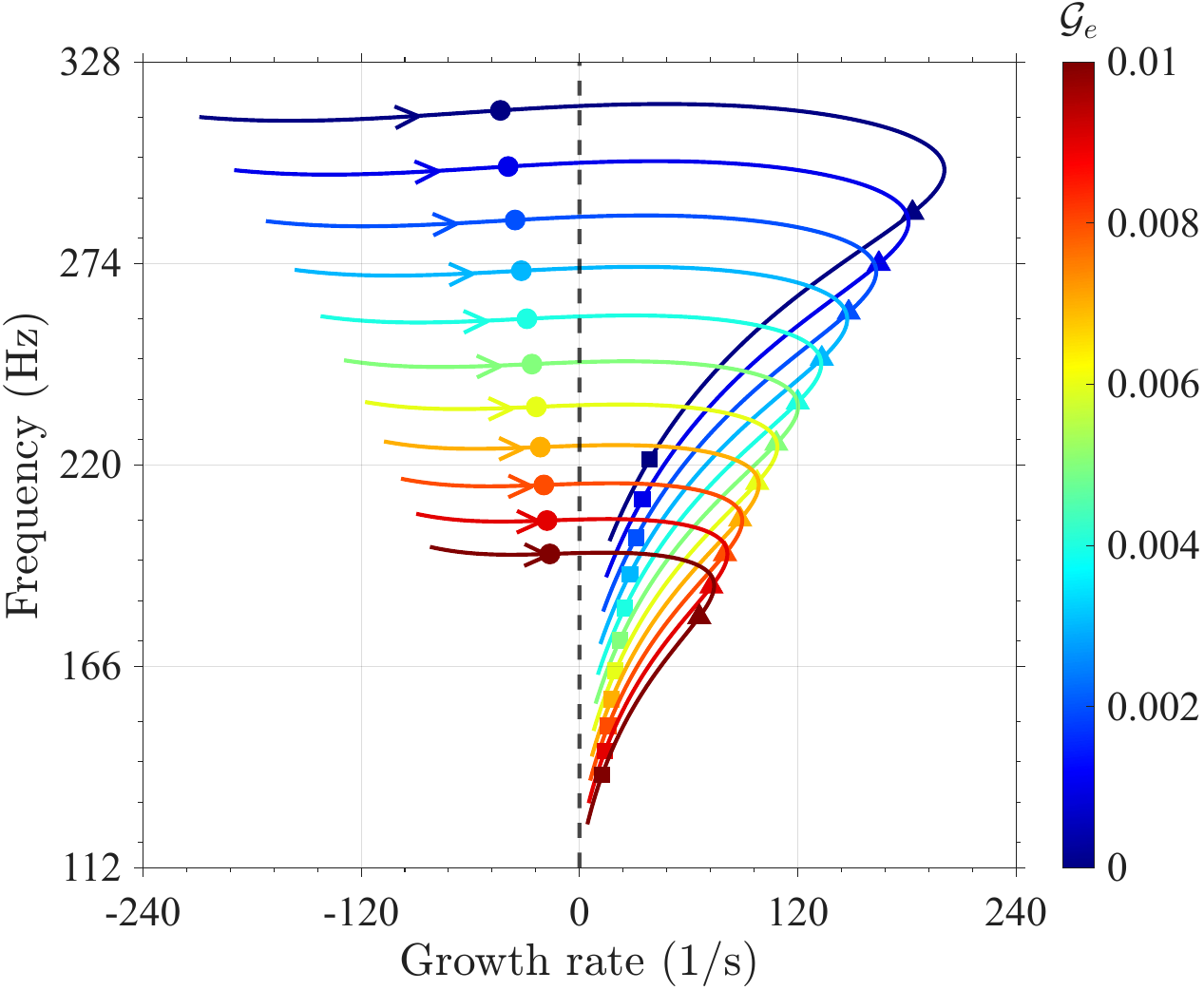}}
    \subfigure[$\tau_f = 1\;\mathrm{ms}$]{\includegraphics[width=0.32\textwidth]{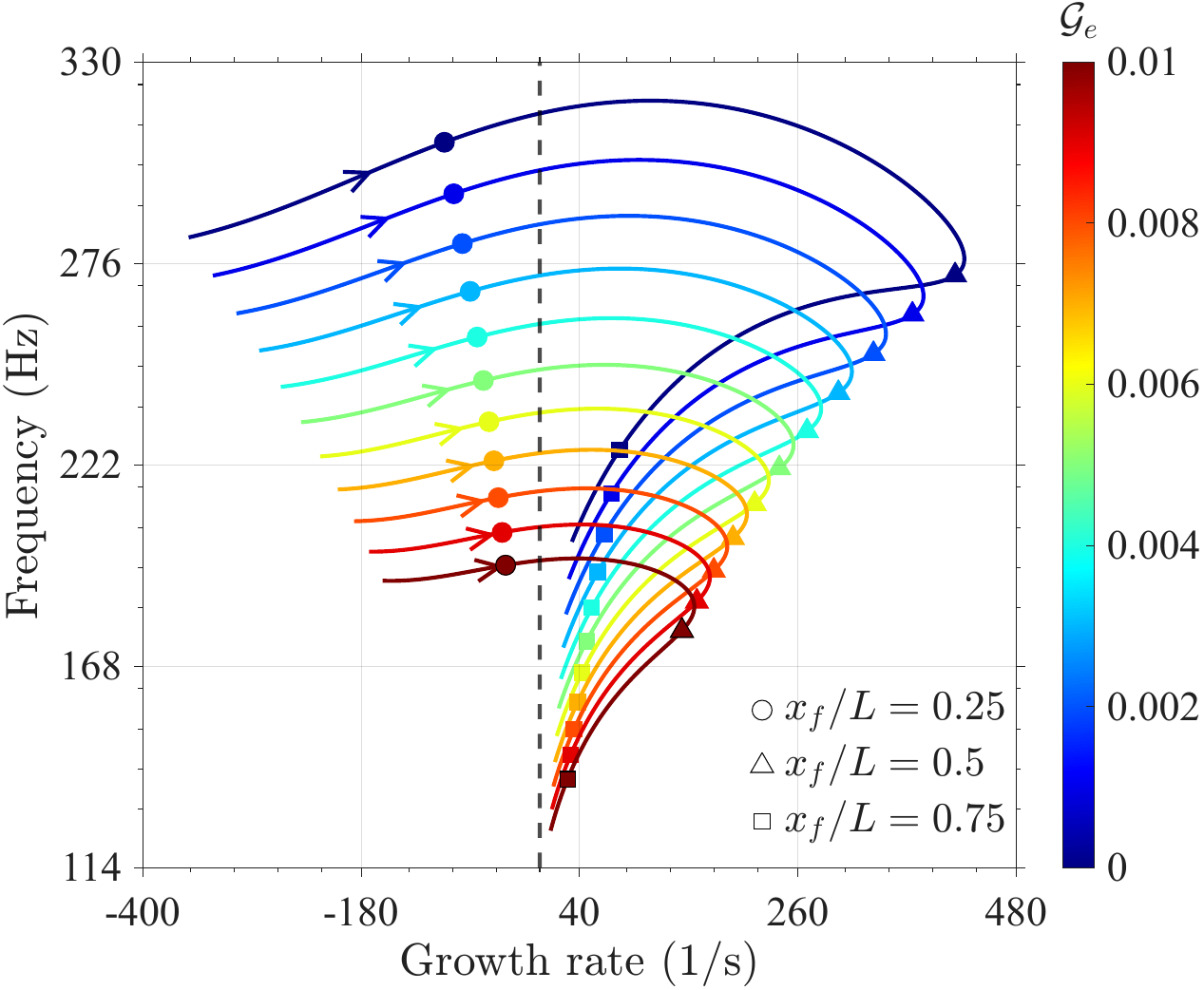}}
    \subfigure[$\tau_f = 5\;\mathrm{ms}$]{\includegraphics[width=0.32\textwidth]{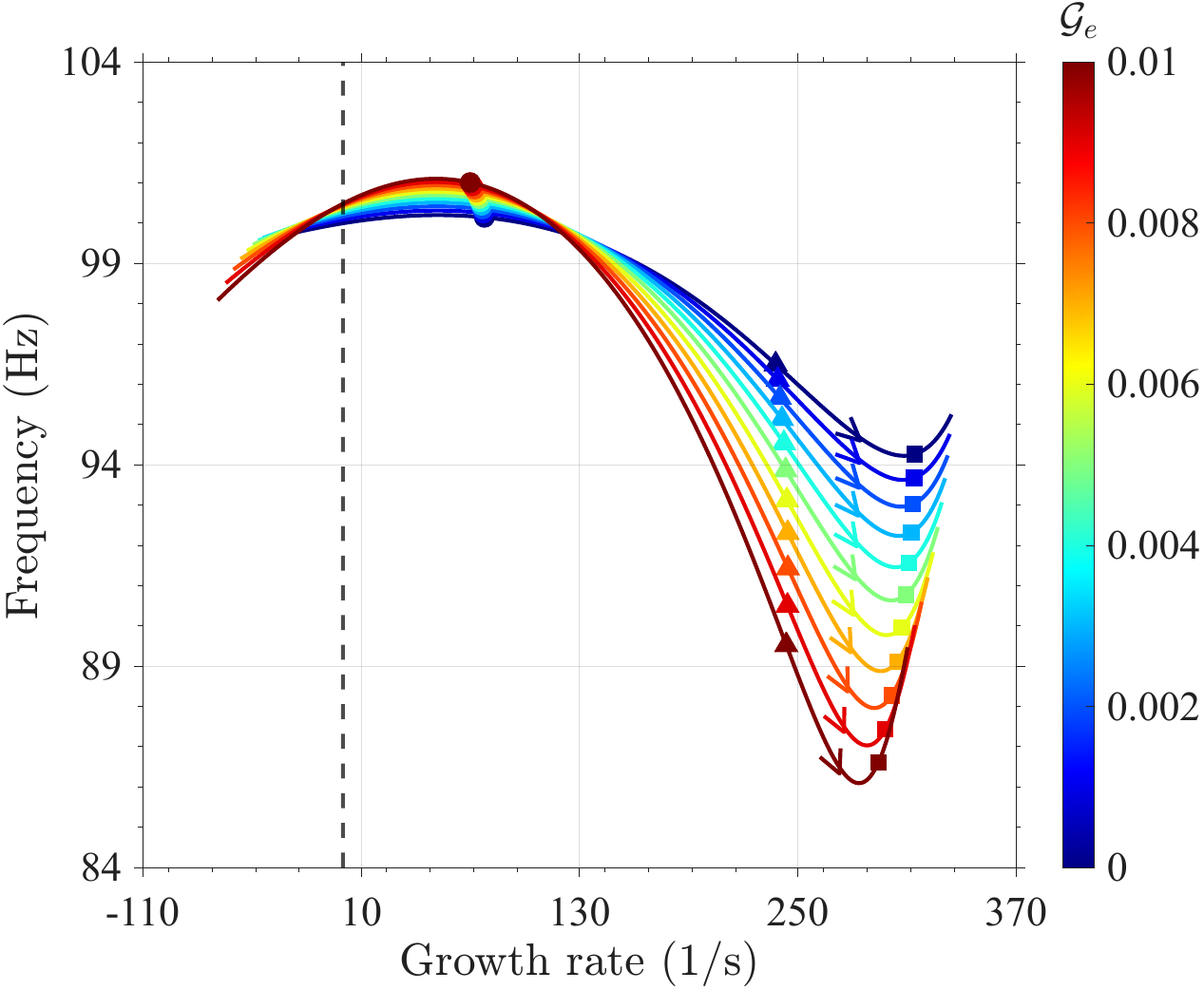}}
    \subfigure[$\tau_f = 7\;\mathrm{ms}$]{\includegraphics[width=0.32\textwidth]{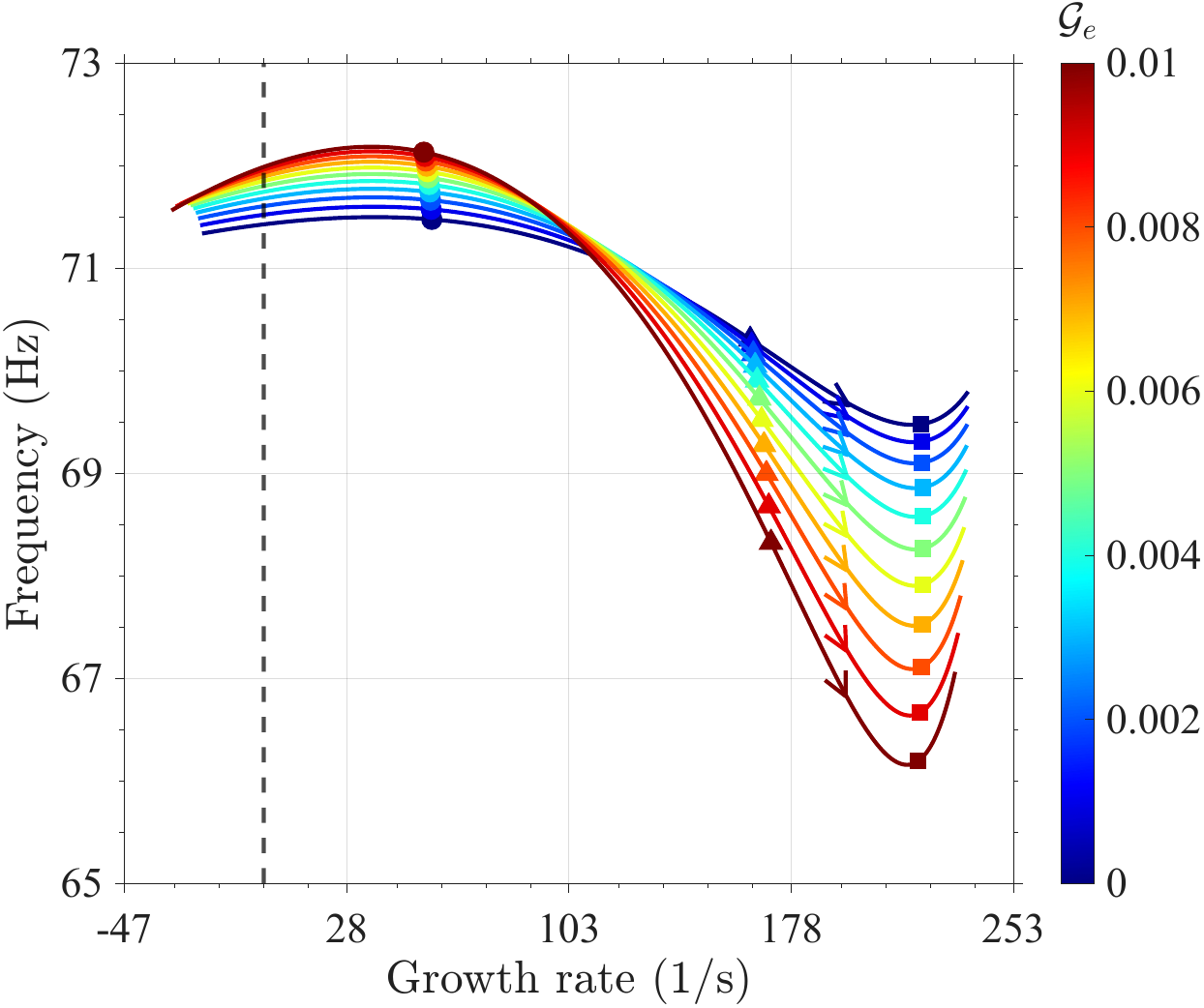}}
    \subfigure[$\tau_f = 10\;\mathrm{ms}$]{\includegraphics[width=0.32\textwidth]{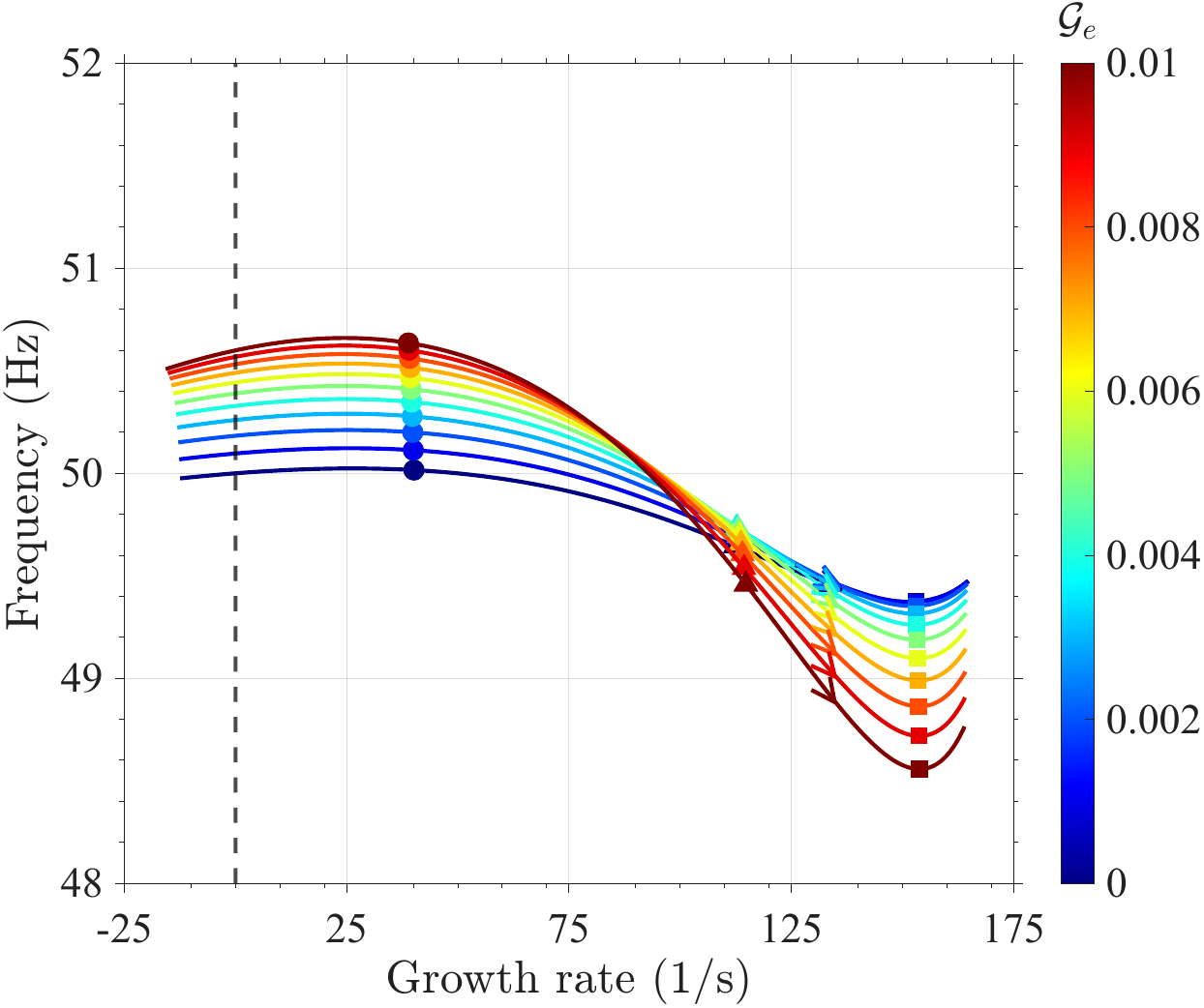}}
    \caption{First-order mode trajectories for a closed--closed elastic combustor at different flame time delays. Arrows indicate increasing flame position, colours denote $\mathcal G_{g,0}$, and the dashed line marks zero growth rate.}
\label{fig:close-close}
\end{figure}

Figure~\ref{fig:close-close} shows the first-order mode trajectories of the elastic combustor under closed--closed boundary conditions for different flame time delays. For a rigid combustor with flame time delays of $0.1$--$1\;\mathrm{ms}$, figure~\ref{fig:close-close}(a--c) shows that the first-order mode growth rate first increases and then decreases as the flame moves from the inlet to the outlet. The modal growth rate remains negative near the inlet but is positive for most other flame positions. Over this range of flame time delays, the rigid combustor is therefore thermoacoustically stable only when the flame is near the inlet.

After a non-zero wall-deformation response is introduced, all first-order modes with positive growth rates move progressively towards the zero-growth-rate line as $\mathcal G_{g,0}$ increases. The reduction in growth rate is more pronounced at shorter flame time delays and when the flame is near the outlet. Figure~\ref{fig:close-close}(a) shows that, when $\mathcal G_{g,0}$ reaches $0.01$, the first-order mode growth rates associated with flame positions near the outlet begin to fall below zero, appreciably enlarging the thermoacoustically stable region of the combustor. When the flame time delay reaches $1\;\mathrm{ms}$, increasing $\mathcal G_{g,0}$ again reduces the positive growth rates, although the stabilising effect is weaker than at shorter flame time delays. 

At longer flame time delays, the dependence of the first-order mode on flame position changes. For the rigid combustor, the first-order mode growth rate generally increases as the flame moves from the inlet to the outlet, while its maximum positive value decreases as the flame time delay increases. As at shorter delays, increasing $\mathcal G_{g,0}$ reduces all positive growth rates in figure~\ref{fig:close-close}(d--e), but the stabilising effect is now more pronounced near the inlet. 

\subsubsection{Modal evolution under a strong wall-deformation response}
The preceding analysis shows that the wall-deformation response suppresses the unstable thermoacoustic mode at short flame time delays. To examine the effect of a strong response further, $\tau_f=0.1\;\mathrm{ms}$ is fixed and the range of $\mathcal G_{g,0}$ is extended from $0.01$ to $0.1$. The evolution of the first-order mode is then analysed for all four acoustic boundary conditions.

\begin{figure}[htpb!]
\centering 
    \subfigure[open--open]{\includegraphics[width=0.48\textwidth]{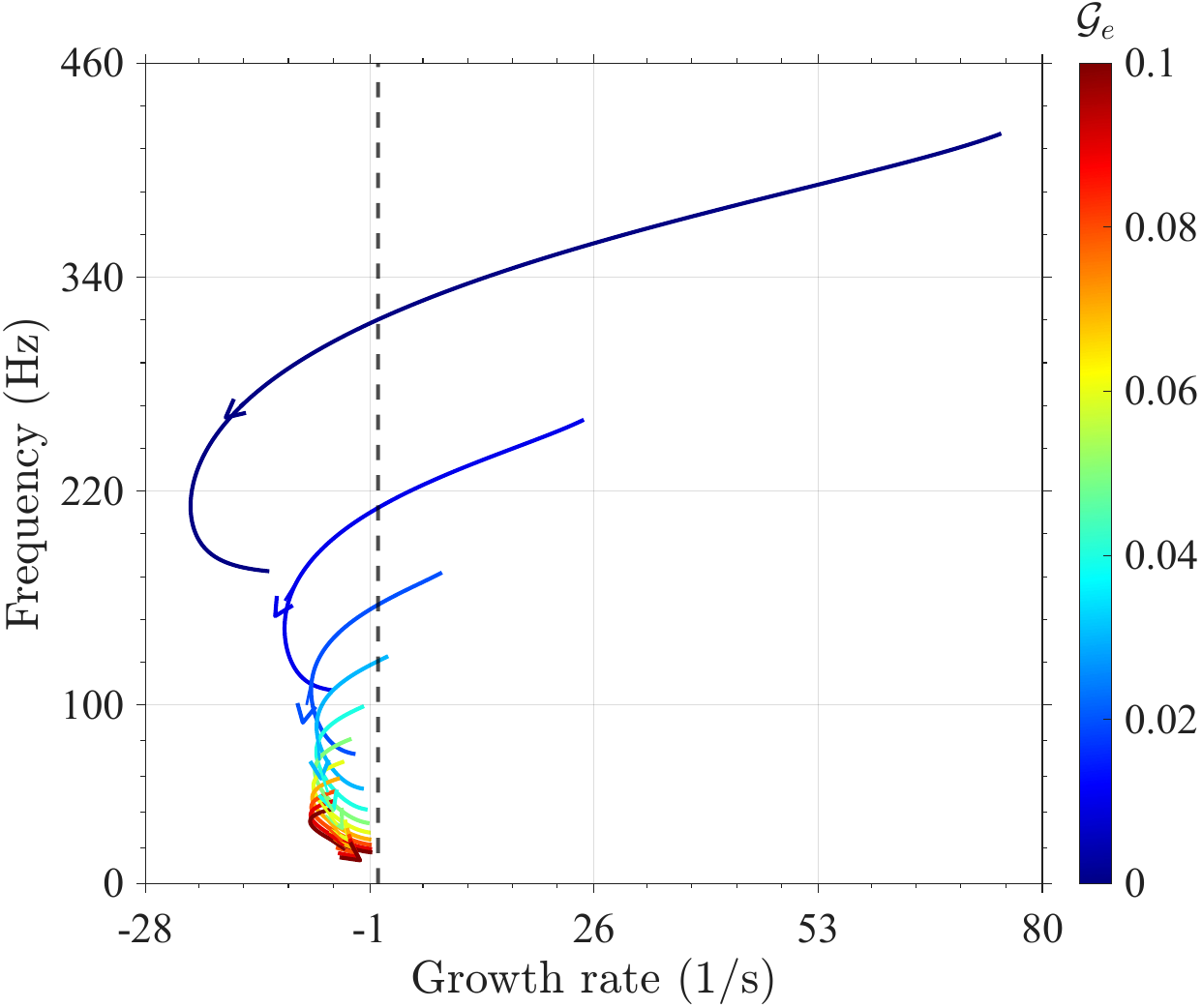}}
    \subfigure[open--closed]{\includegraphics[width=0.48\textwidth]{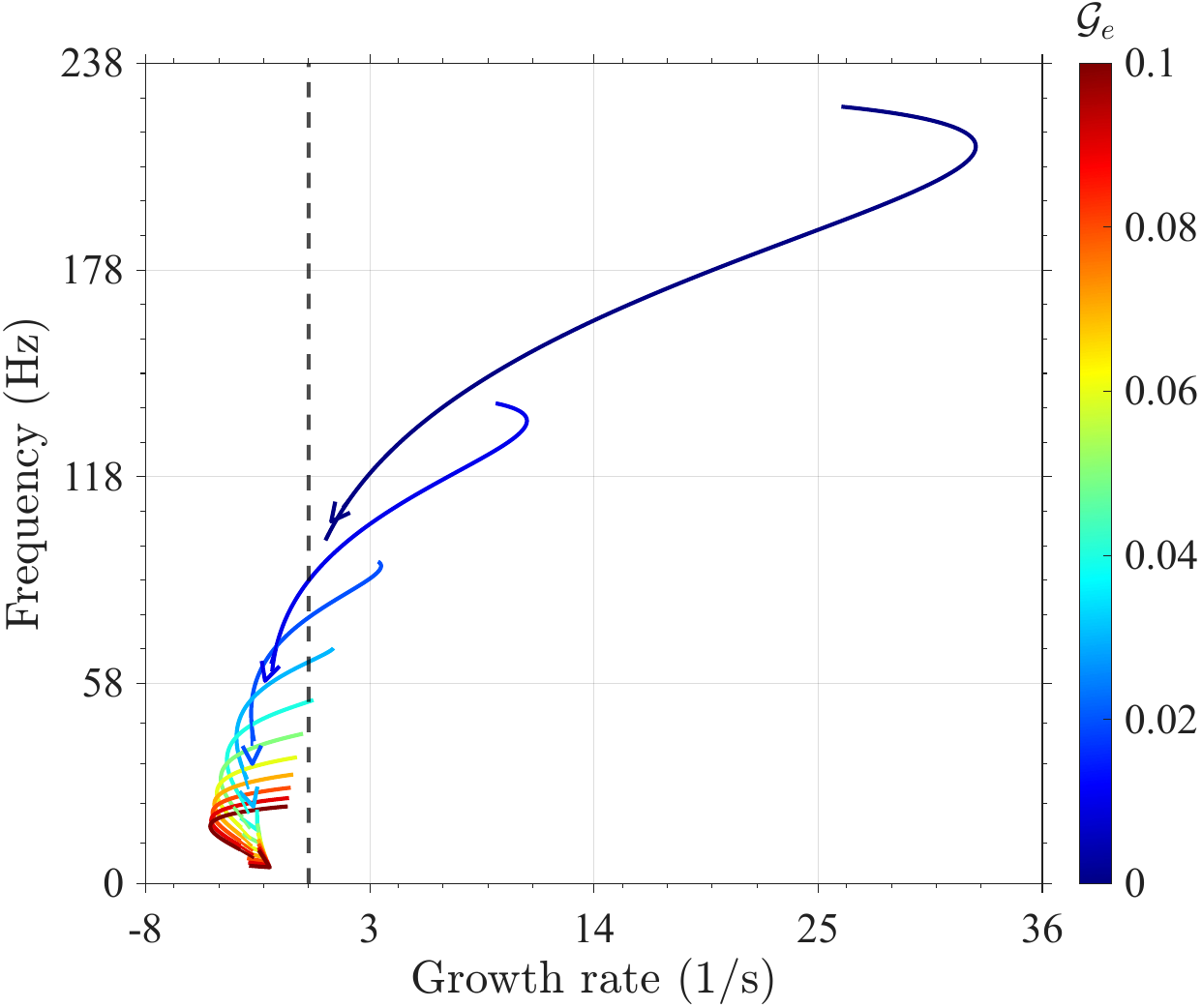}}
    \subfigure[closed--open]{\includegraphics[width=0.48\textwidth]{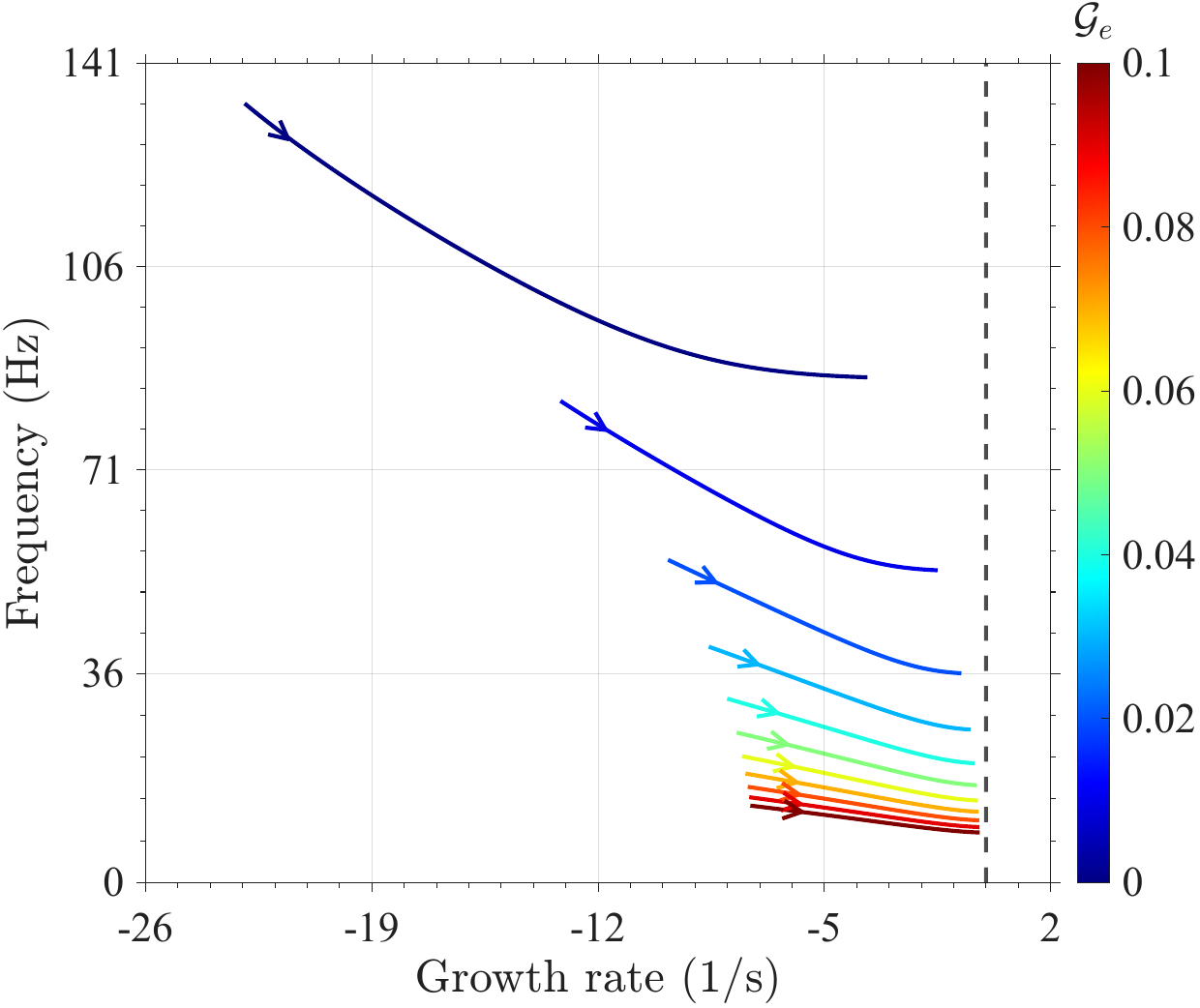}}
    \subfigure[closed--closed]{\includegraphics[width=0.48\textwidth]{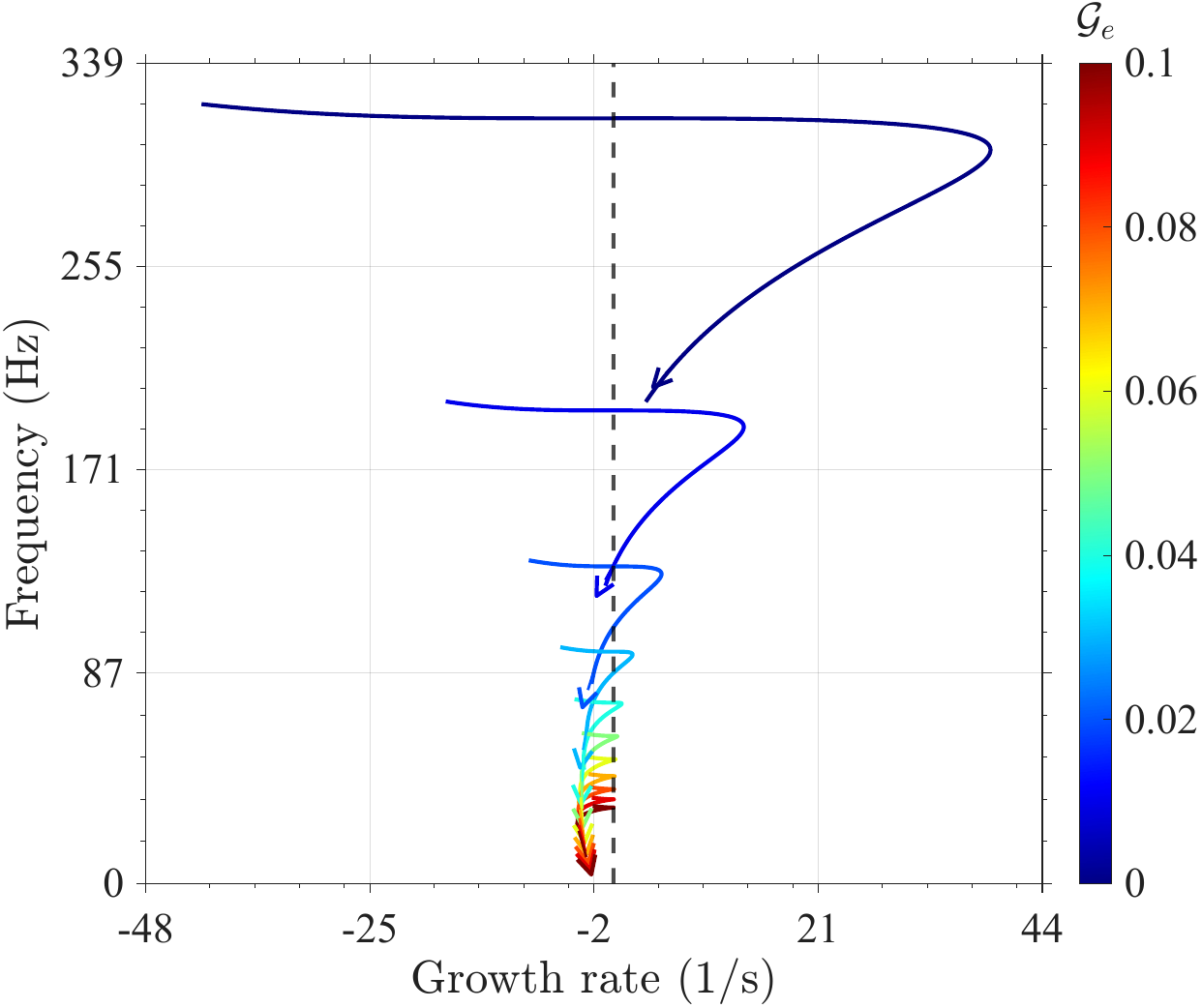}}
    \caption{First-order mode trajectories under the four boundary combinations with strong wall deformation. Arrows indicate increasing flame position, colours denote $\mathcal G_{g,0}$, and the dashed line marks zero growth rate.}
\label{fig:strong-elasticity}
\end{figure}

As shown in figure~\ref{fig:strong-elasticity}(a--d), increasing $\mathcal G_{g,0}$ generally reduces the growth rates and shifts the modes into the left half-plane. Global stability is achieved for the open--open boundary when $\mathcal G_{g,0}>0.04$, and for the open--closed and closed--closed boundaries when $\mathcal G_{g,0}>0.05$. The closed--open case is already globally stable for the rigid combustor. In particular, when $\mathcal G_{g,0}>0.05$, the first-order mode remains in the left half-plane for all four boundary conditions, indicating global thermoacoustic stability irrespective of flame position.

These numerical results show that increasing $\mathcal G_{g,0}$ generally reduces the positive growth rates of the first acoustic mode under all four boundary conditions. For an initially stable mode, a small deformation-response perturbation may shift the growth rate towards zero without causing instability. The results agree with the theoretical predictions in section~\ref{sec:reflected-modes}. For short flame time delays and sufficiently strong wall deformation, the first-order mode remains stable for all flame positions and boundary conditions, indicating the potential of pressure-induced wall deformation for suppressing thermoacoustic instability.

\section[Three-dimensional flame-acoustic-structure simulations]{Three-dimensional flame--acoustic--structure simulations}
\label{sec:three-dimensional-simulations}

In this section, three-dimensional eigenvalue calculations are performed using the finite-element method to investigate acoustic--flame--structure interactions without invoking the quasi-static approximation. Elastic combustors with circular and square cross-sections are considered. Eigenvalues predicted by the characteristic equation and three-dimensional simulations are compared, and the spatial distributions of structural displacement and acoustic pressure are analysed for different wall thicknesses. These calculations further test the theoretical predictions and examine the suppression of thermoacoustic instability by pressure-induced deformation in realistic three-dimensional structures.

The three-dimensional simulations are performed in COMSOL Multiphysics. Complex eigenfrequencies are computed using the ARPACK eigensolver~\citep{LehoucqEtAl1998}. The model comprises the Pressure Acoustics, Shell and Flame Model. The acoustic field and structure are coupled bidirectionally through the Acoustic--Structure Boundary, and the flame response is represented by the same $n$--$\tau$ model used above.

\begin{figure}[htbp!]
\centering 
    \subfigure[circular combustor]{\includegraphics[width=0.48\textwidth]{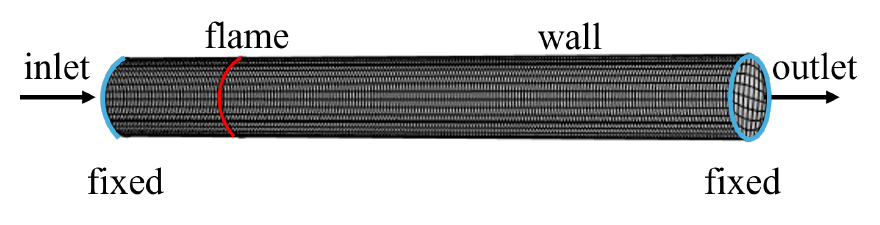}}
    \subfigure[square combustor]{\includegraphics[width=0.48\textwidth]{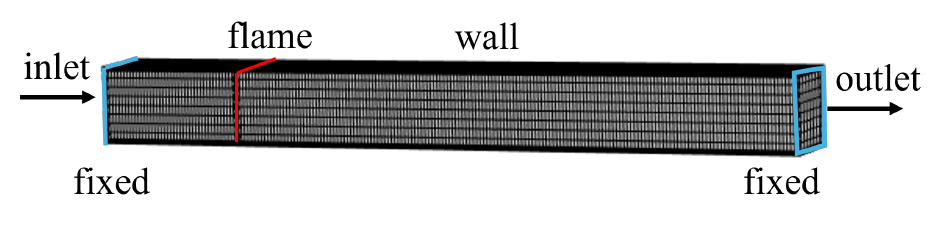}}
    \caption{Three-dimensional simulation domains for elastic combustors with circular and square cross-sections.}
\label{3D_geo}
\end{figure}

Separate calculations are performed for elastic combustors with circular and square cross-sections. As shown in figure~\ref{3D_geo}, both acoustic domains have a total length $L=1.0\;\mathrm{m}$ and a flame position $x_f/L=0.25$. The circular combustor has radius $R=5.642\times10^{-2}\,\mathrm{m}$, while the square combustor has side length $a=0.10\,\mathrm{m}$; these dimensions are chosen such that the two combustors have the same cross-sectional area. Each calculation has approximately $5.0\times10^5$ degrees of freedom. Open or closed acoustic boundaries are imposed independently at the inlet and outlet. The open end satisfies the pressure-release condition $p'=0$, whereas the closed end has zero normal acoustic velocity, yielding the open--open, open--closed, closed--open and closed--closed boundary combinations. The structural ends of both combustors are fixed. Table~\ref{tab:comsol-parameters} lists the geometric dimensions, material properties and flame-model parameters used in the calculations.
\vspace{-10pt}
\begin{table}[htbp!]
\centering
\caption{Key parameters used in the COMSOL eigenfrequency simulations.}
\label{tab:comsol-parameters}
\small
\setlength{\tabcolsep}{5pt}
\renewcommand{\arraystretch}{1.3}

\resizebox{\textwidth}{!}{
\begin{tabular}{cccccccc}
\hline
\hline

Geometry
& $L$ [m]
& $x_f/L$
& $R/a$ [m]
& $\bar{u}_1$ [m\,s$^{-1}$]
& $\bar{\rho}_1$ [kg\,m$^{-3}$]
& $T_1$ [K]
& $\bar{p}_1$ [kPa]
\\
\hline

Circular
& $1.0$
& $0.25$
& $5.642\times10^{-2}$
& $3.47$
& $1.20$
& $300$
& $101.325$
\\

Square
& $1.0$
& $0.25$
& $1.000\times10^{-1}$
& $3.47$
& $1.20$
& $300$
& $101.325$
\\

\hline

Geometry
& $T_2/T_1$
& $n$
& $\tau_f$ [s]
& $E$ [GPa]
& $\nu$
& $h_w$ [mm]
& $\rho_L$ [kg\,m$^{-3}$]
\\
\hline

Circular
& $7.0$
& $1.0$
& $1.0\times10^{-4}$
& $69.0$
& $0.33$
& $\{10,\;10^{-1},\;10^{-3}\}$
& $2700$
\\

Square
& $7.0$
& $1.0$
& $1.0\times10^{-4}$
& $69.0$
& $0.33$
& $\{10,\;1,\;10^{-1}\}$
& $2700$
\\

\hline
\hline
\end{tabular}
}
\end{table}

\subsection{Three-dimensional simulations of a circular combustor}
To assess the predictive accuracy of the theoretical model, table~\ref{tab:eigenvalue-comparison-c} compares the first characteristic roots obtained from the theoretical model and the three-dimensional simulations for circular combustors with different shell thicknesses under the four inlet/outlet boundary conditions. Qualitatively, the simulations predict a progressive decrease in first-order mode frequency under all four boundary conditions as the cylindrical shell becomes thinner. For the open--open and open--closed boundaries, the growth rate decreases as the shell-deformation response strengthens, showing that pressure-induced deformation suppresses the initially unstable first thermoacoustic mode. For the closed--open and closed--closed boundaries, the growth rate moves progressively towards zero, but the mode remains stable over the range examined. These trends agree with the preceding theoretical predictions and further validate the predicted influence of cylindrical-shell deformation on the thermoacoustic modes.

\begin{table}[htpb!]
\centering
\caption{Comparison of eigenfrequencies obtained from the theoretical analysis and three-dimensional finite-element simulation for a circular combustor.}
\label{tab:eigenvalue-comparison-c}
\small
\setlength{\tabcolsep}{6pt}
\renewcommand{\arraystretch}{0.85}

\begin{tabular*}{\textwidth}{@{\extracolsep{\fill}}ccccc@{}}
\toprule
\hline
\hline

\multirow{2}{*}{Boundary condition}
& \multirow{2}{*}{Model}
& \multicolumn{3}{c}{Wall thickness, $h_w$ (mm)} \\
& & $10$ & $10^{-1}$ & $10^{-3}$ \\
& &  &Eigenfrequency (Hz)\\

\hline

\multirow{3}{*}{open--open}
& Quasi-static
& $9.75+334.7\mathrm{i}$
& $9.73+334.3\mathrm{i}$
& $8.05+304.2\mathrm{i}$ \\
& Non-quasi-static
& $9.75+335.0\mathrm{i}$
& $9.75+334.7\mathrm{i}$
& $9.22+306.5\mathrm{i}$ \\
& Relative error (\%)
& $0.00/0.09$
& $0.21/0.12$
& $12.69/0.75$ \\

\midrule
\hline

\multirow{3}{*}{open--closed}
& Quasi-static
& $32.48+210.6\mathrm{i}$
& $32.42+210.4\mathrm{i}$
& $26.83+191.4\mathrm{i}$ \\
& Non-quasi-static
& $32.60+211.4\mathrm{i}$
& $32.54+211.2\mathrm{i}$
& $27.49+193.1\mathrm{i}$ \\
& Relative error (\%)
& $0.37/0.38$
& $0.37/0.38$
& $2.40/0.88$ \\

\midrule
\hline

\multirow{3}{*}{closed--open}
& Quasi-static
& $-17.83+114.2\mathrm{i}$
& $-17.80+114.1\mathrm{i}$
& $-14.73+103.8\mathrm{i}$ \\
& Non-quasi-static
& $-17.73+113.5\mathrm{i}$
& $-17.69+113.4\mathrm{i}$
& $-14.64+103.4\mathrm{i}$ \\
& Relative error (\%)
& $0.56/0.62$
& $0.62/0.62$
& $0.61/0.39$ \\

\midrule
\hline

\multirow{3}{*}{closed--closed}
& Quasi-static
& $-8.23+316.3\mathrm{i}$
& $-8.21+315.9\mathrm{i}$
& $-6.79+287.5\mathrm{i}$ \\
& Non-quasi-static
& $-8.20+316.3\mathrm{i}$
& $-8.18+316.0\mathrm{i}$
& $-6.64+285.0\mathrm{i}$ \\
& Relative error (\%)
& $0.37/0.00$
& $0.37/0.03$
& $2.26/0.88$ \\

\hline
\hline
\end{tabular*}
\end{table}

Quantitatively, at shell thicknesses of $10$ and $10^{-1}\;\mathrm{mm}$, the two methods predict closely matching growth rates and frequencies, with relative errors no greater than $0.62\%$. When the shell thickness is reduced further to $10^{-3}\;\mathrm{mm}$, the discrepancy increases, although the relative frequency error remains below $0.88\%$ and both methods give the same modal-stability classification. The largest relative error in growth rate is $12.69\%$ for the open--open boundary, for which the theoretical and finite-element models predict growth rates of approximately $8.05$ and $9.22\;\mathrm{Hz}$, respectively. The quasi-static theoretical model therefore retains high predictive accuracy. The discrepancy between the model and the three-dimensional simulations arises primarily in the quantitative prediction of growth rates for the thinnest shells considered, with comparatively little effect on modal frequency or stability classification.
\subsubsection{Pressure mode, phase and structural deformation of the circular elastic combustor}
\begin{figure}[htpb!]
\centering 
    \subfigure{\includegraphics[width=0.32\textwidth]{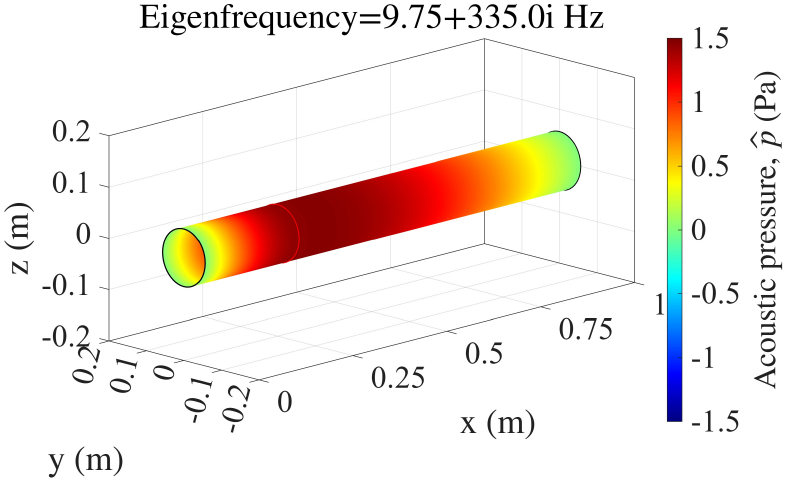}}
    \subfigure{\includegraphics[width=0.32\textwidth]{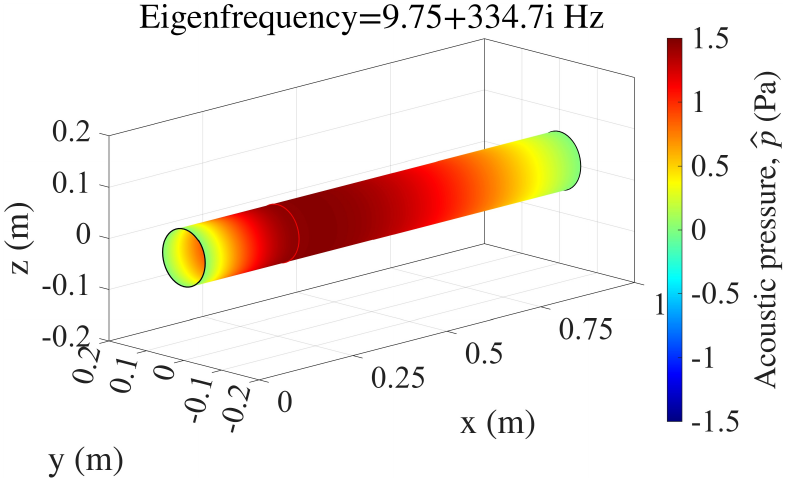}}
    \subfigure{\includegraphics[width=0.32\textwidth]{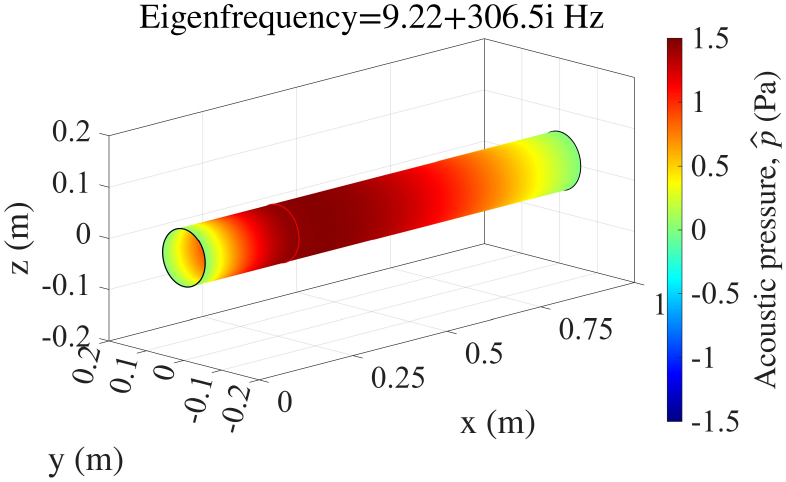}}\vspace{-10pt}
    \subfigure{\includegraphics[width=0.32\textwidth]{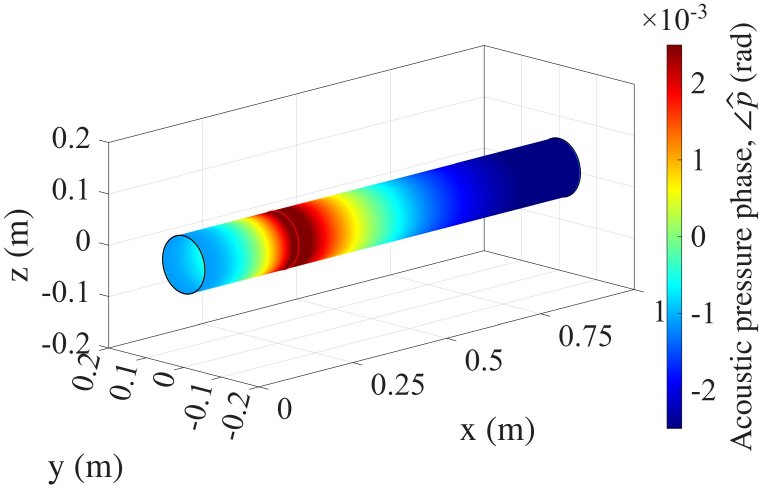}}
    \subfigure{\includegraphics[width=0.32\textwidth]{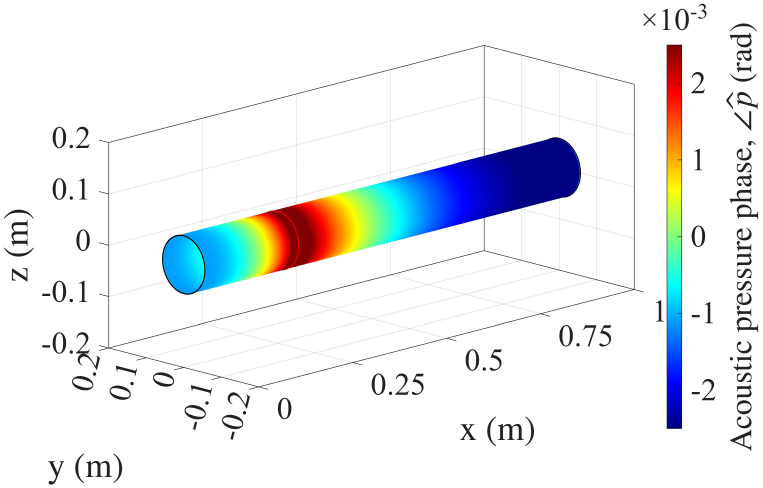}}
    \subfigure{\includegraphics[width=0.32\textwidth]{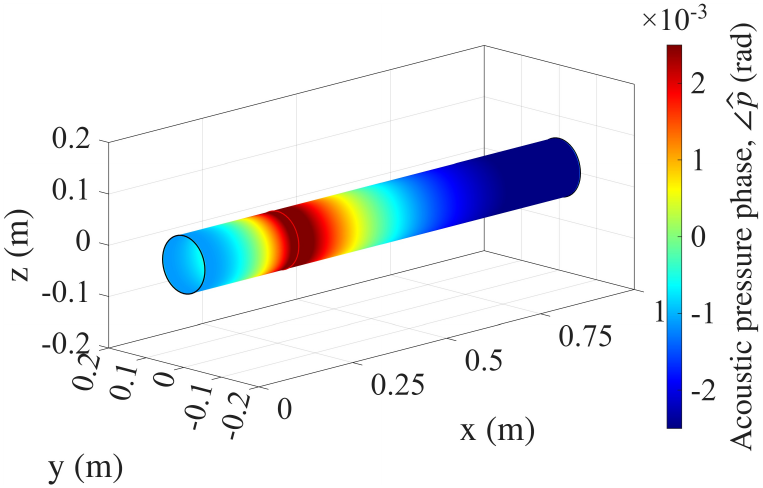}}\vspace{-10pt}
    \subfigure{\includegraphics[width=0.32\textwidth]{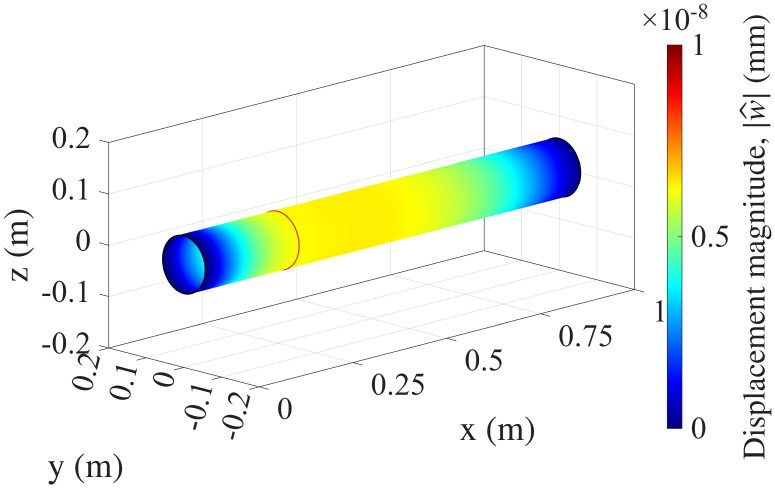}}
    \subfigure{\includegraphics[width=0.32\textwidth]{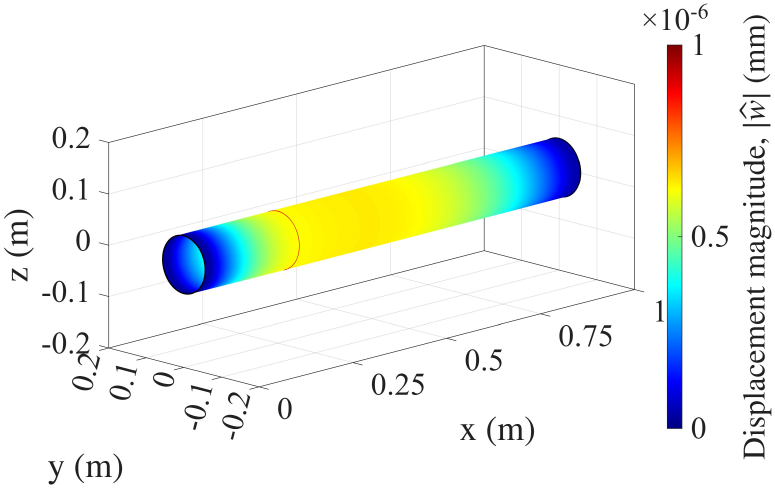}}
    \subfigure{\includegraphics[width=0.32\textwidth]{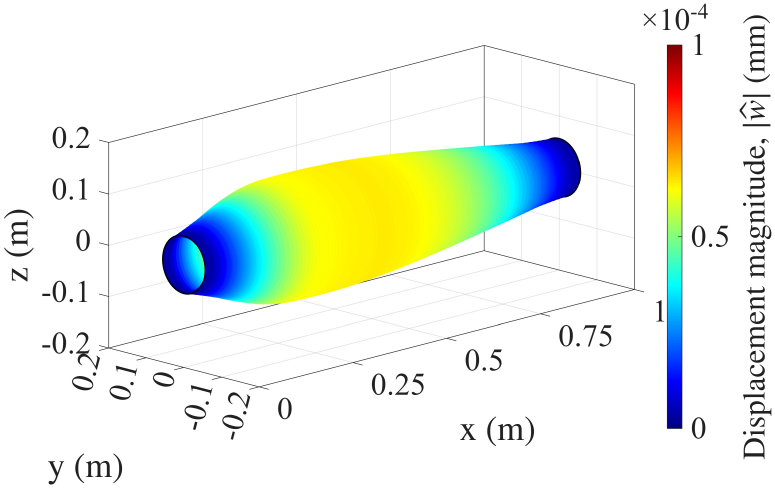}}
 \caption{Pressure mode, phase and structural deformation of the circular elastic combustor with open--open boundary at $h_w=10$ (left), $10^{-1}$ (centre) and $10^{-3}\,\mathrm{mm}$ (right). Red lines indicate the flame position.}
\label{fig:structure_mode_c_open_open}
\end{figure}

\begin{figure}[htpb!]
\centering 
    \subfigure{\includegraphics[width=0.32\textwidth]{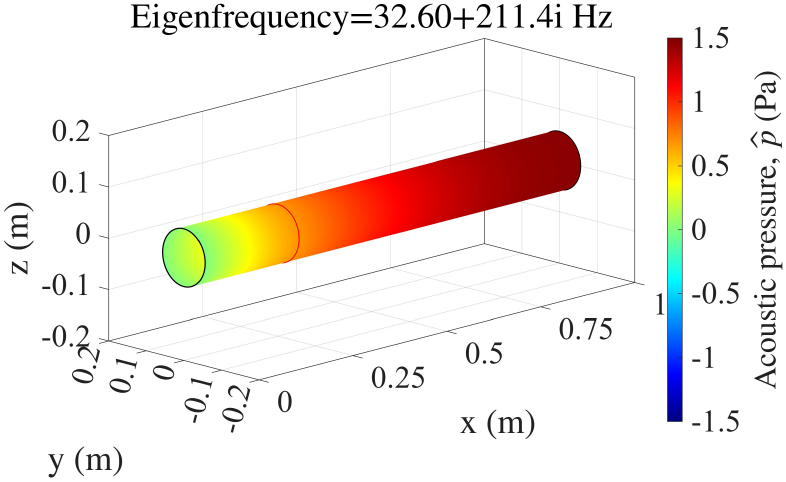}}
    \subfigure{\includegraphics[width=0.32\textwidth]{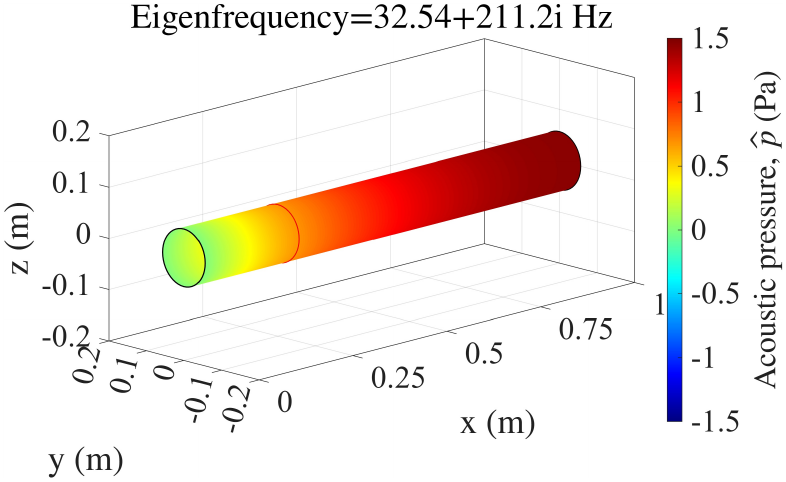}}
    \subfigure{\includegraphics[width=0.32\textwidth]{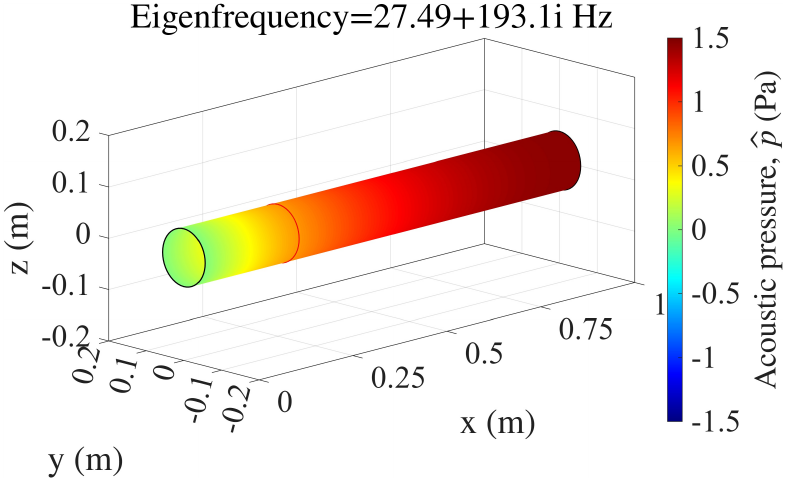}}\vspace{-10pt}
    \subfigure{\includegraphics[width=0.32\textwidth]{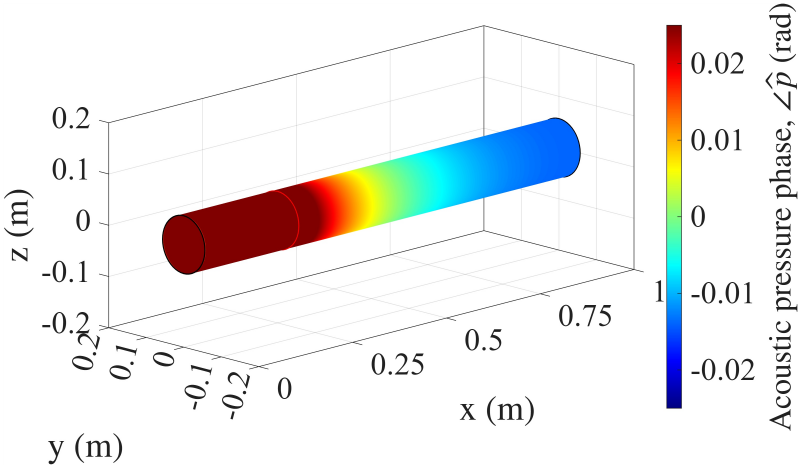}}
    \subfigure{\includegraphics[width=0.32\textwidth]{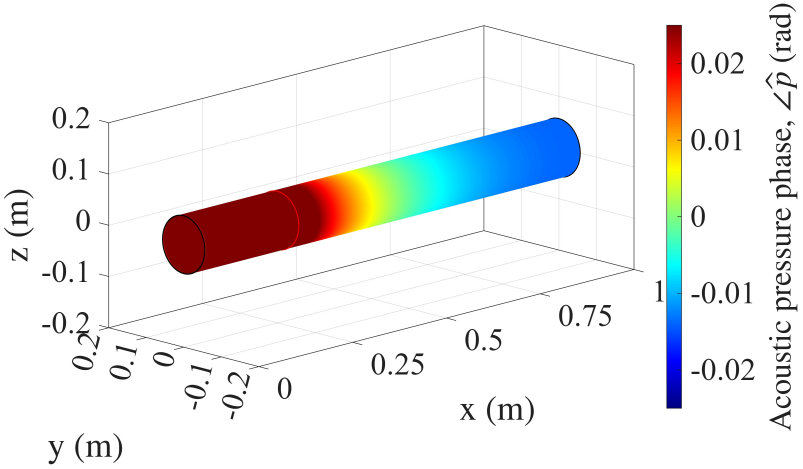}}
    \subfigure{\includegraphics[width=0.32\textwidth]{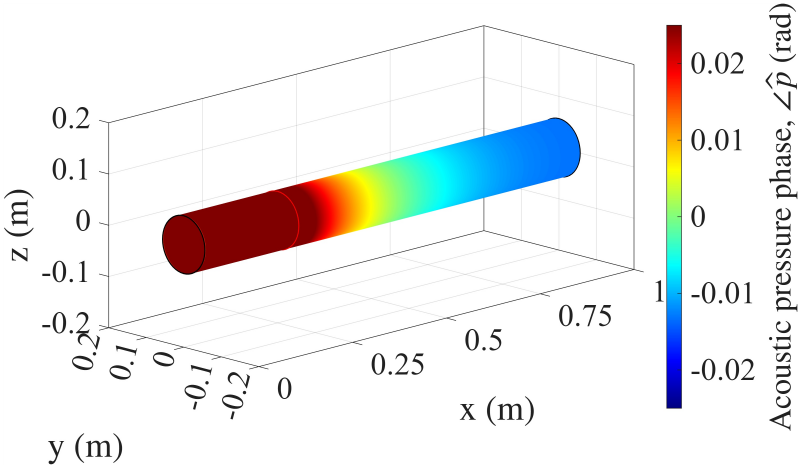}}\vspace{-10pt}
    \subfigure{\includegraphics[width=0.32\textwidth]{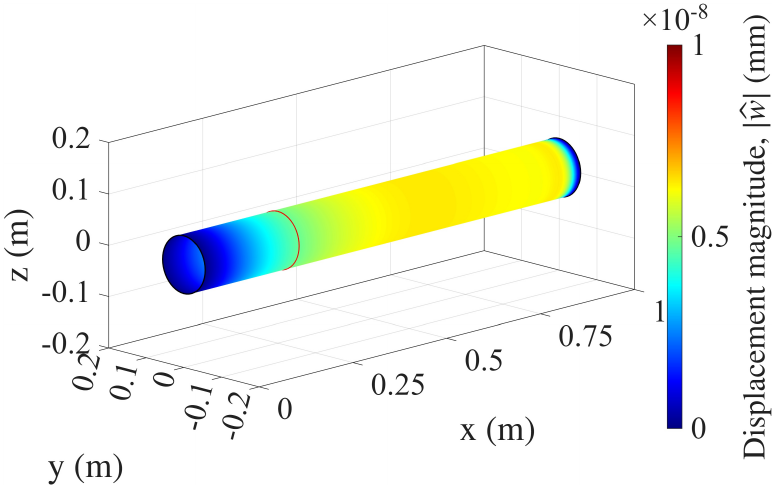}}
    \subfigure{\includegraphics[width=0.32\textwidth]{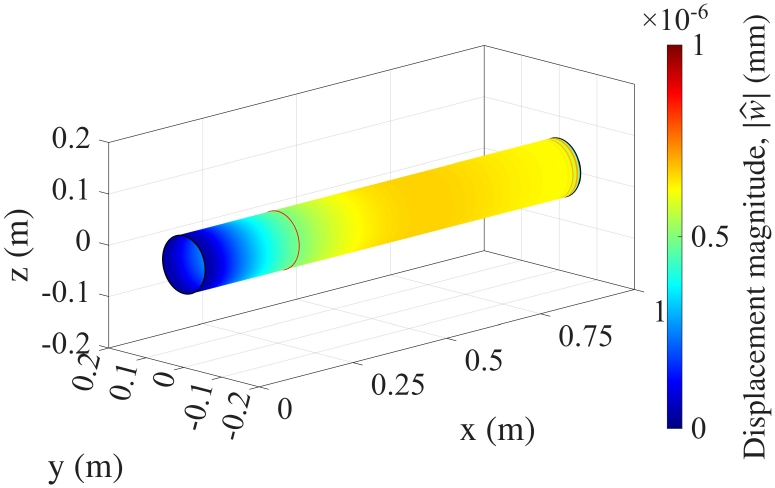}}
    \subfigure{\includegraphics[width=0.32\textwidth]{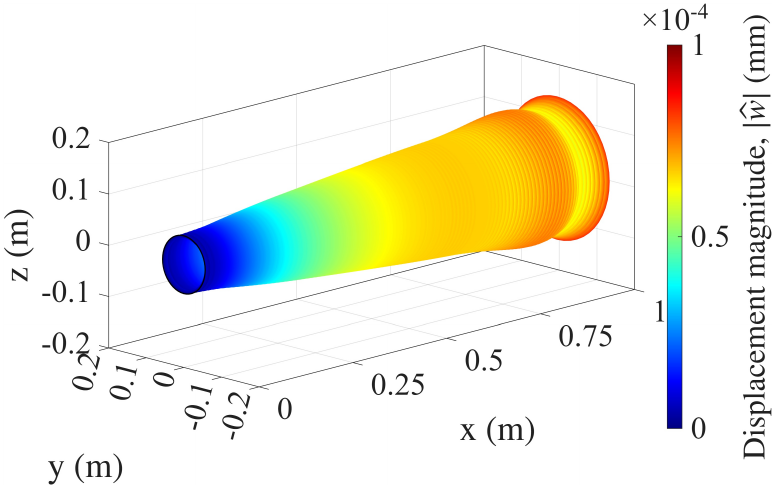}}
 \caption{Pressure mode, phase and structural deformation of the circular elastic combustor with open--closed boundary at $h_w=10$ (left), $10^{-1}$ (centre) and $10^{-3}\,\mathrm{mm}$ (right). Red lines indicate the flame position.}
\label{fig:structure_mode_c_open_close}
\end{figure}

\begin{figure}[htbp!]
\centering 
    \subfigure{\includegraphics[width=0.32\textwidth]{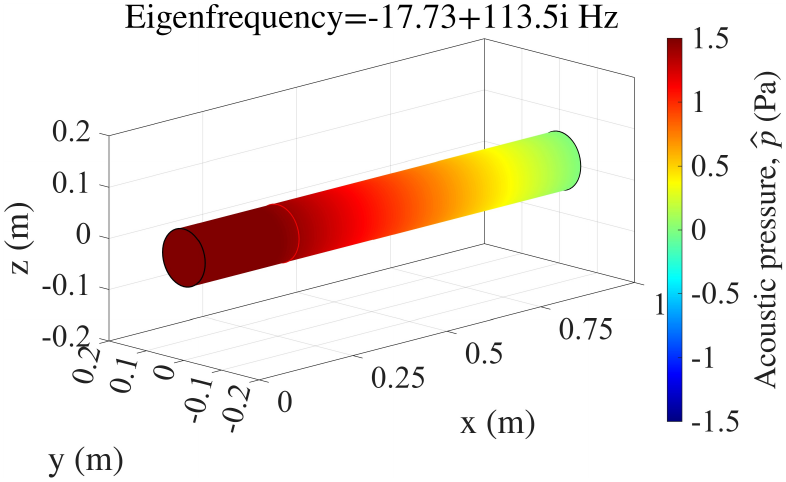}}
    \subfigure{\includegraphics[width=0.32\textwidth]{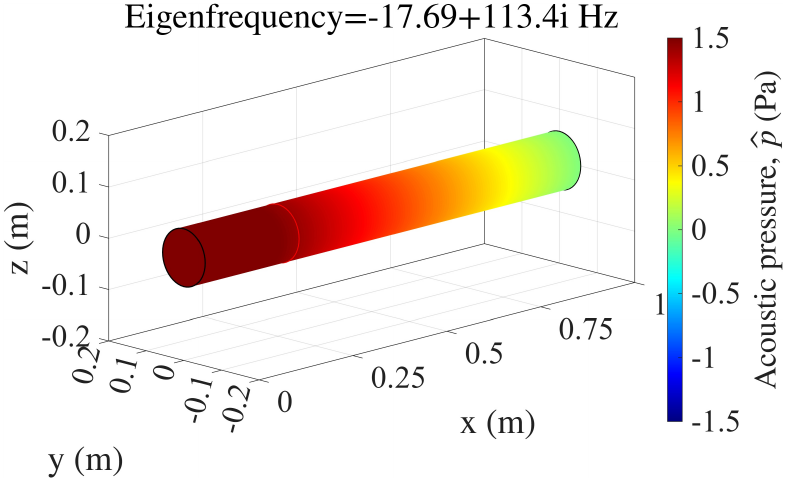}}
    \subfigure{\includegraphics[width=0.32\textwidth]{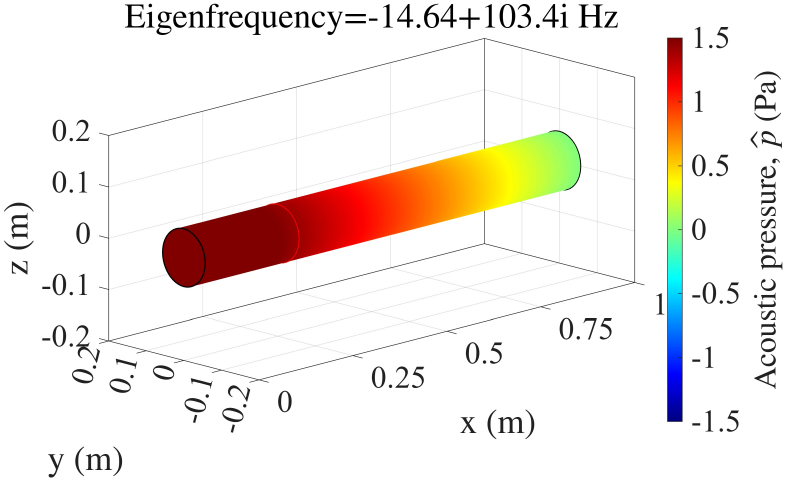}}\vspace{-10pt}
    \subfigure{\includegraphics[width=0.32\textwidth]{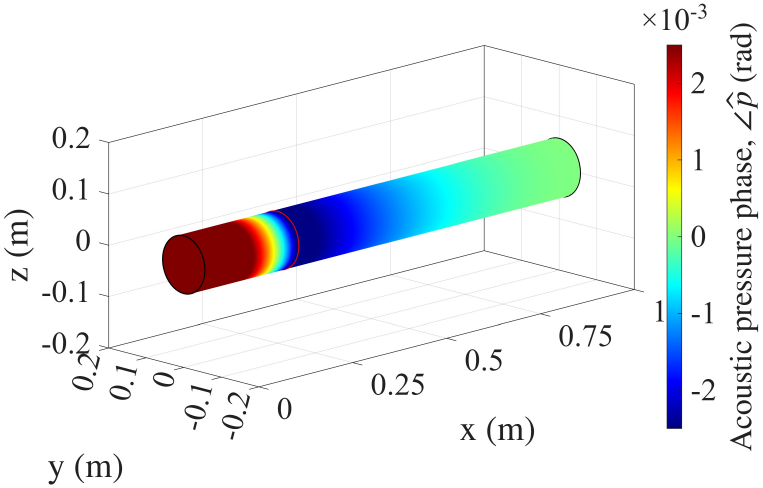}}
    \subfigure{\includegraphics[width=0.32\textwidth]{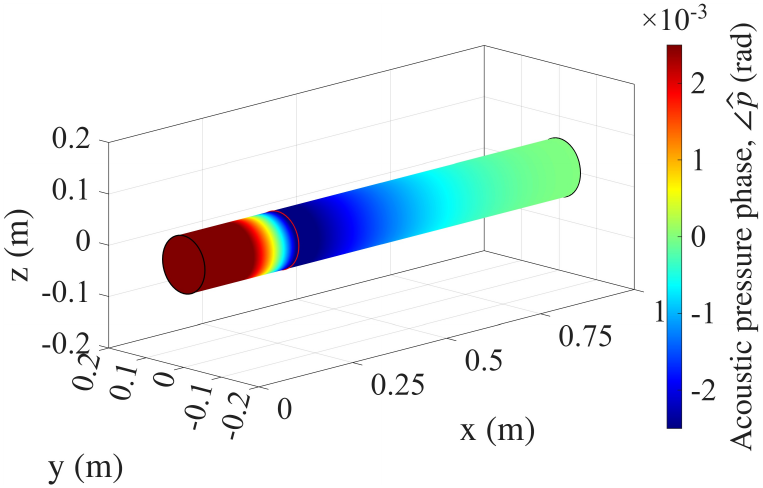}}
    \subfigure{\includegraphics[width=0.32\textwidth]{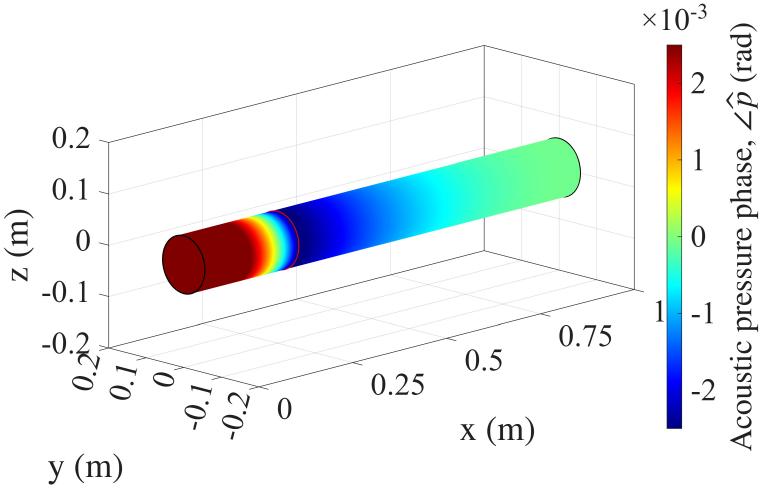}}\vspace{-10pt}
    \subfigure{\includegraphics[width=0.32\textwidth]{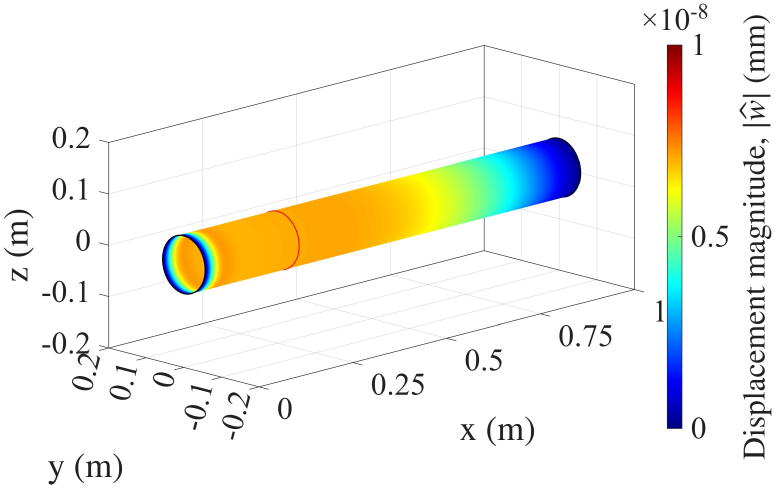}}
    \subfigure{\includegraphics[width=0.32\textwidth]{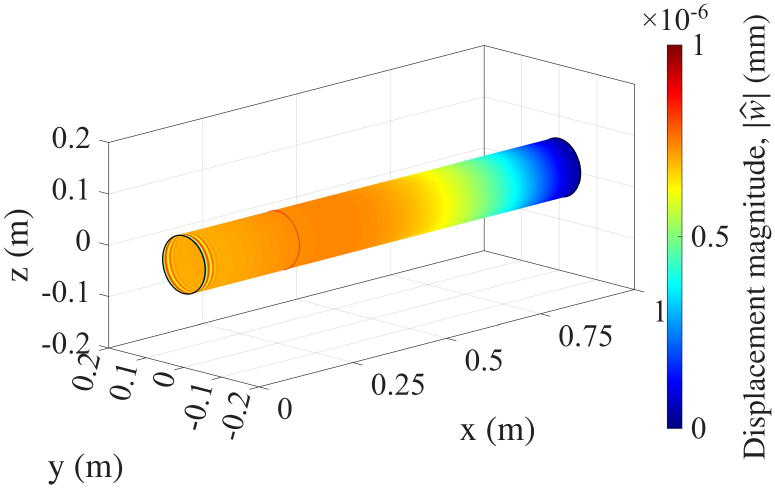}}
    \subfigure{\includegraphics[width=0.32\textwidth]{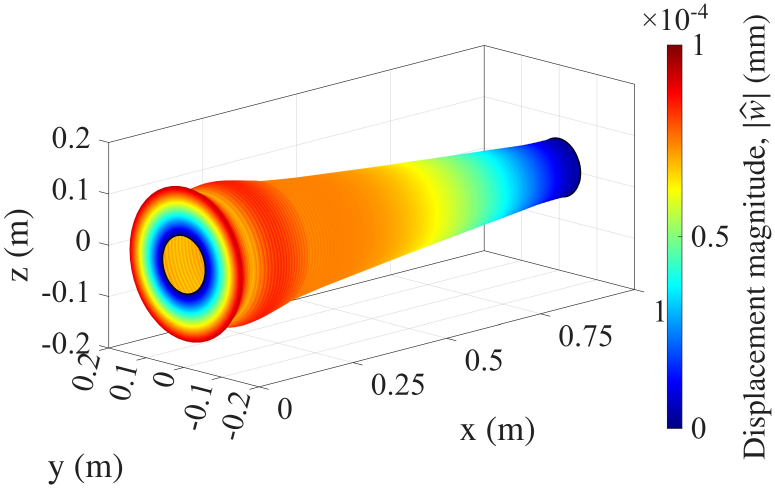}}
 \caption{Pressure mode, phase and structural deformation of the circular elastic combustor with  closed--open boundary at $h_w=10$ (left), $10^{-1}$ (centre) and $10^{-3}\,\mathrm{mm}$ (right). Red lines indicate the flame position.}
\label{fig:structure_mode_c_close_open}
\end{figure}

\begin{figure}[htbp!]
\centering 
    \subfigure{\includegraphics[width=0.32\textwidth]{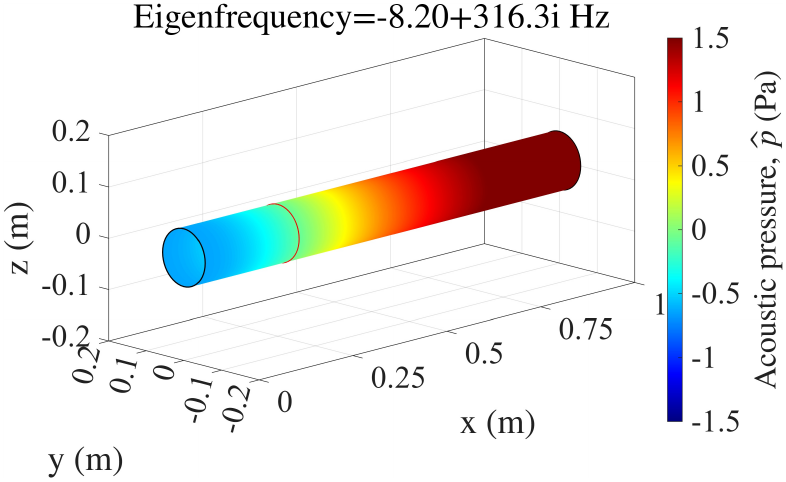}}
    \subfigure{\includegraphics[width=0.32\textwidth]{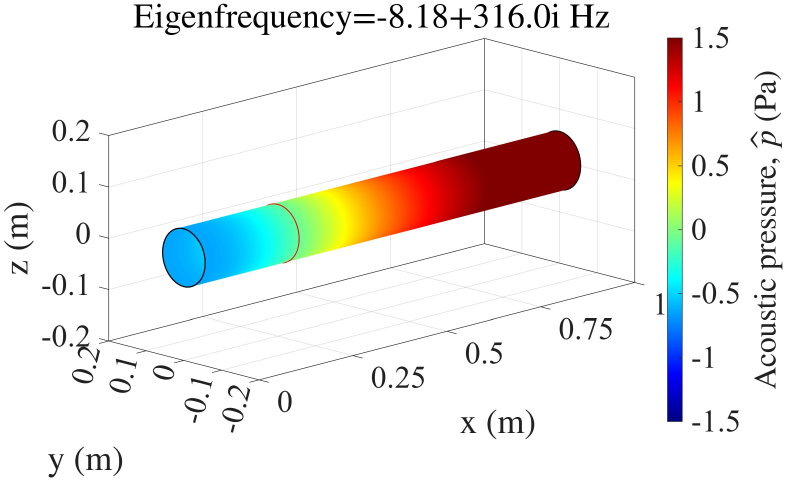}}
    \subfigure{\includegraphics[width=0.32\textwidth]{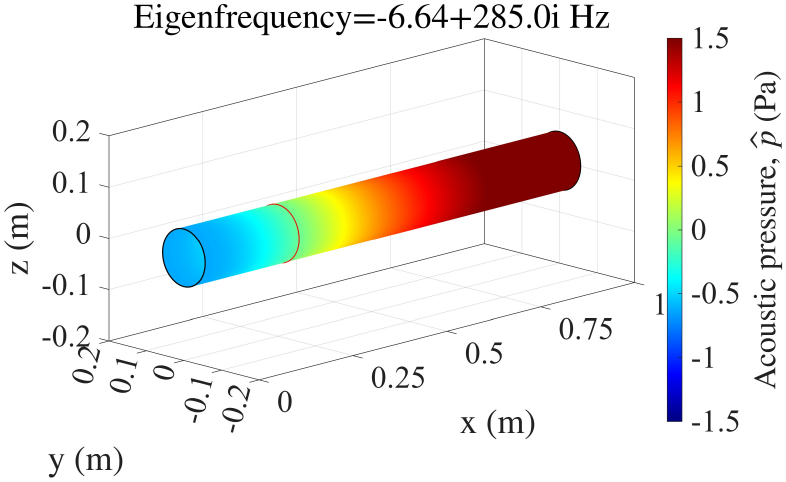}}\vspace{-10pt}
    \subfigure{\includegraphics[width=0.32\textwidth]{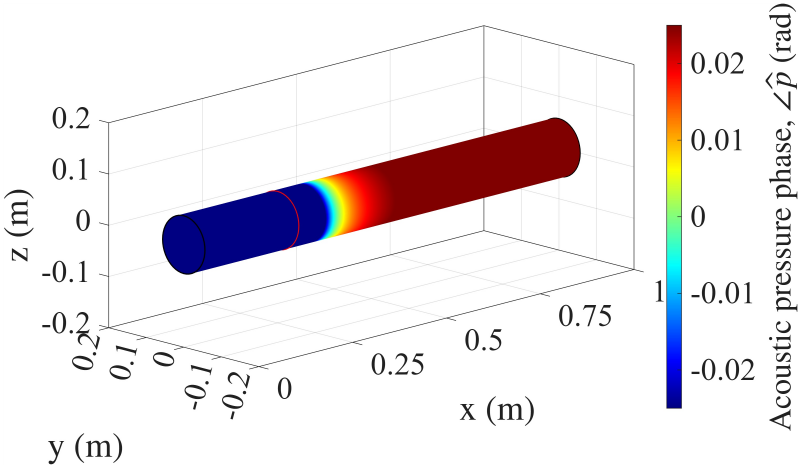}}
    \subfigure{\includegraphics[width=0.32\textwidth]{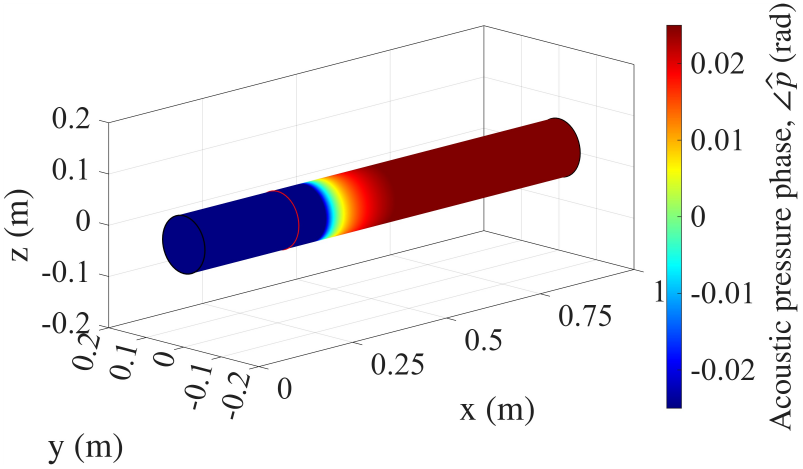}}
    \subfigure{\includegraphics[width=0.32\textwidth]{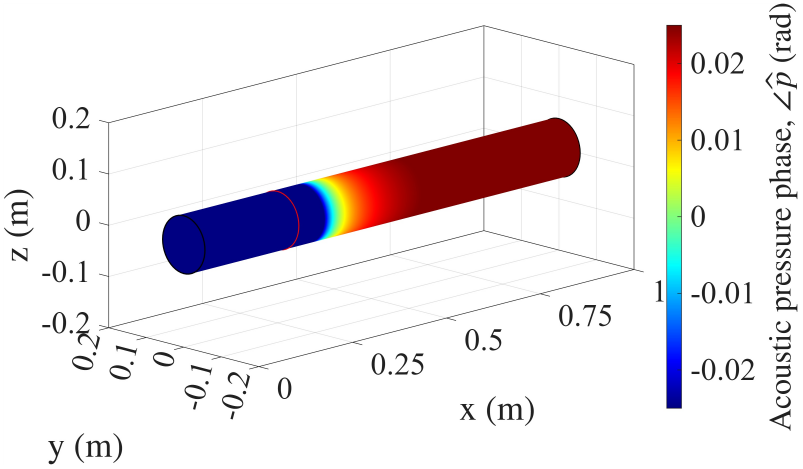}}\vspace{-10pt}
    \subfigure{\includegraphics[width=0.32\textwidth]{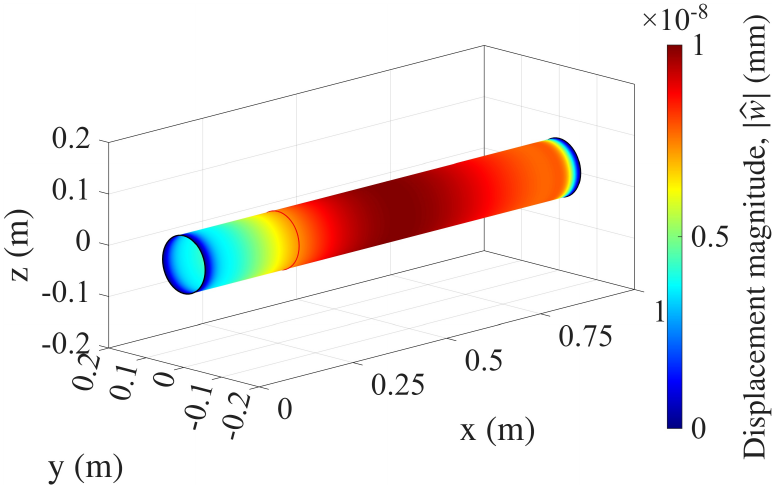}}
    \subfigure{\includegraphics[width=0.32\textwidth]{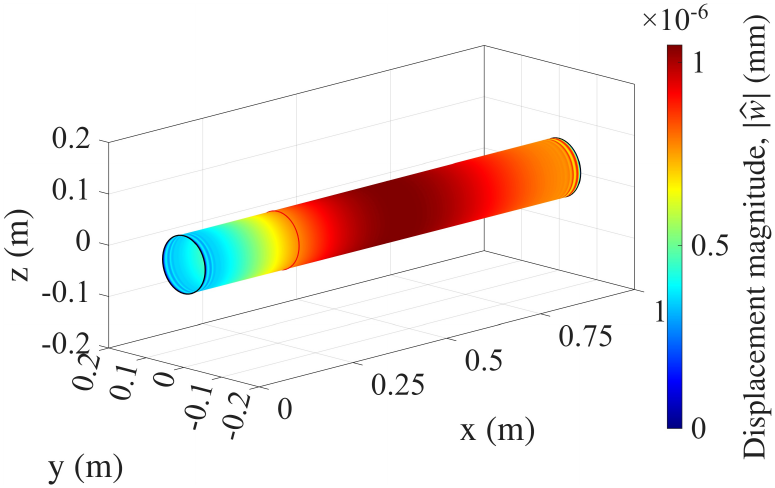}}
    \subfigure{\includegraphics[width=0.32\textwidth]{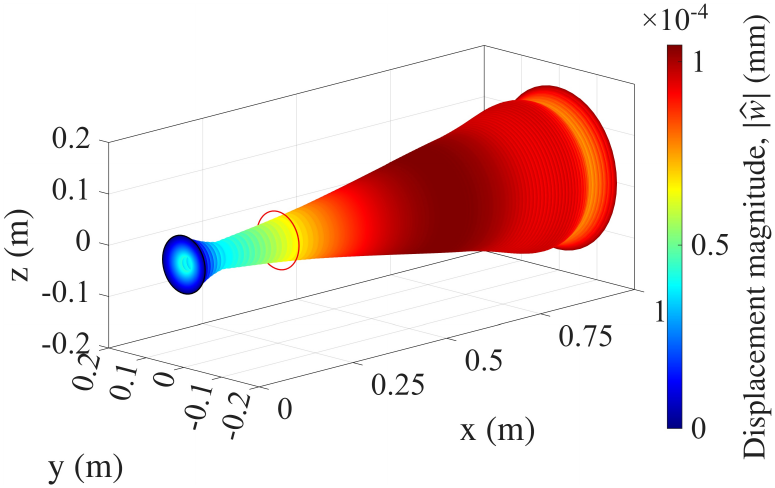}}
 \caption{Pressure mode, phase and structural deformation of the circular elastic combustor with  closed--closed boundary at $h_w=10$ (left), $10^{-1}$ (centre) and $10^{-3}\,\mathrm{mm}$ (right). Red lines indicate the flame position.}
\label{fig:structure_mode_c_close_close}
\end{figure}

The acoustic-pressure modes, phase distributions and cylindrical-shell responses of the circular combustor at different shell thicknesses are examined further in figures~\ref{fig:structure_mode_c_open_open}--\ref{fig:structure_mode_c_close_close}. Because the cylindrical shell has a high bending stiffness, its actual displacements remain small over the parameter range considered. To make the deformation patterns visible, all shell displacements in the figures are magnified by a factor of $10^{6}$.

For the open--open boundary, figure~\ref{fig:structure_mode_c_open_open} shows that, at $h_w=10\;\mathrm{mm}$, the acoustic pressure approaches zero at both open ends and forms a pronounced pressure antinode within the combustor, consistent with the fundamental features of the first longitudinal open--open acoustic mode. The phase varies continuously along the axis, first increasing and then decreasing. The cylindrical shell undergoes only weak radial deformation, with the largest deformation occurring mainly near the middle of the combustor. As the shell thickness decreases from $10\;\mathrm{mm}$ to $10^{-3}\;\mathrm{mm}$, the overall acoustic-pressure mode and phase distribution are retained, with only minor adjustments in their axial distributions. Shell deformation increases markedly and develops more pronounced global radial bulging, although the maximum displacement remains only $0.6\times10^{-4}\;\mathrm{mm}$. Thus, reducing the shell thickness modifies the magnitude of the structural response slightly but does not substantially alter the basic spatial structure of the first acoustic mode.


For the open--closed boundary, figure~\ref{fig:structure_mode_c_open_close} shows that, at $h_w=10\;\mathrm{mm}$, the acoustic pressure increases progressively from the inlet and reaches a large amplitude at the outlet, while the phase varies continuously and decreases monotonically along the axis. The corresponding cylindrical-shell deformation remains small, but the high acoustic-pressure amplitude near the closed end concentrates the structural response in the downstream region of the combustor. As the shell becomes thinner, the pressure mode and phase distribution remain essentially unchanged, whereas the shell's radial deformation increases rapidly. At $h_w=10^{-3}\;\mathrm{mm}$, pronounced local bulging develops near the closed end, and the maximum deformation shifts towards the high-pressure region. Reducing the shell thickness therefore strengthens the structural response without substantially altering the basic spatial structure of the first acoustic mode; accordingly, the characteristic root also changes little.

The closed--open results in figure~\ref{fig:structure_mode_c_close_open} exhibit an acoustic-pressure mode that is approximately the mirror image of that for the open--closed boundary. At $h_w=10\;\mathrm{mm}$, acoustic pressure is high near the closed end and decreases axially towards the open end; the main phase variation is again concentrated near the flame and in regions of large pressure gradient. Radial deformation of the cylindrical shell remains weak, with the larger structural response occurring mainly in the upstream high-pressure region. As the shell thickness decreases, the acoustic-pressure and phase modes retain their spatial structure while the shell deformation increases markedly. At $h_w=10^{-3}\;\mathrm{mm}$, pronounced radial bulging develops upstream, corresponding to the downstream deformation observed under the open--closed boundary condition.

For the closed--closed boundary, figure~\ref{fig:structure_mode_c_close_close} shows that, at $h_w=10\;\mathrm{mm}$, both ends are pressure antinodes. The acoustic pressure changes sign along the axis and forms the pressure node associated with the first longitudinal mode, while the phase varies rapidly in the corresponding region. Owing to the high structural stiffness of the cylindrical shell, its deformation remains weak. As the shell becomes thinner, the overall topology of the acoustic-pressure mode and the phase distribution remain essentially unchanged, while the shell deformation increases progressively. At $h_w=10^{-3}\;\mathrm{mm}$, pronounced non-uniform radial bulging develops downstream, with a deformation amplitude much larger than in the thicker-shell cases.

\subsection{Three-dimensional simulations of a square combustor}
To assess the predictive capability of the theoretical model for a square combustor, table~\ref{tab:eigenvalue-comparison-square-clamped} compares the first characteristic roots obtained from the theoretical model and the three-dimensional simulations at different thicknesses of the flat walls under the four inlet/outlet boundary conditions. The two methods predict the same overall modal-evolution trends. For the open--open and open--closed boundaries, the initially positive real parts of the first characteristic roots decrease continuously as the walls become thinner and progressively approach the zero-growth-rate line, indicating that strengthening the deformation response suppresses the unstable thermoacoustic mode. For the closed--open and closed--closed boundaries, the negative real parts increase as the wall-deformation response strengthens and likewise approach the zero-growth-rate line. These trends are consistent with the preceding theoretical analysis, in which both positive and negative real parts evolve towards the zero-growth-rate line as the wall-deformation response strengthens.

At $h_w=10\,\mathrm{mm}$, the theoretical model and finite-element results agree closely, with relative errors below $1.02\%$. The discrepancies increase as the walls become thinner, reaching maximum errors of $5.06\%$ in growth rate and $2.10\%$ in frequency at $h_w=1\,\mathrm{mm}$, and a frequency error of $11.94\%$ at $h_w=10^{-1}\,\mathrm{mm}$. For the thinnest wall, the theoretical model predicts slightly negative growth rates for the open--open and open--closed cases, whereas the finite-element results remain close to zero. This deviation is attributed to the rapidly increasing wall deformation, for which the small-deformation and quasi-static assumptions become less accurate and three-dimensional deformation and structural-inertia effects become more important. Nevertheless, the model correctly captures the overall trend that wall deformation suppresses unstable thermoacoustic modes.

\begin{table}[H]
\centering
\caption{Comparison of eigenfrequencies obtained from the theoretical analysis and three-dimensional finite-element simulation for a square combustor with four clamped flat plate walls.}
\label{tab:eigenvalue-comparison-square-clamped}
\small
\setlength{\tabcolsep}{6pt}
\renewcommand{\arraystretch}{0.85}

\begin{tabular*}{\textwidth}{@{\extracolsep{\fill}}ccccc@{}}
\toprule
\hline
\hline

\multirow{2}{*}{Boundary condition}
& \multirow{2}{*}{Model}
& \multicolumn{3}{c}{Wall thickness, $h_w$ (mm)} \\
& & $10$ & $1$ & $10^{-1}$ \\
& & \multicolumn{3}{c}{Eigenfrequency (Hz)} \\

\hline

\multirow{3}{*}{open--open}
& Quasi-static
& $9.74+335.0\mathrm{i}$
& $7.75+316.0\mathrm{i}$
& $-8.12+30.0\mathrm{i}$ \\
& Non-quasi-static
& $9.73+335.0\mathrm{i}$
& $7.90+309.5\mathrm{i}$
& $0.05+26.8\mathrm{i}$ \\
& Relative error (\%)
& $0.10/0.00$
& $1.90/2.10$
& $-/11.94$ \\

\midrule
\hline

\multirow{3}{*}{open--closed}
& Quasi-static
& $32.48+211.0\mathrm{i}$
& $28.50+199.0\mathrm{i}$
& $-3.17+19.0\mathrm{i}$ \\
& Non-quasi-static
& $32.64+211.8\mathrm{i}$
& $28.43+199.2\mathrm{i}$
& $0.23+18.7\mathrm{i}$ \\
& Relative error (\%)
& $0.49/0.38$
& $0.25/0.10$
& $-/1.60$ \\

\midrule
\hline

\multirow{3}{*}{closed--open}
& Quasi-static
& $-17.83+114.0\mathrm{i}$
& $-16.34+108.0\mathrm{i}$
& $-4.48+10.0\mathrm{i}$ \\
& Non-quasi-static
& $-17.65+113.1\mathrm{i}$
& $-15.88+107.5\mathrm{i}$
& $-0.16+10.9\mathrm{i}$ \\
& Relative error (\%)
& $1.02/0.80$
& $2.90/0.47$
& $-/8.26$ \\

\midrule
\hline

\multirow{3}{*}{closed--closed}
& Quasi-static
& $-8.22+316.0\mathrm{i}$
& $-7.32+298.0\mathrm{i}$
& $-0.12+28.0\mathrm{i}$ \\
& Non-quasi-static
& $-8.18+316.2\mathrm{i}$
& $-7.71+296.1\mathrm{i}$
& $-0.09+27.3\mathrm{i}$ \\
& Relative error (\%)
& $0.49/0.06$
& $5.06/0.64$
& $-/2.56$ \\

\hline
\hline
\bottomrule
\end{tabular*}
\end{table}

\subsubsection{Pressure mode, phase and structural deformation of the square elastic combustor}
\begin{figure}[htbp!]
\centering 
    \subfigure{\includegraphics[width=0.32\textwidth]{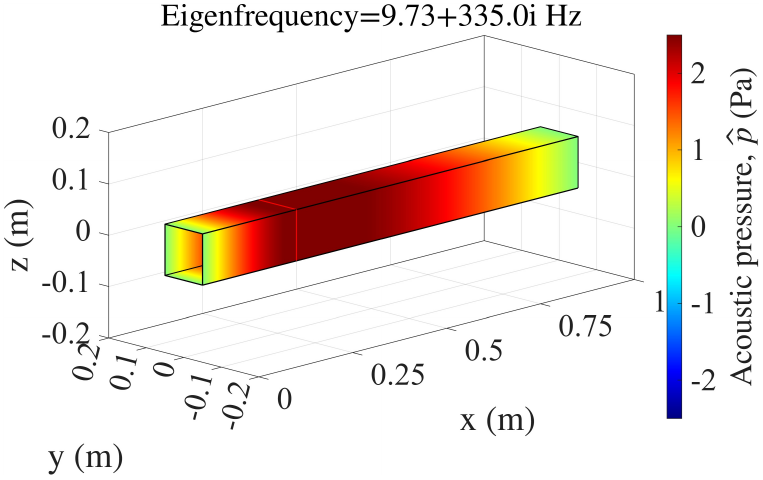}}
    \subfigure{\includegraphics[width=0.32\textwidth]{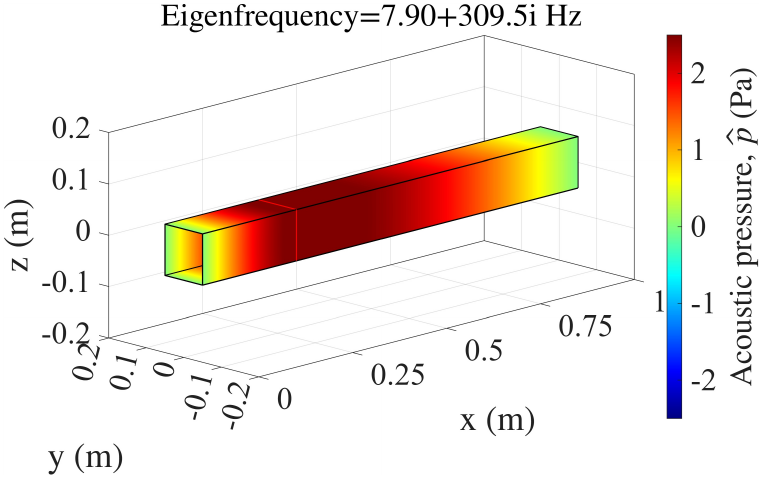}}
    \subfigure{\includegraphics[width=0.32\textwidth]{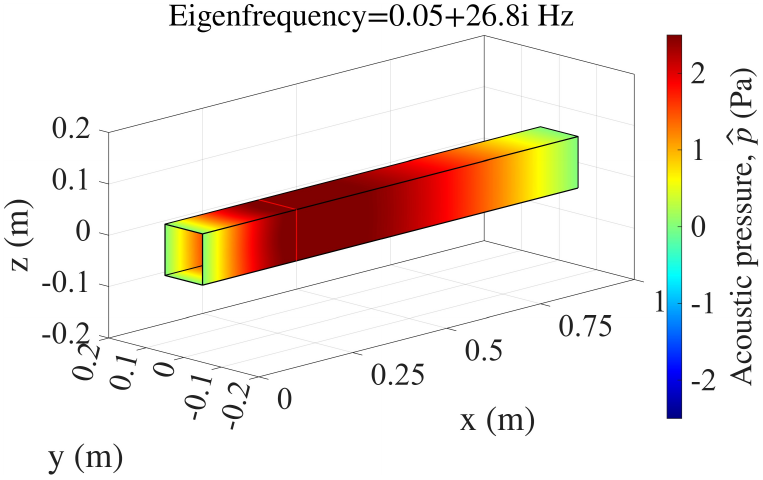}}\vspace{-10pt}
    \subfigure{\includegraphics[width=0.32\textwidth]{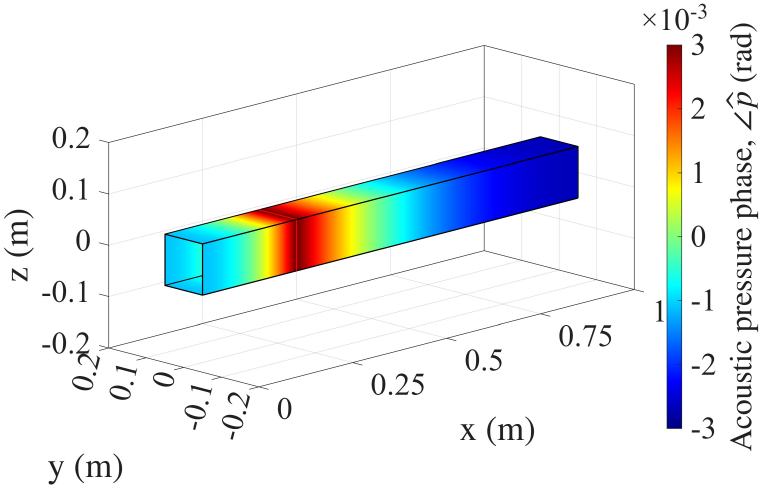}}
    \subfigure{\includegraphics[width=0.32\textwidth]{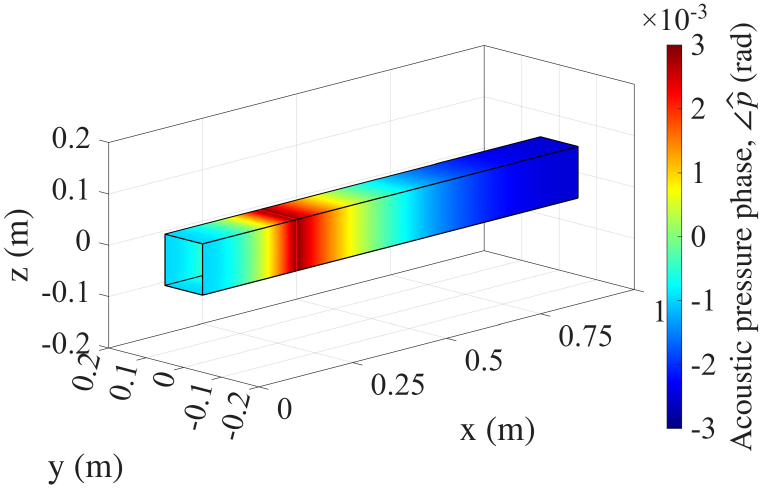}}
    \subfigure{\includegraphics[width=0.32\textwidth]{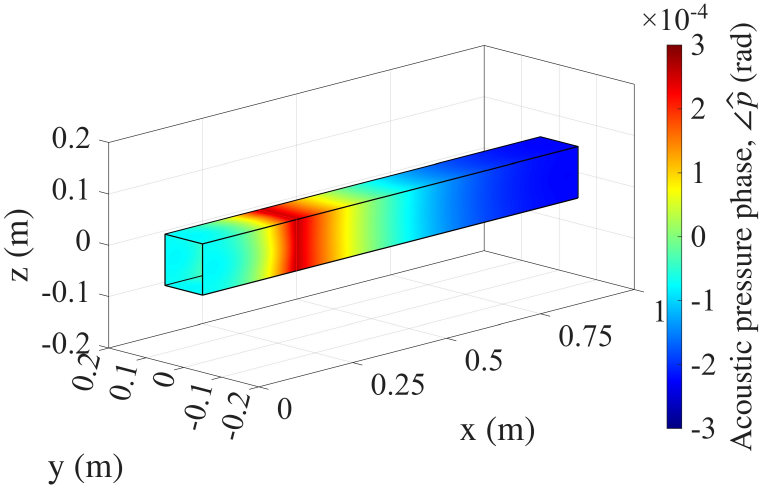}}\vspace{-10pt}
    \subfigure{\includegraphics[width=0.32\textwidth]{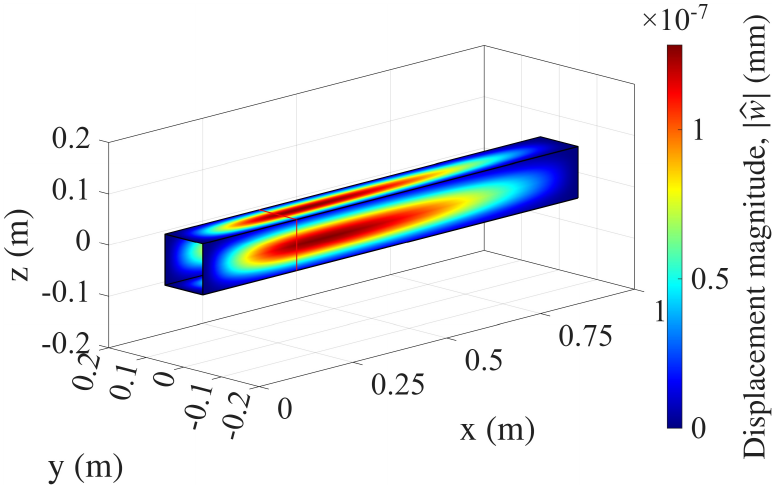}}
    \subfigure{\includegraphics[width=0.32\textwidth]{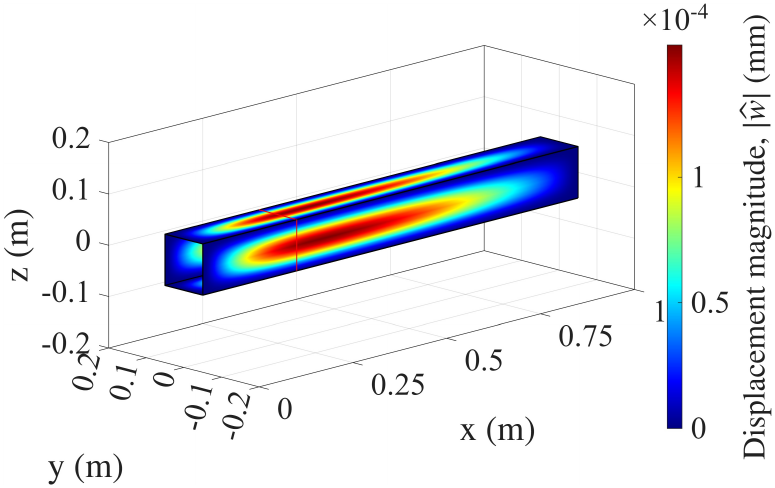}}
    \subfigure{\includegraphics[width=0.32\textwidth]{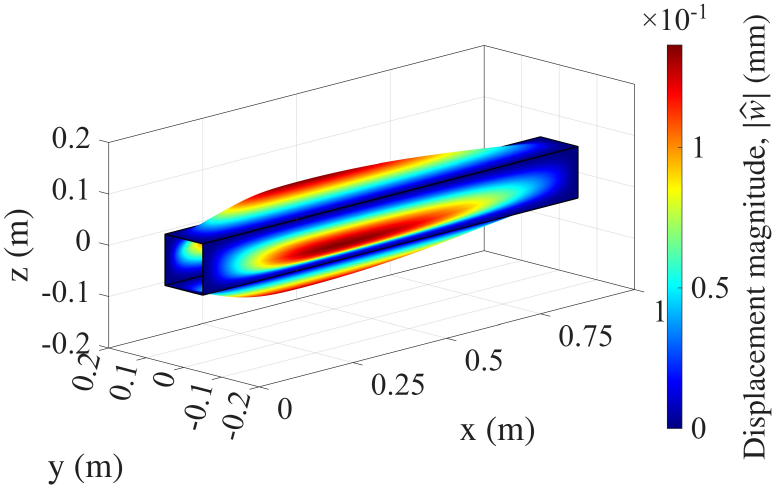}}
 \caption{Pressure mode, phase and structural deformation of the square elastic combustor with open--open boundaries at $h_w=10$ (left), $1$ (centre) and $10^{-1}\,\mathrm{mm}$ (right). Red lines indicate the flame position.}
\label{fig:structure_mode_r_open_open}
\end{figure}

\begin{figure}[htbp!]
\centering 
    \subfigure{\includegraphics[width=0.32\textwidth]{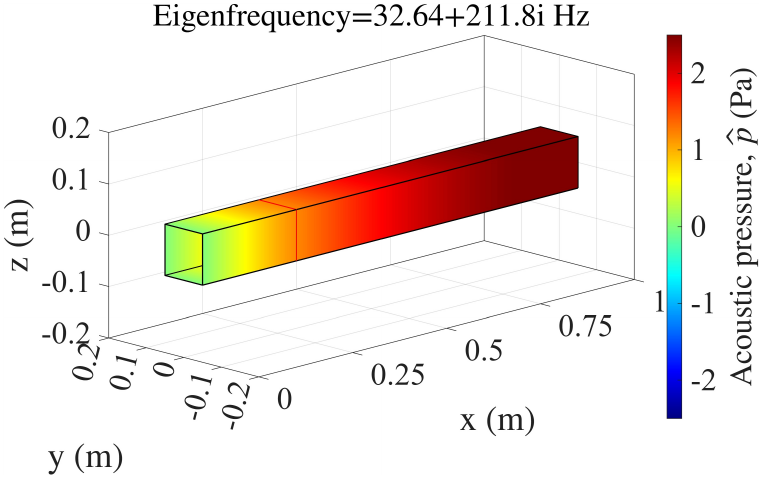}}
    \subfigure{\includegraphics[width=0.32\textwidth]{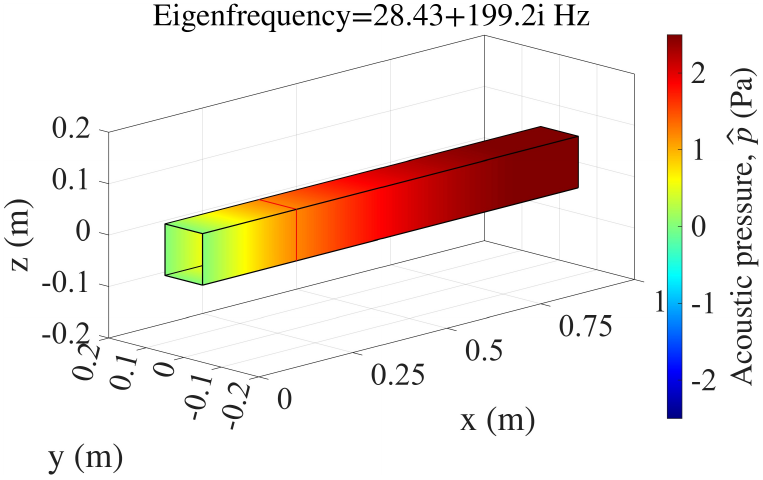}}
    \subfigure{\includegraphics[width=0.32\textwidth]{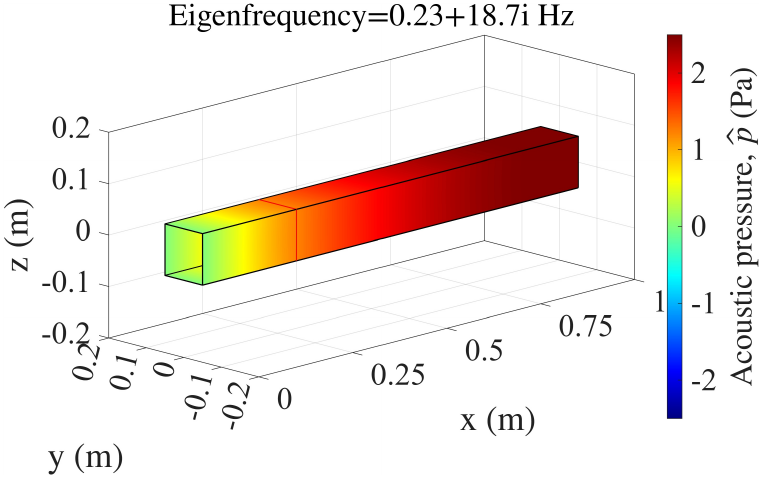}}\vspace{-10pt}
    \subfigure{\includegraphics[width=0.32\textwidth]{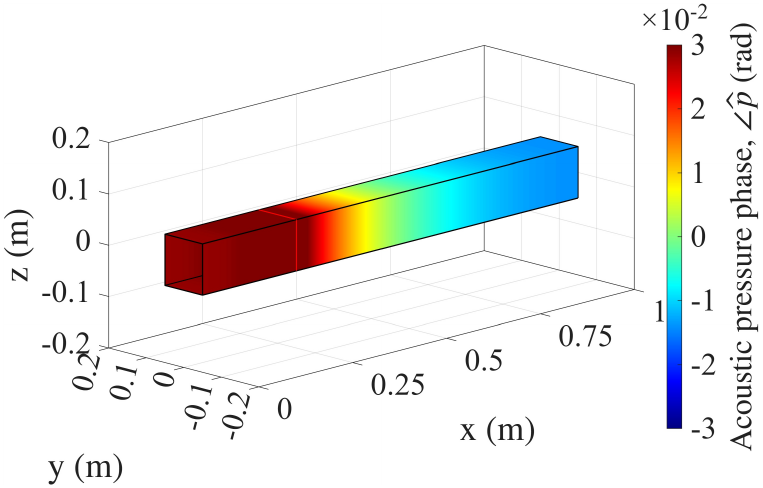}}
    \subfigure{\includegraphics[width=0.32\textwidth]{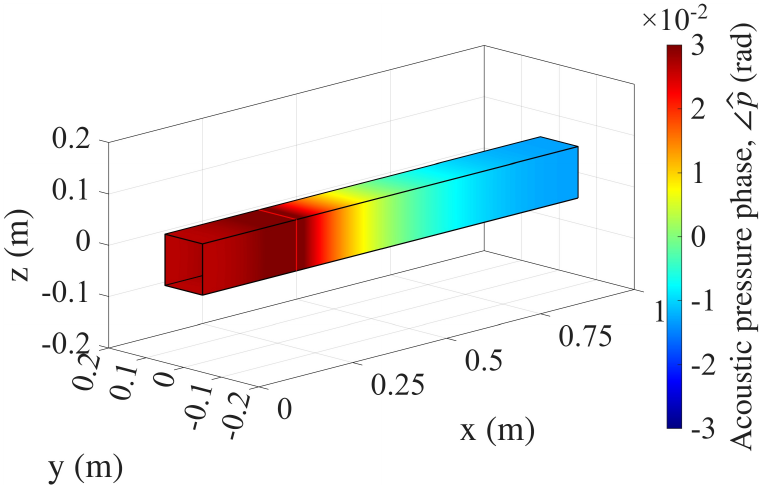}}
    \subfigure{\includegraphics[width=0.32\textwidth]{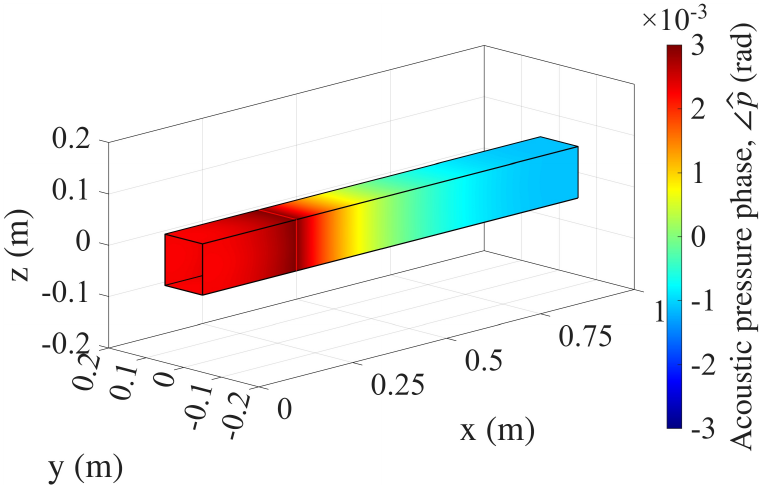}}\vspace{-10pt}
    \subfigure{\includegraphics[width=0.32\textwidth]{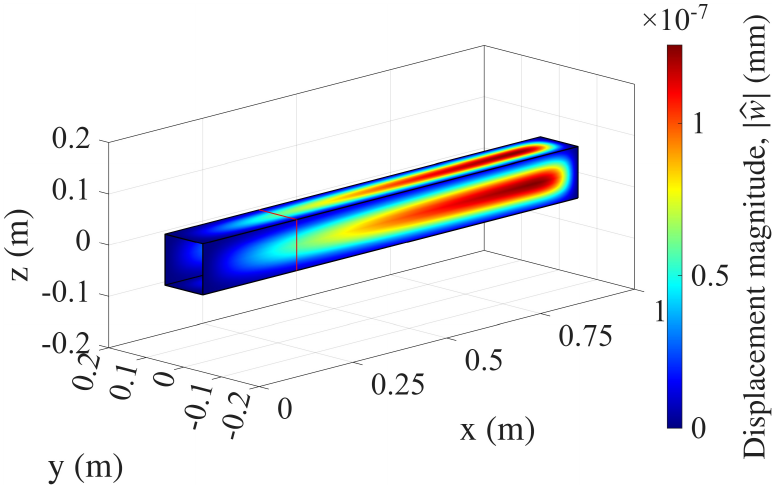}}
    \subfigure{\includegraphics[width=0.32\textwidth]{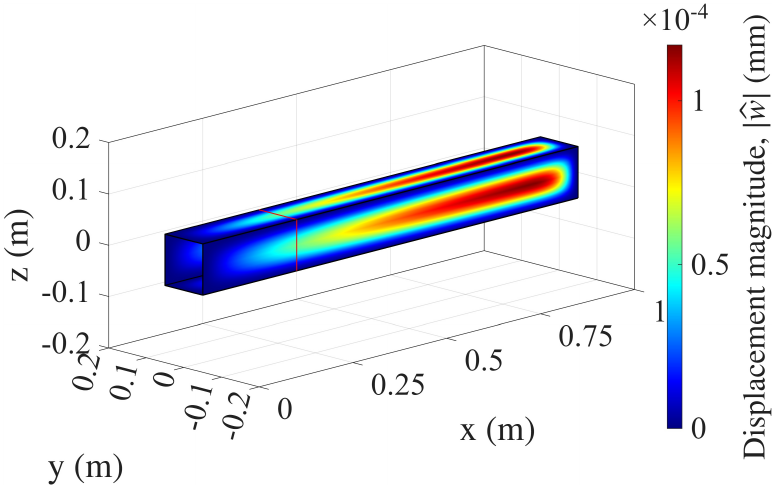}}
    \subfigure{\includegraphics[width=0.32\textwidth]{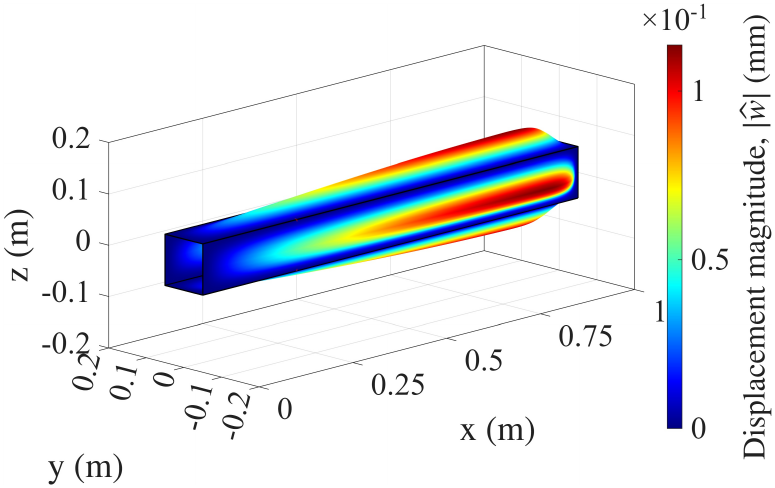}}
 \caption{Pressure mode, phase and structural deformation of the square elastic combustor with open--closed boundaries at $h_w=10$ (left), $1$ (centre) and $10^{-1}\,\mathrm{mm}$ (right). Red lines indicate the flame position.}
\label{fig:structure_mode_r_open_close}
\end{figure}

\begin{figure}[htbp!]
\centering 
    \subfigure{\includegraphics[width=0.32\textwidth]{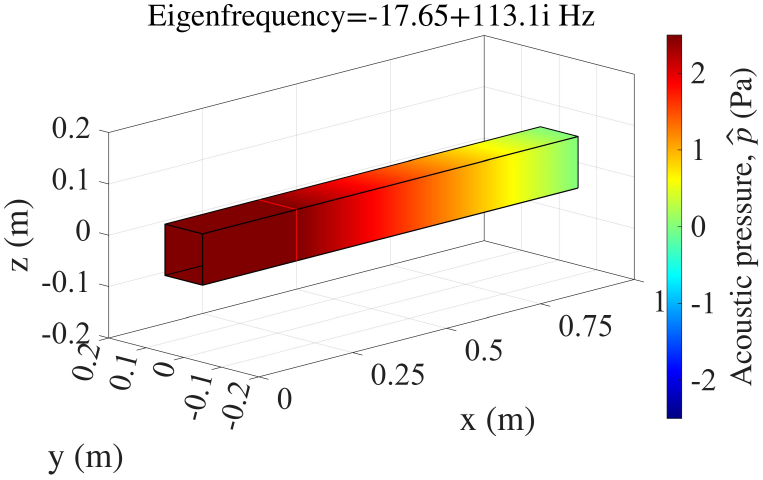}}
    \subfigure{\includegraphics[width=0.32\textwidth]{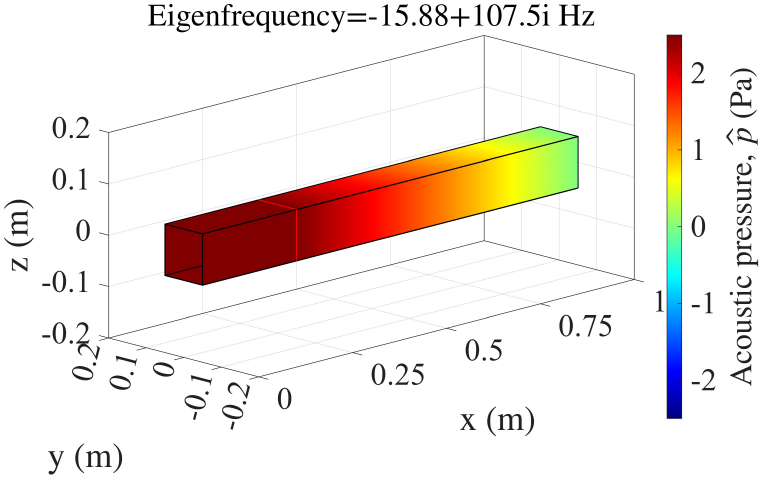}}
    \subfigure{\includegraphics[width=0.32\textwidth]{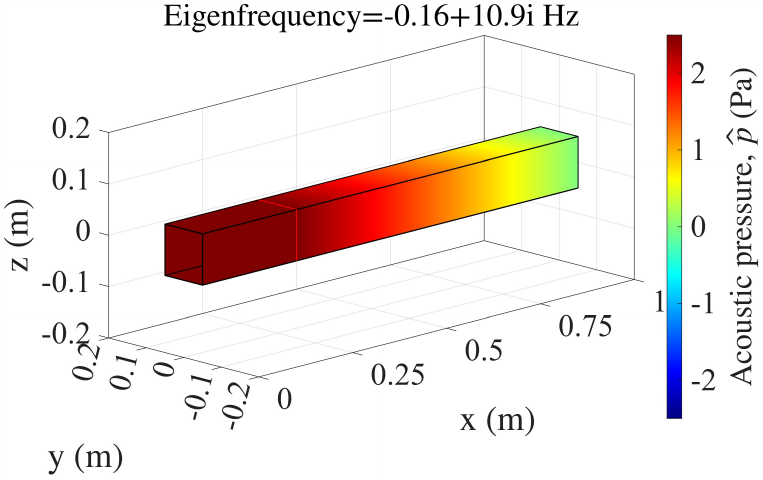}}\vspace{-10pt}
    \subfigure{\includegraphics[width=0.32\textwidth]{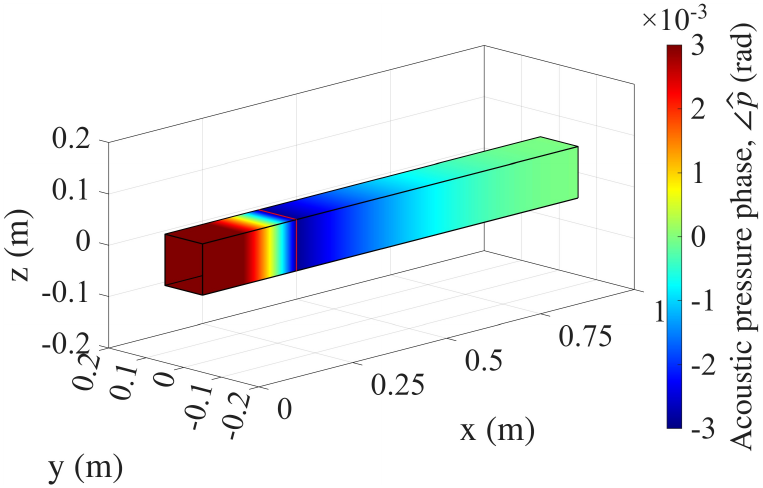}}
    \subfigure{\includegraphics[width=0.32\textwidth]{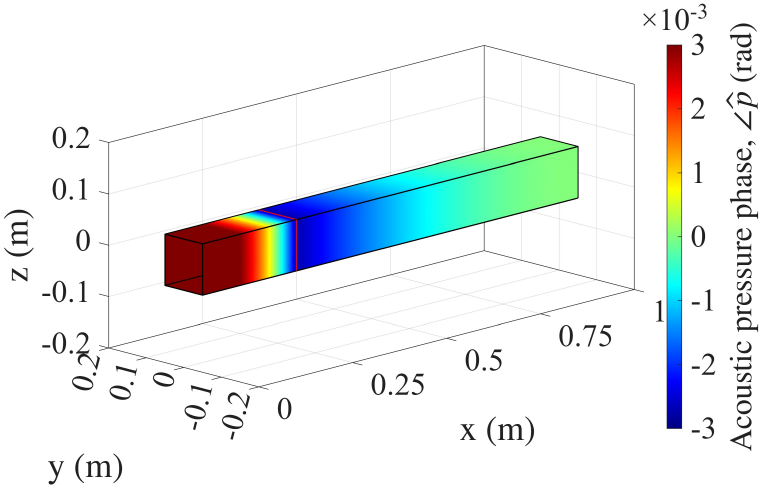}}
    \subfigure{\includegraphics[width=0.32\textwidth]{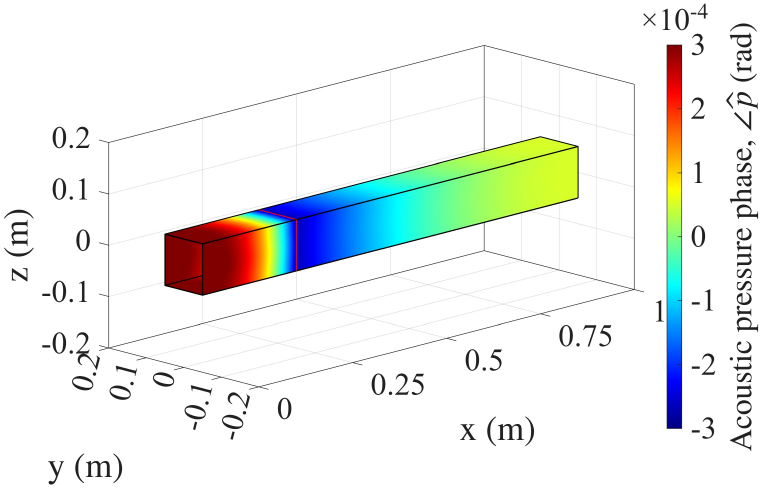}}\vspace{-10pt}
    \subfigure{\includegraphics[width=0.32\textwidth]{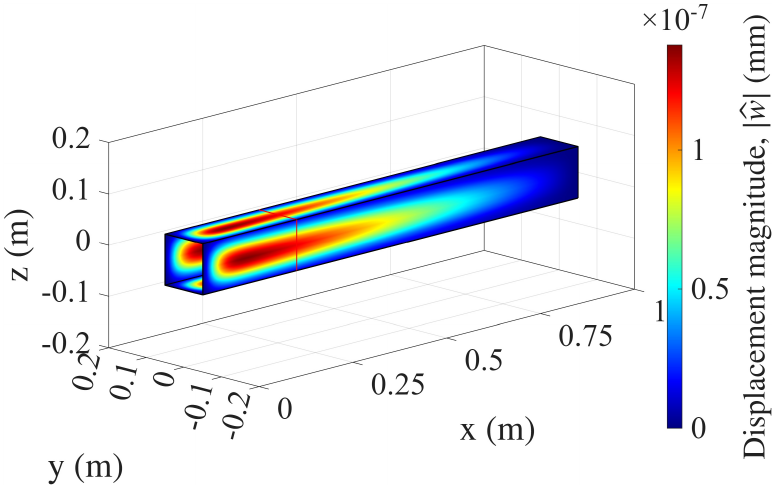}}
    \subfigure{\includegraphics[width=0.32\textwidth]{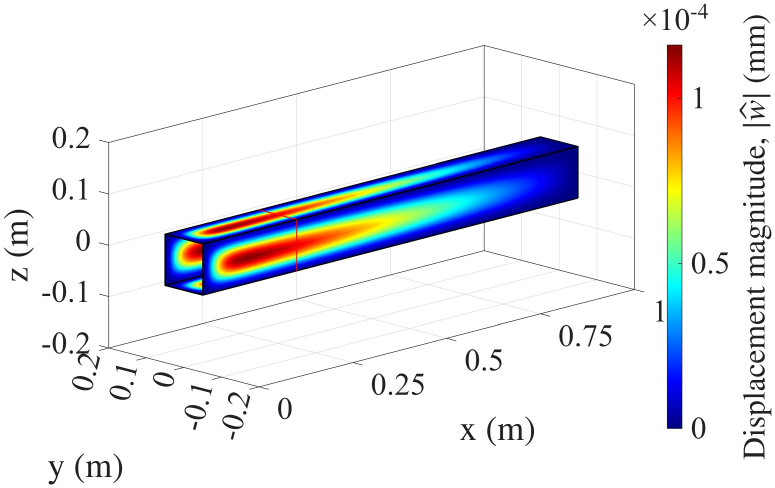}}
    \subfigure{\includegraphics[width=0.32\textwidth]{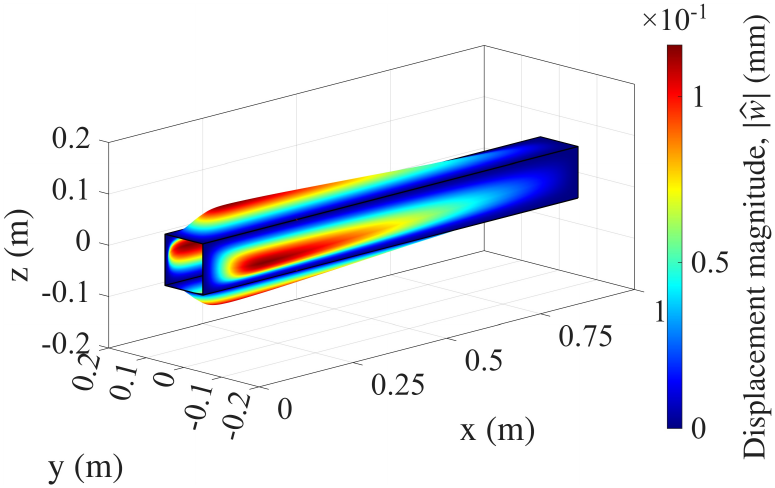}}
 \caption{Pressure mode, phase and structural deformation of the square elastic combustor with closed--open boundaries at $h_w=10$ (left), $1$ (centre) and $10^{-1}\,\mathrm{mm}$ (right). Red lines indicate the flame position.}
\label{fig:structure_mode_r_close_open}
\end{figure}

\begin{figure}[htbp!]
\centering 
    \subfigure{\includegraphics[width=0.32\textwidth]{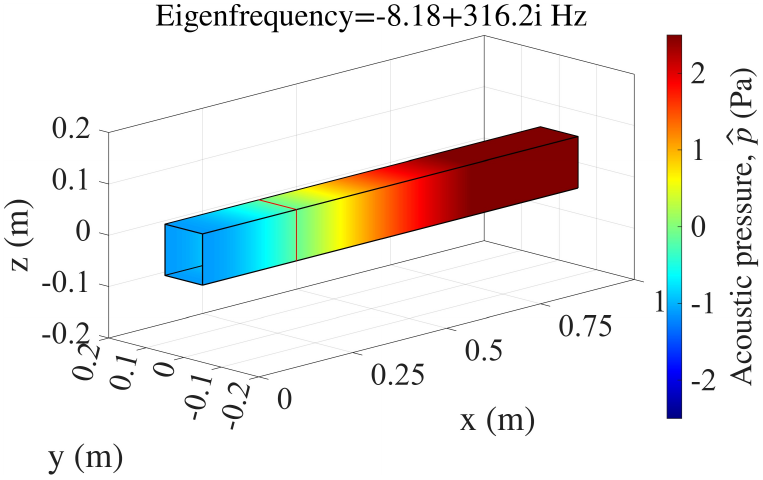}}
    \subfigure{\includegraphics[width=0.32\textwidth]{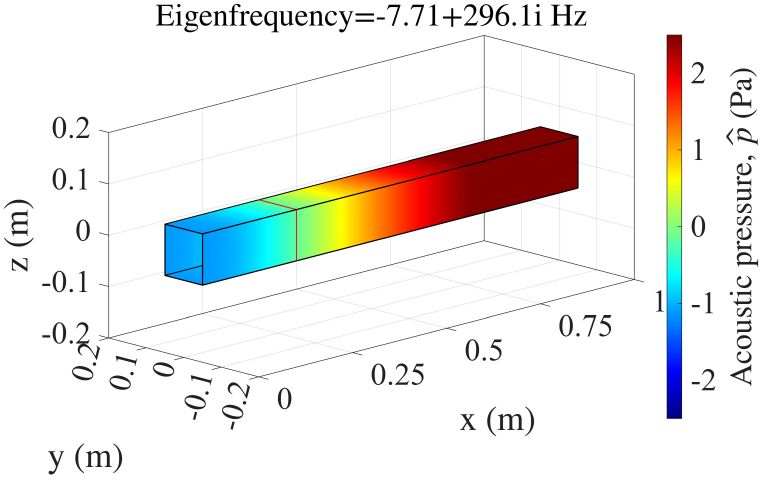}}
    \subfigure{\includegraphics[width=0.32\textwidth]{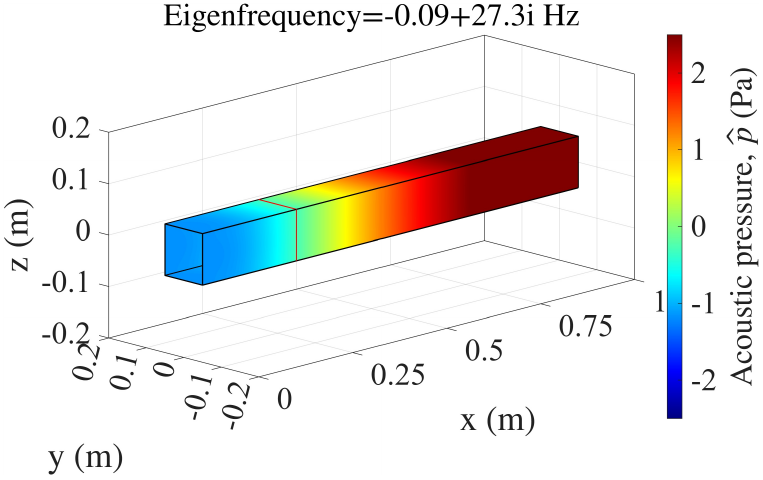}}\vspace{-10pt}
    \subfigure{\includegraphics[width=0.32\textwidth]{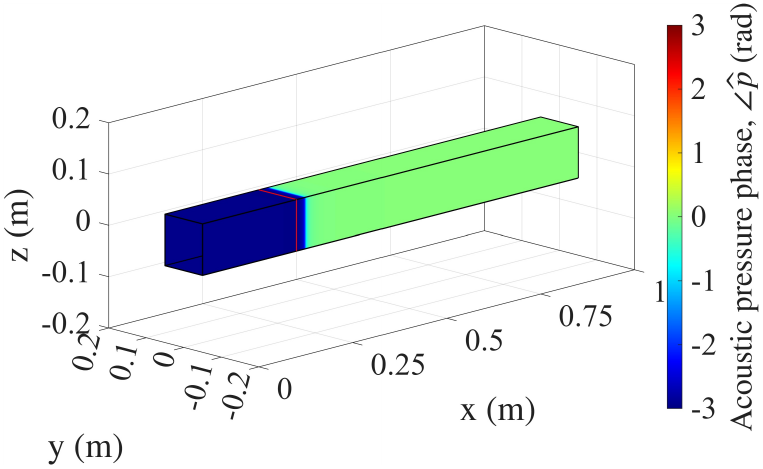}}
    \subfigure{\includegraphics[width=0.32\textwidth]{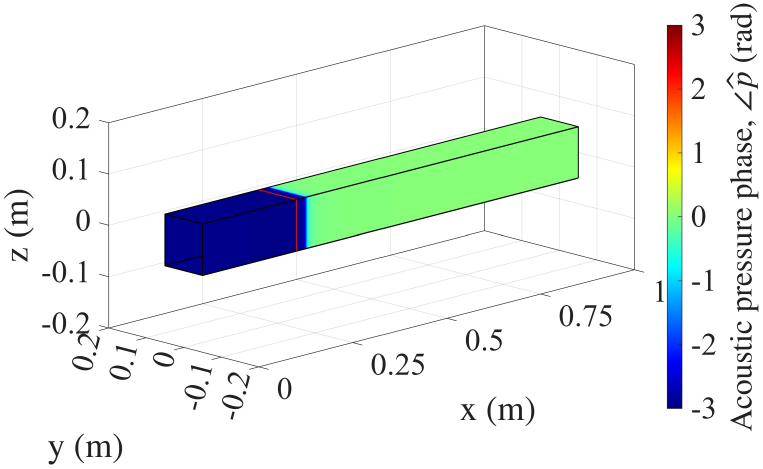}}
    \subfigure{\includegraphics[width=0.32\textwidth]{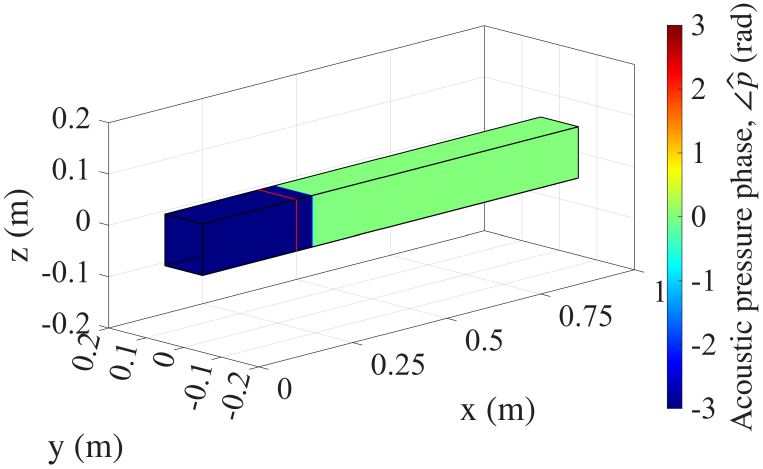}}\vspace{-10pt}
    \subfigure{\includegraphics[width=0.32\textwidth]{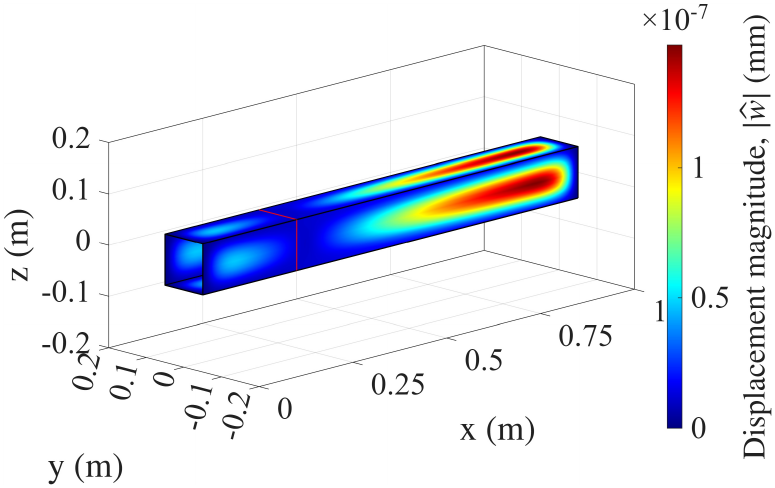}}
    \subfigure{\includegraphics[width=0.32\textwidth]{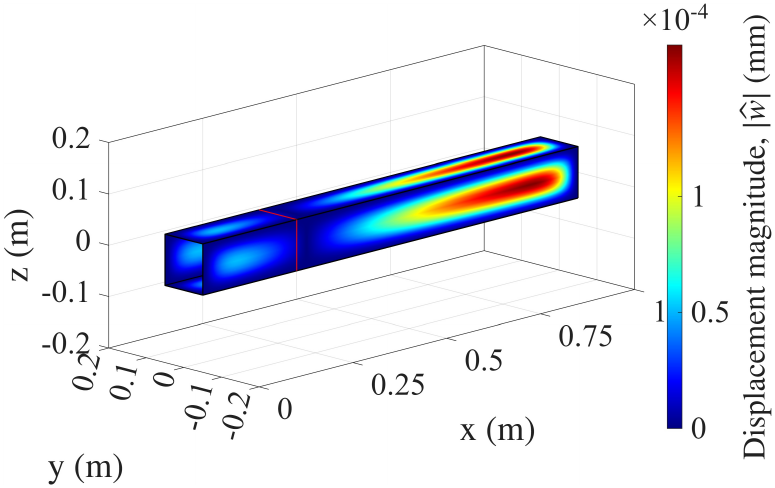}}
    \subfigure{\includegraphics[width=0.32\textwidth]{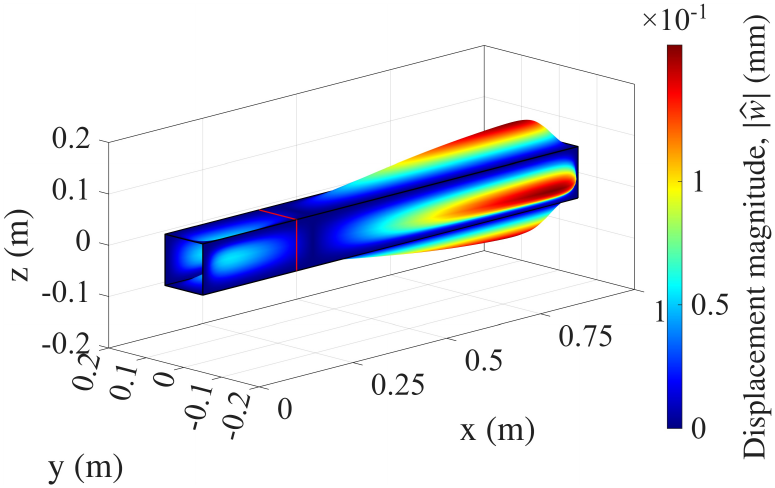}}
 \caption{Pressure mode, phase and structural deformation of the square elastic combustor with closed--closed boundaries at $h_w=10$ (left), $1$ (centre) and $10^{-1}\,\mathrm{mm}$ (right). Red lines indicate the flame position.}
\label{fig:structure_mode_r_close_close}
\end{figure}

The pressure modes, phase distributions and structural responses of the square combustor are shown in figures~\ref{fig:structure_mode_r_open_open}--\ref{fig:structure_mode_r_close_close}. Owing to the lower bending stiffness of the flat plate walls, the structural displacements are magnified by a factor of $400$, with black lines indicating the undeformed structure.

For the open--open boundary, figure~\ref{fig:structure_mode_r_open_open} shows that, at $h_w=10\;\mathrm{mm}$, the acoustic pressure is low near both open ends and forms a pronounced pressure antinode within the combustor. The phase varies continuously along the axis, consistent with the circular-combustor mode. The deformation of the flat plate walls is small, with a maximum displacement of only order $10^{-7}\;\mathrm{mm}$. As the flat plate walls become thinner, the basic spatial structure of the acoustic-pressure mode is retained, but the structural response increases rapidly. Reducing their thickness from $10$ to $1$ and $10^{-1}\;\mathrm{mm}$ increases the maximum displacement to values of order $10^{-4}$ and $10^{-1}\;\mathrm{mm}$, respectively, consistent with the theoretical prediction that the deformation response increases as $h_w^{-3}$.

The open--closed results are shown in figure~\ref{fig:structure_mode_r_open_close}. At $h_w=10\;\mathrm{mm}$, the acoustic pressure increases progressively from the open to the closed end and forms a pressure antinode near the closed end, while the phase varies continuously along the axis. The corresponding deformation of the flat plate walls is concentrated mainly in the downstream high-pressure region, but its overall amplitude remains small. As the walls become thinner, bending deformation increases rapidly and becomes increasingly concentrated in the high-pressure region near the closed end. At $h_w=10^{-1}\;\mathrm{mm}$, the downstream flat plate walls bulge appreciably and the change in cross-section is no longer negligible; the acoustic-pressure phase also differs markedly from that in the thicker-wall cases. Under strong structural deformation, the structure therefore not only responds to the acoustic-pressure load but also feeds back into the acoustic field by changing the local cross-sectional area.

For the closed--open boundary, figure~\ref{fig:structure_mode_r_close_open} shows that the acoustic-pressure mode at $h_w=10\;\mathrm{mm}$ is approximately the mirror image of that for the open--closed boundary: acoustic pressure is high near the closed end and decreases progressively towards the open end. Deformation of the flat plate walls is likewise concentrated mainly in the high-pressure region. As the flat plate walls become thinner, plate bending increases substantially and the maximum deformation becomes concentrated upstream. At $h_w=10^{-1}\;\mathrm{mm}$, the upstream cross-section expands appreciably, while the magnitude of the phase distribution is lower than in the $10\;\mathrm{mm}$ case, indicating that strong structural deformation affects the acoustic mode.

The closed--closed results are shown in figure~\ref{fig:structure_mode_r_close_close}. At $h_w=10\;\mathrm{mm}$, both ends are pressure antinodes, and the combustor contains the pressure node associated with the first longitudinal mode, accompanied by a pronounced phase jump; deformation of the flat plate walls remains small. As the walls become thinner, the overall form of the acoustic-pressure mode is retained, while the wall-bending amplitude increases rapidly. At $h_w=10^{-1}\;\mathrm{mm}$, the downstream flat plate walls bulge substantially and the cross-sectional area increases appreciably, but the phase distribution does not change markedly.

Taken together, the three-dimensional calculations for the circular and square combustors show that the influence of wall deformation on the thermoacoustic modes is broadly consistent with the theoretical predictions. As the wall thickness decreases, the first-order mode frequency decreases under all four boundary conditions. The positive real parts of unstable roots decrease, whereas the negative real parts of stable roots increase, with both approaching the zero-growth-rate line. For the open--open and open--closed boundaries, pressure-induced wall deformation substantially reduces the modal growth rate, further confirming its suppression of thermoacoustic instability.

The structural responses differ substantially between the two cross-sectional geometries. The cylindrical shell has high bending stiffness and undergoes only weak deformation, so the acoustic-pressure mode and phase distribution of the circular combustor remain essentially unchanged; the theoretical model consequently agrees well with the three-dimensional simulation results. By contrast, the flat plate walls of the square combustor have lower bending stiffness, and their deformation response increases rapidly as $h_w^{-3}$. Reducing the thickness of the flat plate walls therefore produces more pronounced cross-sectional deformation and phase changes. At $h_w=10^{-1}\;\mathrm{mm}$, the two methods begin to differ appreciably near the stability boundary: the theoretical model predicts a change in growth rate from positive to negative, whereas the finite-element result shows only that the growth rate approaches zero.

\section{Experimental study}
\label{sec:experimental-study}
\begin{figure}[htbp!]
\centering

\begin{minipage}[c]{0.45\textwidth}
    \centering
    \includegraphics[width=\linewidth]{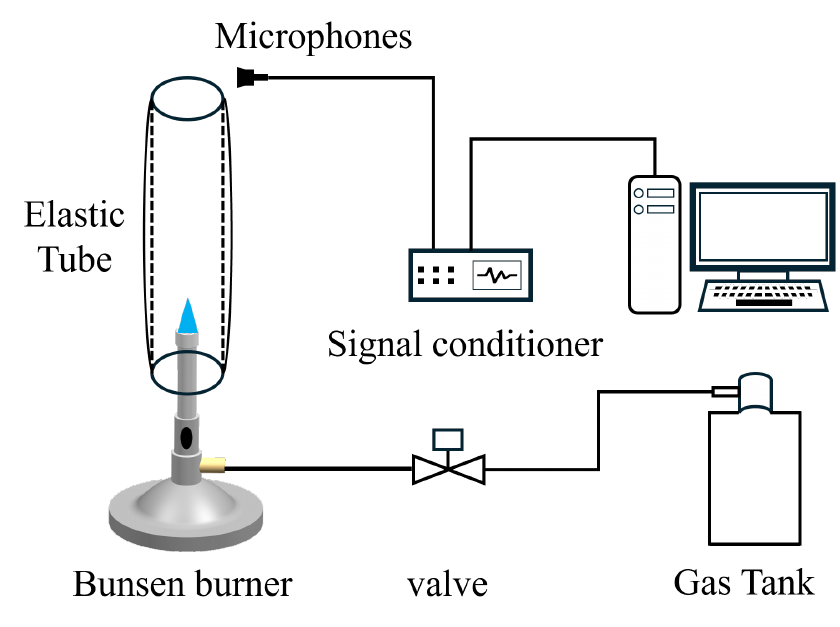}
     \caption*{Schematic of the experimental setup}
\end{minipage}
\hfill
\begin{minipage}[c]{0.52\textwidth}
    \centering

    \begin{minipage}[c]{0.48\linewidth}
        \centering
        \includegraphics[width=\linewidth]{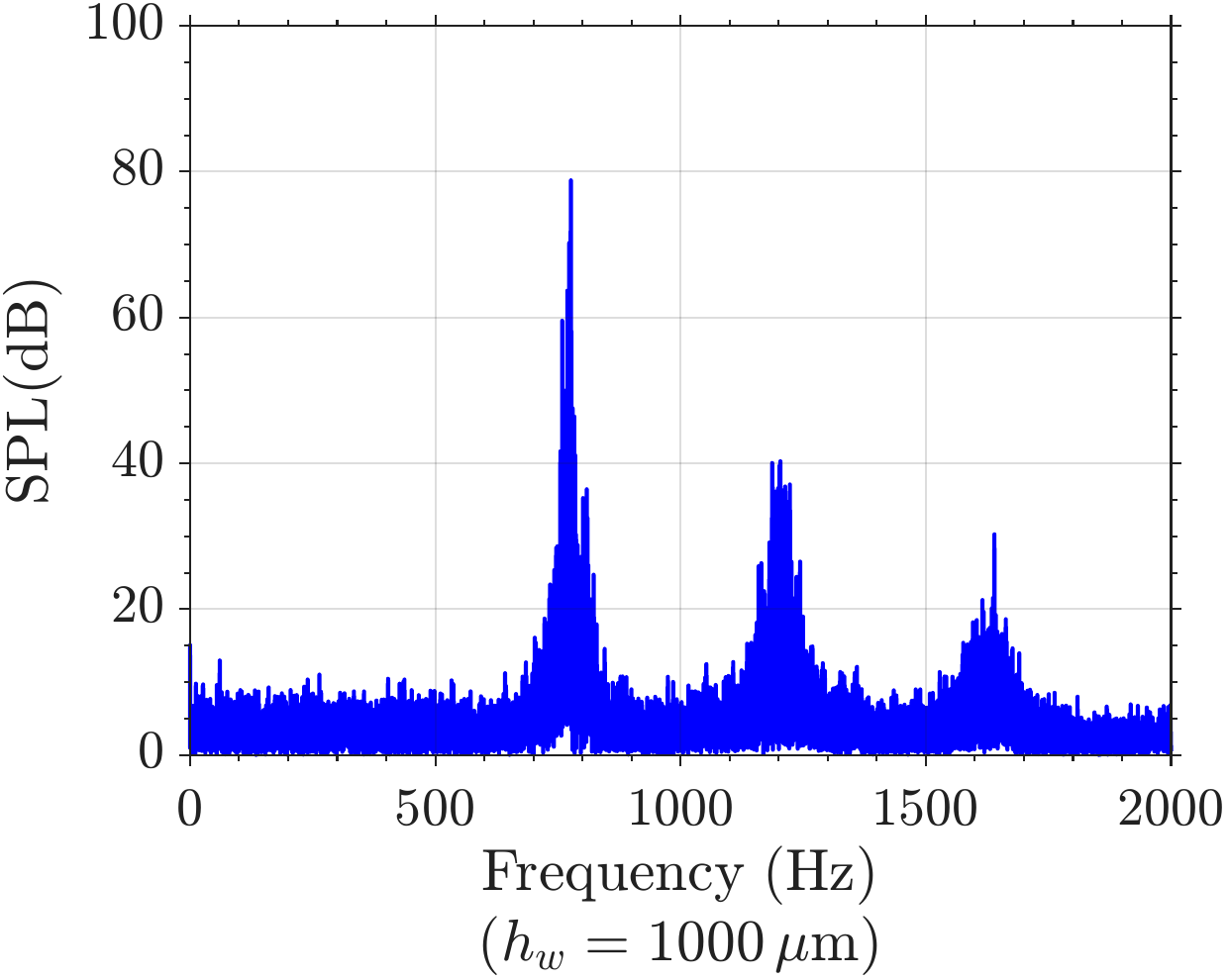}
    \end{minipage}
    \hfill
    \begin{minipage}[c]{0.48\linewidth}
        \centering
        \includegraphics[width=\linewidth]{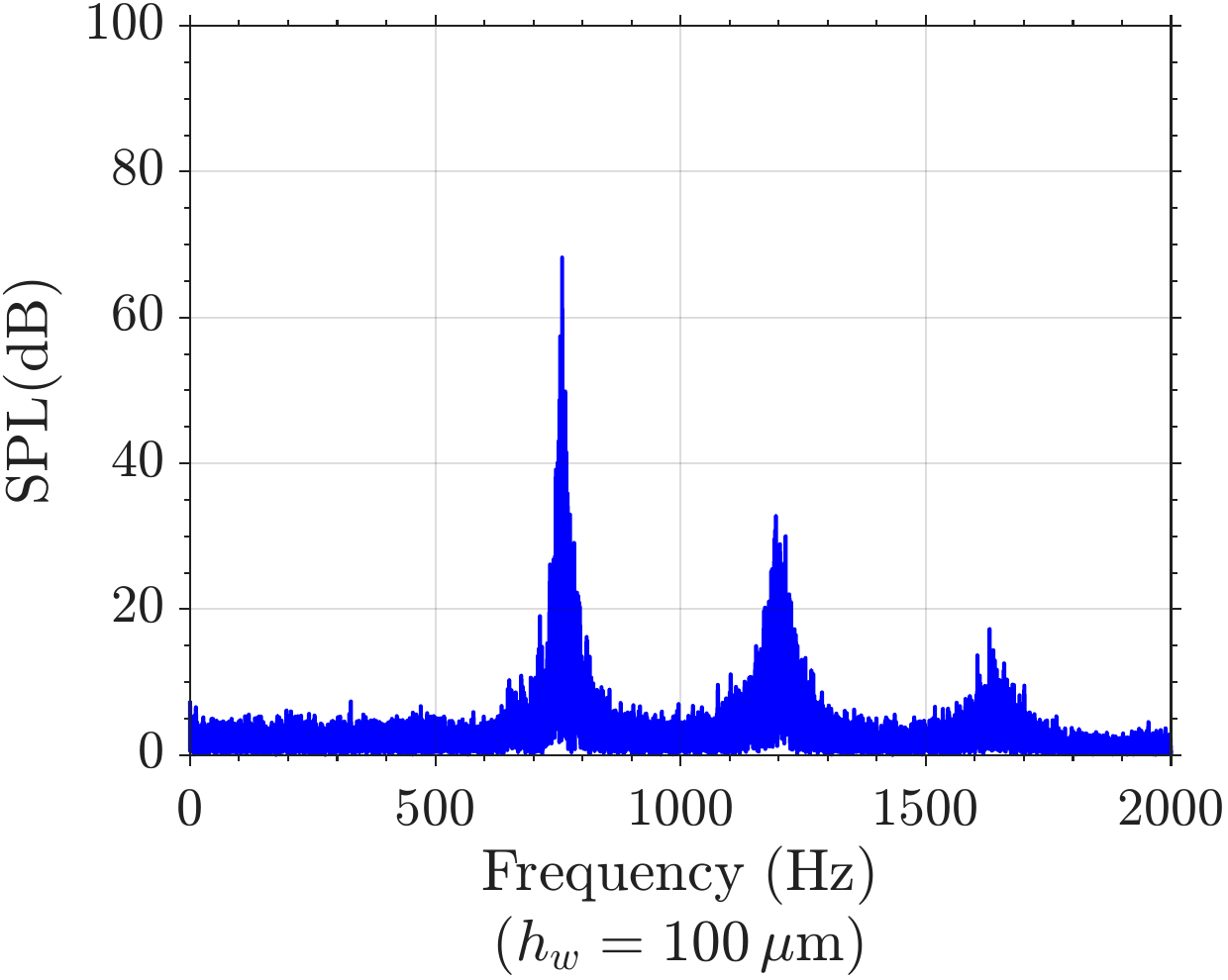}
    \end{minipage}

    \begin{minipage}[c]{0.48\linewidth}
        \centering
        \includegraphics[width=\linewidth]{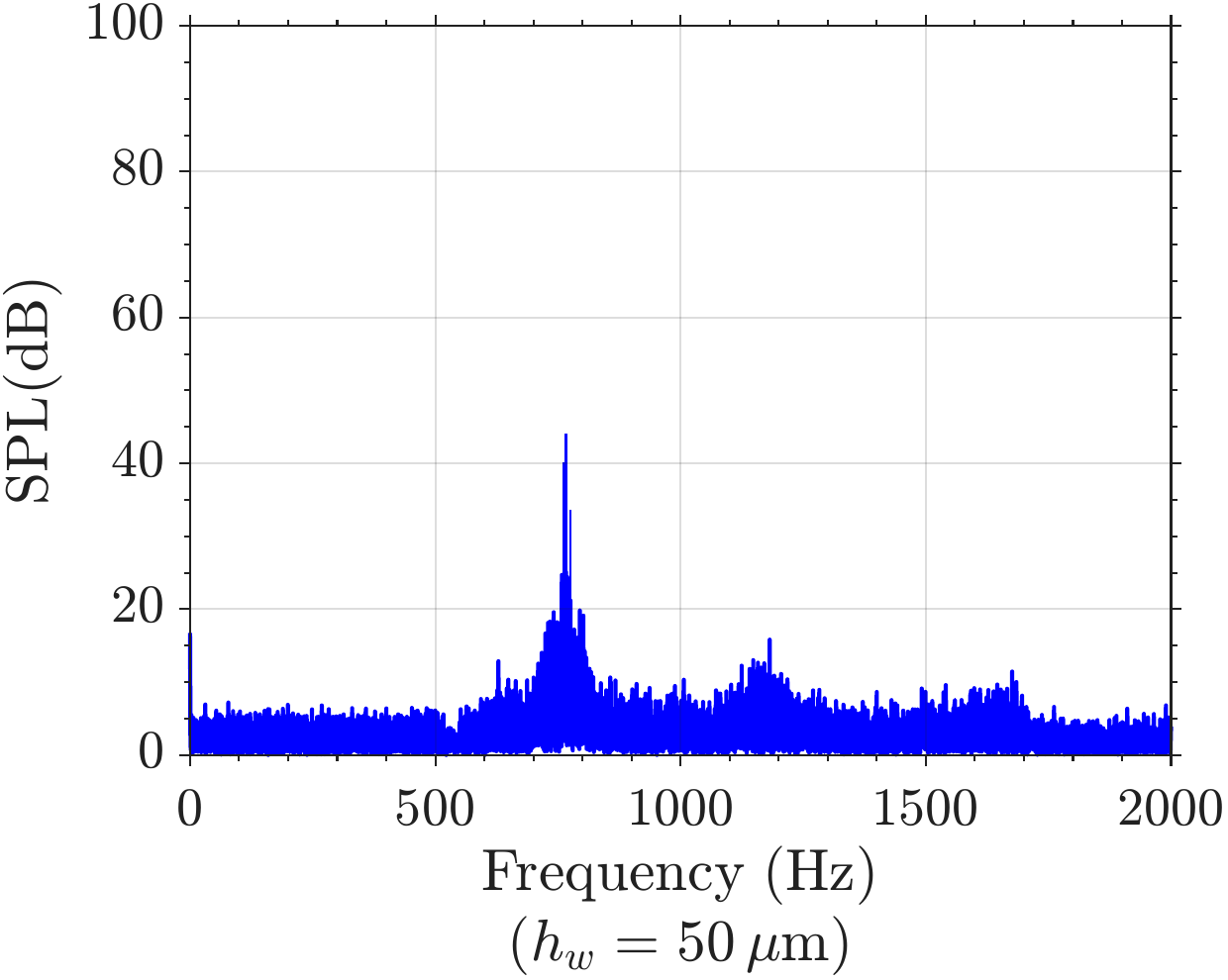}
    \end{minipage}
    \hfill
    \begin{minipage}[c]{0.48\linewidth}
        \centering
        \includegraphics[width=\linewidth]{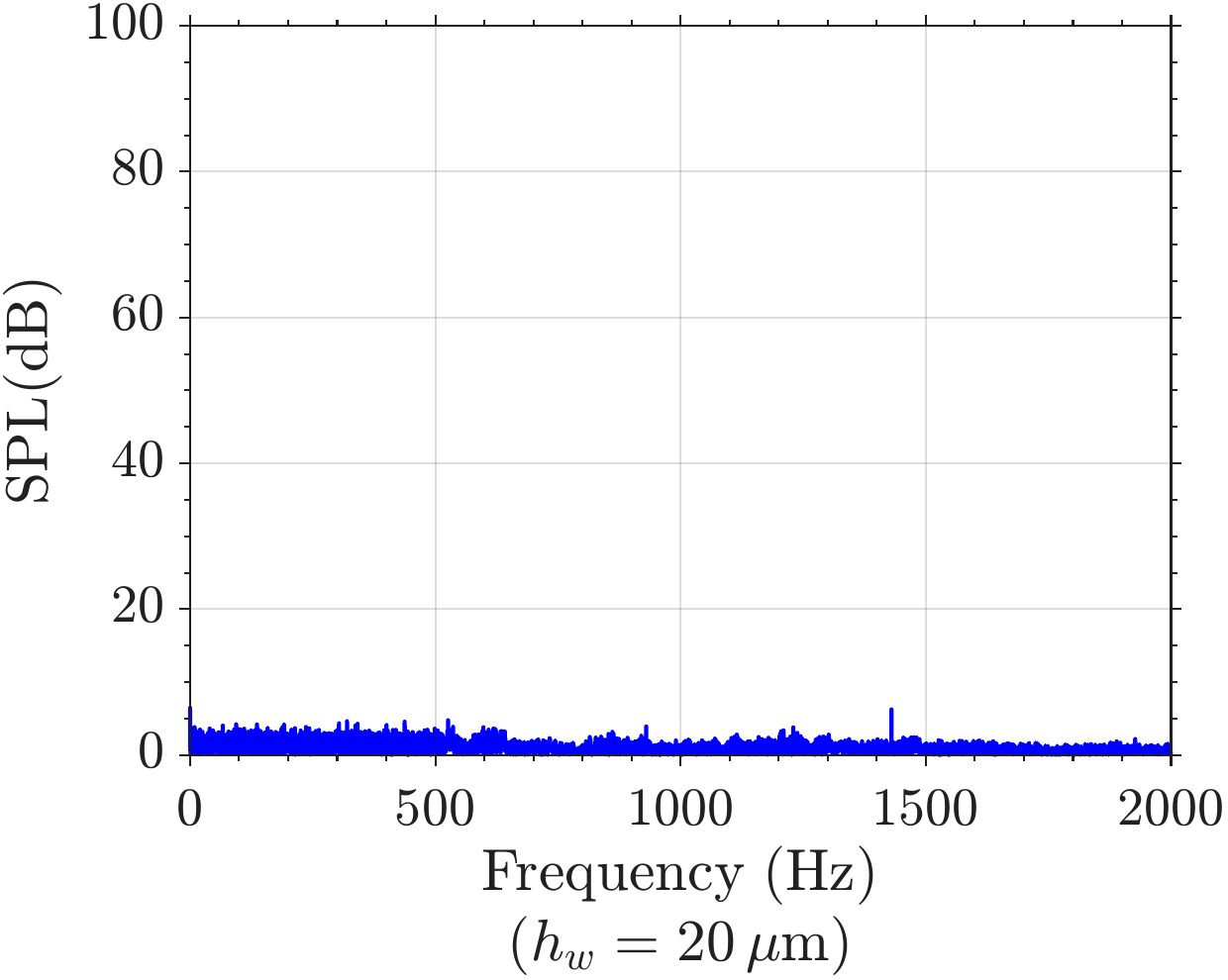}
    \end{minipage}

\end{minipage}

\caption{Experimental setup (left) and sound pressure level at different shell thicknesses (right).}
\label{fig:exp}
\end{figure}

To validate the theoretical model further, a proof-of-concept experiment was designed to examine the suppression of thermoacoustic instability by wall deformation. The apparatus is simple, the behaviour is readily observable, and the experiment can also be conducted in a domestic setting. Aluminium foil of width $450\;\mathrm{mm}$ and thickness $20,50,100$ and $1000\;\mu\mathrm{m}$ was rolled to form the cylindrical shells of elastic combustors with a diameter of $40\;\mathrm{mm}$. The flame was located $112.5\;\mathrm{mm}$ from the combustor inlet, at $1/4$ of the combustor length, and a dynamic pressure sensor at the outlet recorded the pressure fluctuations. The sound emitted by the combustor provided a direct indication of thermoacoustic-oscillation strength, while the outlet-pressure signal and its fast Fourier transform (FFT) quantified the changes in oscillation frequency and amplitude with shell thickness. The experimental setup and the sound pressure level (SPL) measurements at different shell thicknesses are shown in figure~\ref{fig:exp}.

At a shell thickness of $1000\;\mu\mathrm{m}$, the cylindrical shell has high structural stiffness and the combustor can be approximated as rigid-walled. A pronounced and sustained self-excited oscillation is then audible, and the corresponding SPL has a prominent primary peak near $776.5\;\mathrm{Hz}$, consistent with the first-order mode frequency of the circular combustor, $744.7\;\mathrm{Hz}$. Both observations indicate a pronounced thermoacoustic instability. 
When the shell thickness is reduced to $100\;\mu\mathrm{m}$, the audible oscillation weakens slightly, while the original $776.5\;\mathrm{Hz}$ peak remains but with a markedly reduced amplitude, indicating that the enhanced wall-deformation response significantly suppresses the unstable thermoacoustic mode. As the shell thickness is reduced to $50\;\mu\mathrm{m}$, the audible oscillation continues to weaken, accompanied by a decrease in the SPL amplitude in the high-frequency range, indicating a progressive attenuation of thermoacoustic oscillations as the deformation response increases.

When the shell thickness is further reduced to $20\,\mu\mathrm{m}$, almost no pronounced oscillation can be heard in the experiment, and the SPL plot shows almost no distinct oscillation peak, indicating that the original thermoacoustic instability is nearly completely suppressed. As the shell thickness decreases, the subjective acoustic observation and the objective pressure measurement therefore exhibit the same trend, with pronounced self-excited oscillations gradually diminishing to near disappearance. This result agrees closely with the theoretical analysis and three-dimensional calculations, providing further experimental evidence that an enhanced shell-deformation response suppresses thermoacoustic instability.

\section{Conclusions}
\label{sec:conclusions}
This work investigates how pressure-induced wall deformation modifies thermoacoustic stability in elastic combustors through theoretical analysis, one-dimensional eigenvalue calculations, three-dimensional simulations and experiments. The main conclusions are summarised as follows:

\begin{itemize}

\item A low-order flame--acoustic--structure model was developed to describe the coupled interactions among the acoustic field, flame and elastic structure. Wall deformation affects the thermoacoustic system through two coupled mechanisms: it modifies acoustic-wave propagation by changing the effective speed of sound, and introduces a pressure-induced area perturbation at the flame that feeds back into the flame--acoustic interaction.

\item The structural analysis reveals a strong dependence of the deformation response on combustor geometry. In the quasi-static limit, the pressure-induced area-deformation response scales as $h_w^{-1}$ for a circular shell and as $h_w^{-3}$ for rectangular and square walls. In the absence of end reflections, an explicit stability condition is obtained for intrinsic flame modes, together with a critical wall thickness below which these modes become stable. When end reflections are included, wall deformation reduces the growth rate of thermoacoustic modes that are unstable in the rigid-wall limit for all four combinations of open and closed boundaries. For an initially stable mode, however, weak wall deformation can shift the growth rate towards neutral stability, while sufficiently strong deformation can reduce it again.

\item One-dimensional eigenvalue calculations confirm the theoretical predictions over different flame positions, flame time delays and inlet/outlet boundary conditions. Increasing the wall-deformation response consistently reduces the positive growth rates of unstable first-order modes. The stabilising effect is strongest at relatively short flame time delays, and sufficiently strong deformation can render the first-order mode stable over the entire range of flame positions considered.

\item Three-dimensional flame--acoustic--structure eigenvalue calculations for circular and square combustors further reproduce the principal trends predicted by the low-order model without invoking the quasi-static approximation. Decreasing wall thickness generally lowers the first-order oscillation frequency and modifies its growth rate. The circular combustor remains well described by the quasi-static model over the range examined, whereas the stronger $h_w^{-3}$ deformation response of the flat walls in the square combustor leads to increasing departures from the quasi-static prediction at small wall thicknesses. Nevertheless, the three-dimensional calculations consistently show that wall deformation suppresses initially unstable thermoacoustic modes.

\item Proof-of-concept experiments with thin-walled aluminium combustors provide independent evidence for this stabilising mechanism. As the wall thickness is reduced from $1000$ to $100$, $50$ and $20\,\mu\mathrm{m}$, the dominant pressure oscillation progressively weakens. At $20\,\mu\mathrm{m}$, no distinct spectral peak remains, showing that sufficiently strong wall deformation can nearly suppress the original self-excited thermoacoustic oscillation.

\end{itemize}

Taken together, these results establish pressure-induced wall deformation as a geometry-dependent mechanism for modifying flame--acoustic coupling and demonstrate the potential of wall elasticity as a passive means of suppressing thermoacoustic instability.

\appendix

\section{Matrix coefficients}
\label{app:matrix-coefficients}
\begin{align}
\mathcal M_1
&=
1+2\chi_1\bar M_1+\bar M_1^2
-
\sqrt{\theta+1}\bar M_2(\chi_1+\bar M_1),
\\
\mathcal M_2
&=
1-2\chi_1\bar M_1+\bar M_1^2
+
\sqrt{\theta+1}\bar M_2(\chi_1-\bar M_1),
\\
\mathcal M_3
&=
1+\chi_2\bar M_2,
\qquad
\mathcal M_4
=
1-\chi_2\bar M_2 .
\\
\mathcal M_5
&=
\chi_1+\gamma\bar M_1
+
(\gamma-1)\chi_1\bar M_1^2,
\\
\mathcal M_6
&=
\chi_1-\gamma\bar M_1
+
(\gamma-1)\chi_1\bar M_1^2 .
\\
\mathcal M_7
&=
\chi_2+\gamma\bar M_2
+
(\gamma-1)\chi_2\bar M_2^2,
\\
\mathcal M_8
&=
\chi_2-\gamma\bar M_2
+
(\gamma-1)\chi_2\bar M_2^2 .
\label{eq:appendix-downstream-energy-coefficients}
\end{align}
where
\[
\bar M_j=\frac{\bar u_j}{\bar c_j}
\]

\section{Solver validation}
\label{sec:validation}
The numerical method is validated by computing eigenvalues for rigid-wall conditions. The resulting first-order mode eigenfrequency and growth rate are compared with predictions from the open-source thermoacoustic-stability code \texttt{taX}~\citep{EmmertEtAl2014taX} to assess the accuracy of the present eigenvalue solver.

The thermoacoustic characteristic equation is solved in MATLAB. A nonlinear characteristic equation with time delays is first constructed from equation~\eqref{eq:low-mach-explicit-characteristic}; for the present validation case, $\mathcal G_e=0$ and $\bar c_{e,j}=\bar c_j$ are imposed to represent rigid-wall conditions. The exponential terms associated with the flame time delay and the upstream and downstream acoustic propagation phases make direct root finding a transcendental eigenvalue problem. The numerical solver therefore approximates each exponential by a rational function using an $[N/N]$ $\mathrm{Pad\acute{e}}$ expansion~\citep{BakerGravesMorris1996},
\begin{equation}
\exp(z)\simeq\frac{P_N(z)}{P_N(-z)},
\qquad
P_N(z)=\sum_{k=0}^{N}c_k z^k,
\qquad
c_k=\frac{(2N-k)!N!}{(2N)!k!(N-k)!}.
\label{eq:pade-approximation-validation}
\end{equation}
This approximation converts the time-delay characteristic equation into a rational characteristic equation. A $\mathrm{Pad\acute{e}}$ expansion of order $N=40$ is used, and the complex eigenvalues $s=\sigma+\mathrm{i}\omega$ are obtained with the MATLAB symbolic-numerical root solver.

The validation case is a one-dimensional rigid-walled combustor. The flame position is varied in uniform increments over $0.15\leq x_f/L\leq0.85$. Table~\ref{tab:validation-parameters} lists the key parameters, and the open--open, open--closed, closed--open and closed--closed acoustic boundary conditions are considered.

\begin{figure}[htbp!]
\centering
\includegraphics[width=0.78\textwidth]{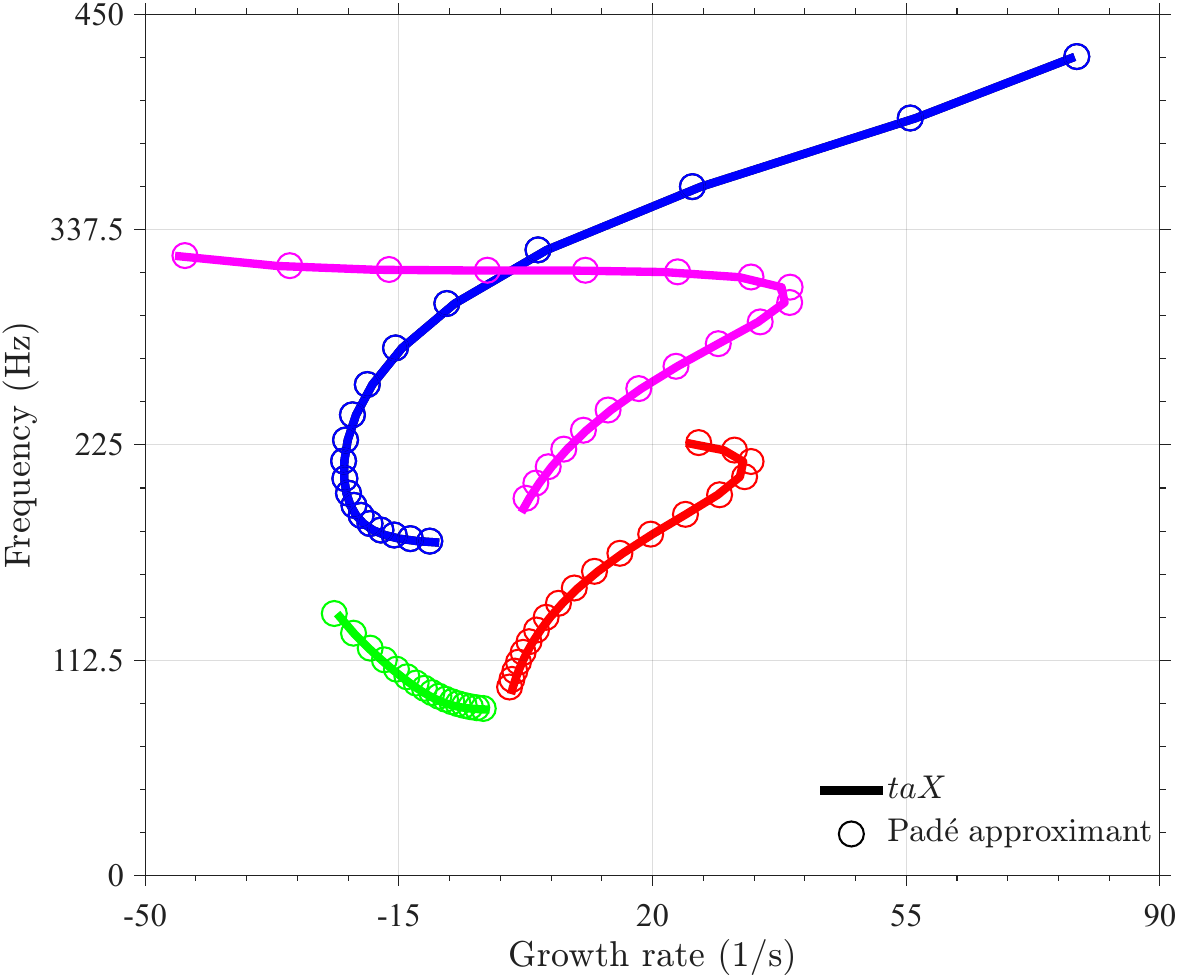}
\caption{Validation of the eigenvalue solver for a rigid-walled combustor. $\circ$ and \rule[0.5ex]{1.2em}{0.4pt} denote the first-order mode obtained from $\mathrm{Pad\acute{e}}$ expansion and \texttt{taX}, respectively. 
The acoustic boundary conditions are 
\textcolor{blue}{$\blacksquare$} open--open, 
\textcolor{red}{$\blacksquare$} open--closed, 
\textcolor{green}{$\blacksquare$} closed--open, and 
\textcolor{magenta}{$\blacksquare$} closed--closed.}
\label{fig:model-validation}
\end{figure}

\begin{table}
\centering
\renewcommand{\arraystretch}{1.6}
\scalebox{0.95}{
\begin{tabular}{c c c c c c c c c c}
\hline
\hline
$L$ [m] & $x_f/L$ & $\gamma$ & $\bar T_2/\bar T_1$ & $\bar\rho_1$ [kg m$^{-3}$] &  $\bar c_1$ [m s$^{-1}$] &  $\bar u_1$ [m s$^{-1}$] & $n$ & $\tau_f$ [s] & $\mathcal G_{g,0}$\\
\hline
1.0 & $[0.15,0.85]$ & 1.4 & 7.0 & 1.2 &  347.0  & 3.47 & 1.0 & $10^{-4}$ & 0\\
\hline
\hline
\end{tabular}
}
\caption{Key parameters used in the validation calculations.}
\label{tab:validation-parameters}
\end{table}

Figure~\ref{fig:model-validation} compares the first-order mode eigenfrequencies and growth rates at different flame positions for all four boundary conditions. The eigenvalues from the present solver agree closely with the \texttt{taX} predictions throughout the parameter range, capturing both the frequency branches and the variations in growth rate. The eigenvalue solver based on the $\mathrm{Pad\acute{e}}$ expansion and symbolic-numerical root finding therefore provides a reliable solution of the low-order thermoacoustic stability problem and a numerical basis for the eigenvalue analysis with elastic structures presented in section~\ref{sec:numerics}.

\bibliographystyle{jfm}
\bibliography{jfm}

@article{Rayleigh1878,
  author  = {Rayleigh, J. W. S.},
  title   = {The explanation of certain acoustical phenomena},
  journal = {Nature},
  year    = {1878},
  volume  = {18},
  pages   = {319--321},
  doi     = {10.1038/018319a0}
}

@article{Candel2002,
  author  = {Candel, S{\'e}bastien},
  title   = {Combustion dynamics and control: progress and challenges},
  journal = {Proc. Combust. Inst.},
  year    = {2002},
  volume  = {29},
  number  = {1},
  pages   = {1--28},
  doi     = {10.1016/S1540-7489(02)80007-4}
}

@article{Lieuwen2003,
  author  = {Lieuwen, Tim},
  title   = {Modeling premixed combustion--acoustic wave interactions: a review},
  journal = {J. Propul. Power},
  year    = {2003},
  volume  = {19},
  number  = {5},
  pages   = {765--781},
  doi     = {10.2514/2.6193}
}

@article{MorgansYang2025,
  author  = {Morgans, Aimee S. and Yang, Dong},
  title   = {Thermoacoustic instability in combustors},
  journal = {Annu. Rev. Fluid Mech.},
  year    = {2025},
  volume  = {57},
  number  = {1},
  pages   = {9--33},
  doi     = {10.1146/annurev-fluid-121021-032828}
}

@article{DowlingStow2003,
  author  = {Dowling, Ann P. and Stow, Simon R.},
  title   = {Acoustic analysis of gas turbine combustors},
  journal = {J. Propul. Power},
  year    = {2003},
  volume  = {19},
  number  = {5},
  pages   = {751--764},
  doi     = {10.2514/2.6192}
}

@article{SchullerPoinsotCandel2020,
  author  = {Schuller, Thierry and Poinsot, Thierry and Candel, S{\'e}bastien},
  title   = {Dynamics and control of premixed combustion systems based on flame transfer and describing functions},
  journal = {J. Fluid Mech.},
  year    = {2020},
  volume  = {894},
  pages   = {P1},
  doi     = {10.1017/jfm.2020.239}
}

@article{HoeijmakersEtAl2014,
  author  = {Hoeijmakers, Maarten and Kornilov, Viktor and Lopez Arteaga, Ines and de Goey, L. P. H. and Nijmeijer, Henk},
  title   = {Intrinsic instability of flame--acoustic coupling},
  journal = {Combust. Flame},
  year    = {2014},
  volume  = {161},
  number  = {11},
  pages   = {2860--2867},
  doi     = {10.1016/j.combustflame.2014.05.009}
}

@article{EmmertEtAl2017,
  author  = {Emmert, Thomas and Bomberg, Sebastian and Jaensch, Stefan and Polifke, Wolfgang},
  title   = {Acoustic and intrinsic thermoacoustic modes of a premixed combustor},
  journal = {Proc. Combust. Inst.},
  year    = {2017},
  volume  = {36},
  number  = {3},
  pages   = {3835--3842},
  doi     = {10.1016/j.proci.2016.08.002}
}

@article{Silva2023,
  author  = {Silva, Camilo F.},
  title   = {Intrinsic thermoacoustic instabilities},
  journal = {Prog. Energy Combust. Sci.},
  year    = {2023},
  volume  = {95},
  pages   = {101065},
  doi     = {10.1016/j.pecs.2022.101065}
}

@article{DupereDowling2005,
  author  = {Dup{\`e}re, Iain D. J. and Dowling, Ann P.},
  title   = {The use of {Helmholtz} resonators in a practical combustor},
  journal = {J. Eng. Gas Turbines Power},
  year    = {2005},
  volume  = {127},
  number  = {2},
  pages   = {268--275},
  doi     = {10.1115/1.1806838}
}

@article{GatonPerezEtAl2025,
  author  = {Gat{\'o}n-P{\'e}rez, Pedro and Braun, Mat{\'i}as and Choudhury, Siba Prasad and Muntean, Victor and Mart{\'i}nez-Ruiz, Daniel},
  title   = {Mitigation of thermoacoustic instabilities via porous plugs},
  journal = {J. Fluid Mech.},
  year    = {2025},
  volume  = {1013},
  pages   = {A25},
  doi     = {10.1017/jfm.2025.10257}
}

@article{PozarlikKok2014,
  author  = {Pozarlik, Artur K. and Kok, Jim B. W.},
  title   = {Fluid--structure interaction in combustion system of a gas turbine---effect of liner vibrations},
  journal = {J. Eng. Gas Turbines Power},
  year    = {2014},
  volume  = {136},
  number  = {9},
  pages   = {091502},
  doi     = {10.1115/1.4026904}
}

@article{ShahiEtAl2018,
  author  = {Shahi, Mina and Kok, Jim B. W. and Roman Casado, J. C. and Pozarlik, Artur K.},
  title   = {Strongly coupled fluid--structure interaction in a three-dimensional model combustor during limit cycle oscillations},
  journal = {J. Eng. Gas Turbines Power},
  year    = {2018},
  volume  = {140},
  number  = {6},
  pages   = {061505},
  doi     = {10.1115/1.4038234}
}

@article{XiaEtAl2022,
  author  = {Xia, Yu and Sharkey, Patrick and Verma, Ishan and Khaware, Alok and Cokljat, Davor},
  title   = {Prediction of thermoacoustic instability and fluid--structure interactions for gas turbine combustor},
  journal = {J. Eng. Gas Turbines Power},
  year    = {2022},
  volume  = {144},
  number  = {9},
  pages   = {091005},
  doi     = {10.1115/1.4055015}
}

@article{LiuDuCheng2022,
  author  = {Liu, Yang and Du, Jingtao and Cheng, Li},
  title   = {Thermoacoustic modal instability and its suppression with locally resonant flexible membranes},
  journal = {Combust. Flame},
  year    = {2022},
  volume  = {237},
  pages   = {111859},
  doi     = {10.1016/j.combustflame.2021.111859}
}

@article{RubioRubioEtAl2023,
  author  = {Rubio-Rubio, Mariano and Veiga-L{\'o}pez, Fernando and Mart{\'i}nez-Ruiz, Daniel and Fern{\'a}ndez-Tarrazo, Eduardo and S{\'a}nchez-Sanz, Mario},
  title   = {Suppression of thermoacoustic instabilities by flame--structure interaction},
  journal = {Proc. Combust. Inst.},
  year    = {2023},
  volume  = {39},
  number  = {2},
  pages   = {1577--1585},
  doi     = {10.1016/j.proci.2022.07.165}
}

@article{YuEtAl2025,
  author  = {Yu, Xiaoyu and Liu, Xiaokang and Chen, Jiangchang and Qin, Wuzhou and Li, Jingxuan},
  title   = {Impact of vibrating combustion chamber wall on flame thermoacoustic dynamics},
  journal = {Phys. Fluids},
  year    = {2025},
  volume  = {37},
  number  = {11},
  pages   = {114111},
  doi     = {10.1063/5.0302034}
}

@article{PassatoEtAl2026,
  author  = {Passato, Dario and Erkal, Berksu and Bourquard, Claire and Kok, Jim B. W. and Lopez Arteaga, Ines},
  title   = {Low-order modeling of thermoacoustic instability: modal competition induced by fluid--structure interaction},
  journal = {Combust. Flame},
  year    = {2026},
  volume  = {286},
  pages   = {114841},
  doi     = {10.1016/j.combustflame.2026.114841}
}

@article{Poinsot2017,
  author  = {Poinsot, Thierry},
  title   = {Prediction and control of combustion instabilities in real engines},
  journal = {Proc. Combust. Inst.},
  year    = {2017},
  volume  = {36},
  number  = {1},
  pages   = {1--28},
  doi     = {10.1016/j.proci.2016.05.007}
}

@article{PolifkeEtAl2001,
  author  = {Polifke, Wolfgang and Poncet, A. and Paschereit, C. O. and D{\"o}bbeling, K.},
  title   = {Reconstruction of acoustic transfer matrices by instationary computational fluid dynamics},
  journal = {J. Sound Vib.},
  year    = {2001},
  volume  = {245},
  number  = {3},
  pages   = {483--510},
  doi     = {10.1006/jsvi.2001.3594}
}

@article{Tijsseling1996,
  author  = {Tijsseling, A. S.},
  title   = {Fluid-structure interaction in liquid-filled pipe systems: a review},
  journal = {J. Fluids Struct.},
  year    = {1996},
  volume  = {10},
  number  = {2},
  pages   = {109--146},
  doi     = {10.1006/jfls.1996.0009}
}

@article{Dowling1995,
  author  = {Dowling, Ann P.},
  title   = {The calculation of thermoacoustic oscillations},
  journal = {J. Sound Vib.},
  year    = {1995},
  volume  = {180},
  number  = {4},
  pages   = {557--581},
  doi     = {10.1006/jsvi.1995.0100}
}

@article{SchullerDuroxCandel2003,
  author  = {Schuller, Thierry and Durox, Daniel and Candel, S{\'e}bastien},
  title   = {A unified model for the prediction of laminar flame transfer functions: comparisons between conical and {V}-flame dynamics},
  journal = {Combust. Flame},
  year    = {2003},
  volume  = {134},
  number  = {1--2},
  pages   = {21--34},
  doi     = {10.1016/S0010-2180(03)00042-7}
}

@techreport{Leissa1973,
  author      = {Leissa, Arthur W.},
  title       = {Vibration of shells},
  institution = {National Aeronautics and Space Administration},
  type        = {{NASA SP}},
  number      = {288},
  year        = {1973},
  url         = {https://ntrs.nasa.gov/citations/19730018197}
}

@book{TimoshenkoWoinowskyKrieger1959,
  author    = {Timoshenko, S. and Woinowsky-Krieger, S.},
  title     = {Theory of Plates and Shells},
  edition   = {2nd},
  publisher = {McGraw-Hill},
  year      = {1959},
  isbn      = {9780070858206}
}

@article{EmmertBombergPolifke2015,
  author  = {Emmert, Thomas and Bomberg, Sebastian and Polifke, Wolfgang},
  title   = {Intrinsic thermoacoustic instability of premixed flames},
  journal = {Combust. Flame},
  year    = {2015},
  volume  = {162},
  number  = {1},
  pages   = {75--85},
  doi     = {10.1016/j.combustflame.2014.06.008}
}

@book{LehoucqEtAl1998,
  author    = {Lehoucq, R. B. and Sorensen, D. C. and Yang, C.},
  title     = {{ARPACK} Users' Guide: Solution of Large-Scale Eigenvalue Problems with Implicitly Restarted {Arnoldi} Methods},
  publisher = {SIAM},
  year      = {1998},
  isbn      = {9780898714074},
  doi       = {10.1137/1.9780898719628}
}

@inproceedings{EmmertEtAl2014taX,
  author    = {Emmert, T. and Jaensch, S. and Sovardi, C. and Polifke, W.},
  title     = {{taX} -- a flexible tool for low-order duct acoustic simulation in time and frequency domain},
  booktitle = {7th Forum Acusticum},
  year      = {2014},
  url       = {https://mediatum.ub.tum.de/1231878}
}

@book{BakerGravesMorris1996,
  author    = {Baker, Jr., George A. and Graves-Morris, Peter},
  title     = {Pad{\'e} Approximants},
  edition   = {2nd},
  publisher = {Cambridge University Press},
  year      = {1996},
  isbn      = {0521450071},
  doi       = {10.1017/CBO9780511530074}
}

\end{document}